\documentclass[11pt]{article}

\usepackage{tikz}
\usetikzlibrary{quantikz2}
\usepackage{authblk}
\usepackage[margin=1in]{geometry}
\usepackage{mathtools, braket}
\usepackage{xspace}
\usepackage{imakeidx}
\makeindex[title={\protect\hypertarget{theidx}{Index}}]
\usepackage{./qc}

\usepackage{enumitem}
\usepackage{adjustbox}

\usepackage{datetime2}

\usepackage{fancyhdr}
\usepackage[backend=biber, style=alphabetic, backref=true, hyperref=true, maxbibnames=99]{biblatex}
\usepackage{subcaption}
\hypersetup{
	colorlinks = true,
    linkcolor={purple},
    urlcolor={purple},
    citecolor={blue!80!black}
}

\usepackage{./quantikzplus}

\usetikzlibrary{external}
\numberwithin{equation}{section}

\def\ben{\begin{enumerate}}
\def\een{\end{enumerate}}

\def\bs{\bigskip}

\newcommand{\flip}[1]{{r {#1}}}

\def\qone{{q^\uparrow}}
\def\qtwo{{q^\downarrow}}
\def\qonetwo{{\qone, \qtwo}}
\def\q1q2{\qonetwo}

\newcommand{\ourvec}[1]{{\bigvec{#1}}}
\newcommand{\bigvec}[1]{{\overrightarrow{#1}}}

\def\lx{{L_X}}
\def\lv{{L_V}}
\def\lvu{{L_{VU}}}

\def\tlv{{\hat{\lv}}}
\def\tlvu{{\hat{\lvu}}}

\def\nxr{{n \times c}}
\def\twodcircuit{{2D cascade on an $\nxr$ grid}}

\newcommand{\mcq}[1]{{q(#1)}}
\newcommand{\tauqbit}[1]{{\{0, 1\}^{#1}}}
\newcommand{\mcqset}[2]{{Q^{#1}(#2)}}
\def\tauU{{(\ourvec \tau, \ourvec U)}}
\def\ctU{{\mathcal C {\tauU}}}
\newcommand\mcU[1]{{C_{\tau}#1}}
\newcommand\mcUs[2]{{C_{\tau_{#2}}#1}}
\newcommand\mcUj[1]{{\mcUs{U^{(#1)}}{#1}}}

\newcommand\tauC[2]{\mcq{\mcUs{#1}{#2}}}
\newcommand\tauCU[1]{\mcq{\mcU{#1}}}
\newcommand\tauCj[1]{\tauC{U^{(#1)}}{#1}}

\newcommand\n[1]{{n_{#1}}}

\def\mtemp{{M}}
\newcommand{\mk}[1]{{m_{> {#1}}}}
\def\mzero{{m_{>0}}}
\def\mone{{m_{>1}}}

\numberwithin{theorem}{subsection}
\numberwithin{lemma}{subsection}
\numberwithin{proposition}{subsection}
\numberwithin{equation}{subsection}
\numberwithin{question}{subsection}
\numberwithin{claim}{subsection}
\numberwithin{conjecture}{subsection}
\numberwithin{corollary}{subsection}

\newcommand{\df}[1]{\textbf{#1}\index{#1}}
\newcommand{\mathdf}[1]{#1\indexmath{#1}}
\def\indexmath#1{\index{\ensuremath{#1}}}

\newcommand{\rev}{\mathrm{Rev}}

\def\tvalU{{\mathcal V \tauU}}
\def\aqq{{a_\qonetwo}}
\def\bqq{{b_\qonetwo}}

\def\ITIdim{{I_{\dim(U)/2} \otimes Z \otimes I_{\dim(V)/2} }}

\def\ITI{{I \otimes Z \otimes I}}

\def\cvsu{{\mcUs{\bigvec{S^U}}{}}}
\def\cvtu{{\mcUs{\bigvec{T^U}}{}}}

\def\matcalc{{8m}}
\def\col{{c}}

\def\cO{{\mathcal O}}
\def\mctrl{{s}}%

\def\tjmctrl{{$(\tau_j+1)$-MultiC1}}

\def\tval{{\Breve{\tau}}}

\tikzset{
    coctrl color/.store in=\coctrlcolor,
    coctrl color=black,
    coctrlstyle/.style={
        line width=1.25pt,
        fill=white,
        path picture={\fill[\coctrlcolor] (path picture bounding box.south east)
    -- (path picture bounding box.north east)
    -- (path picture bounding box.south west)
    -- cycle;},
        shape=circle,
        draw=\coctrlcolor,
        inner sep=2pt,
    }
}

\DeclareExpandableDocumentCommand{\coctrl}{O{}{m}}{%
  |[coctrlstyle,#1]| {}%
}

\title{Parallelizing cascades of multicontrolled single qubit unitaries; implications for 2D cascades}
\author[1]{Adam Bene Watts}
\affil[1]{University of Calgary}
\author[2]{Charles R. Chen}
\author[2]{J. William Helton}
\affil[2]{University of California, San Diego}
\date{}

\begin{document}
\maketitle


\begin{abstract}

This paper shows that an $n$-qubit circuit which is a cascade (a staircase) of $m$ multicontrolled single qubit gates can be highly parallelized. To wit: there is an equivalent circuit consisting of multicontrolled single qubit gates with depth $\mathcal{O}(\log m)$ and no ancilla; and an equivalent circuit formed from arbitrary one- and two-qubit gates with depth $\mathcal{O}(\log(n-m+1)\log m)$ and fewer than $n-m$ ancilla. These results generalize prior work (arXiv:2510.04411) which proved depth $\mathcal{O}(\log n)$ with no ancilla for singly-controlled one-qubit cascades. They are also more explicit than that work, giving formulas for each gate in the parallelization in terms of the controlled unitaries in the original cascade. While the above treats cascades whose wires are indexed by the interval $(1, 2, ..., n)$, namely, a 1D grid, this paper also applies the above result to a 2D cascade, one whose wires are indexed by an $n \times c$ grid. We parallelize 2D cascades to depth $\mathcal{O}(n \log c)$ by a circuit of multicontrolled single qubit gates with no ancilla. This is effective for 2D cascades which are short and wide ($c \to \infty$).
\end{abstract}

\section{Introduction}

Recent years have seen dramatic progress in our understanding of unitary circuit complexity. Although some ``uniquely quantum'' properties of unitaries suggest that they may be harder to parallelize than their classical counterparts, as conjectured in~\cite{MooreNilsson}, recent breakthroughs have shown that given sufficiently many ancilla, every $n$-qubit unitary can be implemented in depth $\cO(n)$ by a circuit of arbitrary one- and two-qubit gates (a $\mathsf{QNC}$ circuit), and in constant depth if unbounded fan-out gates are also allowed~\cite{nehoran2026unitariesconstantdepthquantum}. An AI-generated resolution of the constant-error version of the unitary synthesis problem of Aaronson and Kuperberg shows that every unitary can be approximated by a fixed polynomial-size circuit that makes polynomially many queries to a suitable Boolean oracle~\cite{OpenAIUnitarySynthesis2026}. On the side of lower bounds, a long line of work has shown that constant-depth circuits of one-qubit gates and unbounded fan-in Toffoli gates ($\mathsf{QAC}^0$ circuits) cannot implement an unbounded fanin parity function when either their depth~\cite{Rosenthal2021, FennerGrierPadeThierauf2025, JoshiTalVasconcelosWright2025} or their number of ancilla~\cite{NadimpalliParhamVasconcelosYuen2024, AnshuDongOuYao2024} is restricted. AI-generated results build on this work to remove these restrictions, showing that $\mathsf{QAC}^0$ circuits cannot implement an unbounded parity function~\cite{OpenAIParity2026}.

Complexity-theoretic upper bounds on the resources needed to implement general unitaries do not necessarily translate into efficient compilation schemes. For example, the parallelizations of~\cite{nehoran2026unitariesconstantdepthquantum} require exponentially many ancilla, and the circuit constructed in~\cite{OpenAIUnitarySynthesis2026} uses $\cO(n^{10})$ ancilla together with an oracle for which no efficient construction is given.
Bridging the gap between complexity-theoretic parallelization results and practically relevant compilation questions remains an important open problem.

One way to make progress is to find families of circuits that can be parallelized explicitly and with few ancilla. One natural family to investigate is cascades. Informally, a cascade is a sequence of controlled unitaries in which each unitary is controlled by the output of some earlier unitaries. While cascades appear inherently sequential, prior work by the authors together with J.~Slote \cite{BWCHSstoc2026} showed that cascades of controlled single qubit unitaries could be parallelized to logarithmic depth, with no ancilla.

This work extends that parallelization to cascades of multicontrolled single qubit unitaries (see \Cref{eq:mcCascade}). Our starting point is a more explicit version of the precomputation identity of~\cite{BWCHSstoc2026}, which describes the unitaries it produces as a few layers of multicontrolled single qubit gates. For a cascade of $m$ multicontrolled single qubit unitaries on $n$ qubits, we give an equivalent circuit of depth $\cO(\log m)$ built from single qubit and multicontrolled single qubit gates, with no ancilla. Compiling multicontrolled unitaries into one- and two-qubit gates gives a $\mathsf{QNC}$ parallelization of the cascade with depth $\cO(\log n)$ and $\cO(m)$ ancilla, and a variant with fewer than $n-m$ ancilla at the cost of depth $\cO((\log n)^2)$ (\Cref{thm:mainCountINTRO}).
These constructions are fully explicit: a description of the parallelized circuit can be computed with $\cO(m)$ standard $2 \times 2$ matrix operations. One consequence of this is a  fully explicit description of the parallelization of~\cite{BWCHSstoc2026}.

Our parallelizations of multicontrolled cascades also give modest parallelization results for cascades of single qubit unitaries defined on an $\nxr$ grid where each unitary is controlled by its neighbours in the previous row and column -- we call these 2D cascades (\Cref{sec:2Dcascades}). We show that such a cascade can be implemented in depth $\cO(n \log c)$ by a circuit of single qubit and multicontrolled single qubit gates with no ancilla, or by a $\mathsf{QNC}$ circuit of the same depth with $c$ ancilla.
Ordering the gates along the diagonals of the grid already gives depth $\cO(n + c)$, so this is an improvement only for wide, short grids, where $c$ is much larger than $n \log c$.

We set out our notation in \Cref{sec:MCNotation}, state our main results in \Cref{sec:mainMCresults}, and then give a guide to the rest of the paper.

\subsection{Cascades of multicontrolled gates}
\label{sec:MCNotation}

We begin by informally defining \df{multicontrolled unitaries}. An \df{$\mctrl$-MultiC1 unitary} is a single qubit unitary with $\mctrl$ controls, each of which may be closed or open. For example,
\begin{align}
        \begin{quantikz}
            & \ctrl{1} & \\
            & \octrl{1} & \\
            & \gate{U} &
        \end{quantikz} = \ketbra{1}{1}\otimes\ketbra{0}{0} \otimes U + (\ketbra{0}{0}\otimes\ketbra{0}{0} + \ketbra{0}{0}\otimes\ketbra{1}{1} + \ketbra{1}{1}\otimes\ketbra{1}{1}) \otimes I
    \end{align}
is a $2$-MultiC1 unitary. We will often denote $\mctrl$-MultiC1 unitaries using bundle notation where, if necessary, we indicate the number of wires in the bundle with a label. When represented in this way, unless specifically indicated otherwise, we can assume all controls in a $\mctrl$-MultiC1 unitary are closed controls. For example,
    \begin{align}
         \begin{quantikz}[wire types = {b,q}, classical gap = 2pt]
             & \ctrl{1} & \rstick[1]{$2$ wires} \\
             & \gate{U} &
        \end{quantikz} \; = \;
        \begin{quantikz}
            & \ctrl{1} & \\
            & \ctrl{1} & \\
            & \gate{U} &
        \end{quantikz}
    \end{align}

     We also informally introduce \df{multiplexer}{\bf s}, represented by \df{closed-open} controls,
     which are the product of closed and open controlled unitaries. i.e.
\begin{align}
 \label{eq:singlemultiplexer}
     \begin{quantikz}[wire types = {q, q}]
         & \coctrl{0}\wire[d]{q} & \\
         & \gate{\bigvec M} &
     \end{quantikz}
    =
    \begin{quantikz}[wire types = {q, q}]
         & \octrl{1} & \ctrl{1} & \\
         & \gate{M_0} & \gate{M_1} &
     \end{quantikz}
\end{align}
For more information on multiplexers, see \Cref{subsec:mux}.

This paper concerns cascades of multicontrolled single qubit unitaries.
Informally, a cascade is a sequence of gates
where for each gate, the wire it resides on serves as the control wire for the next gate. We use the matrix-product order in the algebraic circuit identities. A diagram with columns $G_1,...,G_m$ from left to right denotes the matrix product $G_1...G_m$, so the rightmost column acts first on a column ket.

We denote cascades of multicontrolled single qubit unitaries by ${\mc C(\ourvec \tau, \ourvec {U})}$, where $\mathdf{\ourvec \tau}$ is an ordered list $(\tau_1, \tau_2, ..., \tau_m)$
of non-negative integers and $\mathdf{\ourvec U}$ is a list of $m$ single qubit unitaries $(U^{(1)}, U^{(2)},..., U^{(m)})$. Each $U^{(j)}$ is incorporated into ${\mc C(\ourvec \tau, \ourvec {U})}$ as a \tjmctrl \ unitary. ${\mc C(\ourvec \tau, \ourvec {U})}$ is then defined by the following circuit:

\index{${\mc C(\ourvec \tau, \ourvec {U})}$}

\begin{figure}[H]
    \centering
\begin{align*}
    {\mc C(\ourvec \tau, \ourvec {U})} =
    \begin{quantikz}[wire types={q,b,q,b,q,n,b,q,b,q},classical gap=2pt, row sep={2.5em,between origins}]
        & \ctrl{0}\wire[d]{q} & & & & & \\
        & \ctrl{1}  & & & & & \rstick[1]{$\tau_1$ wires}  \\
        & \gate{U^{(1)}} & \ctrl{0}\wire[d]{q} & & & & \\
        & & \ctrl{1} & & & & \rstick[1]{$\tau_2$ wires} \\
        & & \gate{U^{(2)}} & \ctrl{0}\wire[d]{q} & & & \\
        \newwave[minimum height=3em] &&& \defer{\hspace{3em}\rotatebox{-45}{$\cdots$}}&&&\\[.5em]
        & & & & \ctrl{1}\wire[u]{q} &  & \rstick[1]{$\tau_{m-1}$ wires} \\
        & & & & \gate{U^{(m-1)}} & \ctrl{0}\wire[d]{q} & \\
        & & & & & \ctrl{1} & \rstick[1]{$\tau_m$ wires} \\
        & & & & & \gate{U^{(m)}}&
    \end{quantikz}
\end{align*}
    \caption{A cascade of multicontrolled
    1 qubit unitaries}
     \label{eq:mcCascade}
\end{figure}
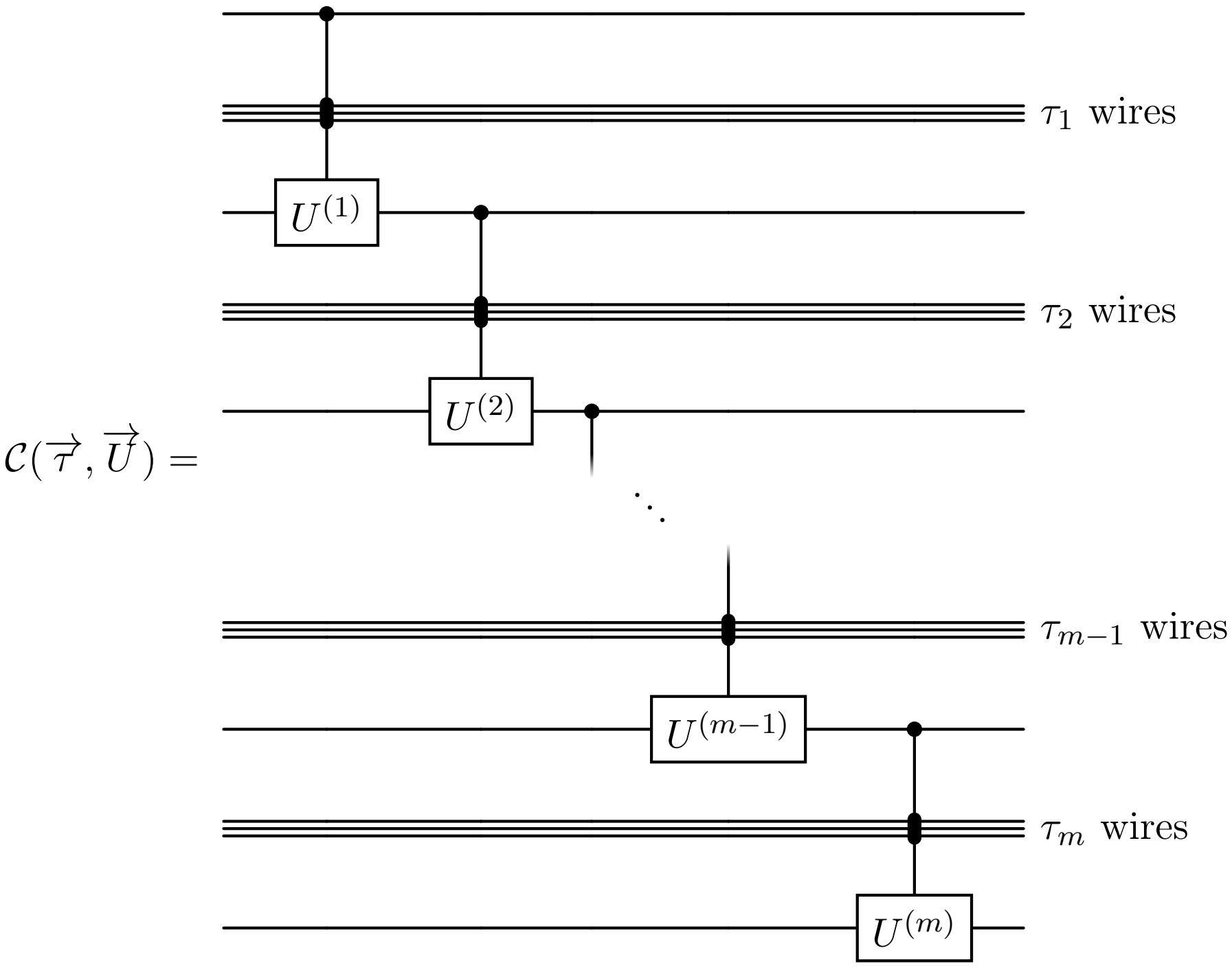

\bs

We let $\mathdf{n}$ denote the total number of qubits that the cascade $\mc C(\ourvec \tau, \ourvec {U})$ acts on, and note that
$
\sum_{j = 1}^m \tau_j = n - m - 1;
$
we also define the quantities
 \begin{align}
     \mathdf{\tau_{\max}} = \max_j(\tau_j) = \max(\tau_1,...,\tau_m) \qquad \text{ and } \qquad \mathdf{\mk{k}} = |\{i \in \{1,2,...,m\}  \ : \  \tau_i > k\}|.
 \end{align}

Finally, we define the \df{MultiC1-depth} of a circuit built from single qubit gates and $\mctrl$-MultiC1 gates (for arbitrary $\mctrl$) to be its depth when each such gate counts as a basic gate. As written in \Cref{eq:mcCascade}, $\mc C(\ourvec \tau, \ourvec U)$ has MultiC1-depth $m$. \footnote{
MultiC1-depth is not the same as QAC depth. A QAC circuit is built from single qubit gates and generalized Toffoli gates, while
$\mctrl$-MultiC1 gates include multicontrolled scalar multiples of $I_2$, which do not have a known ancilla free, constant depth $\mathsf{QAC}$ implementation. So our MultiC1-depth bounds do not give QAC depth bounds directly.}

\subsection{Statement of main results}
\label{sec:mainMCresults}

The main result of this paper is
\begin{theorem}
\label{thm:mainCountINTRO}

Given a cascade
$\mc C(\ourvec \tau, \ourvec U)$ of $m \geq 2$
many
\tjmctrl \ unitaries on $n$ wires,
\\
there exists:

\ben

\item \label{it:mainCountAdam} a QNC circuit which implements $\mc C(\ourvec \tau, \ourvec U)$ exactly with depth $\mc O (\log(\tau_{\text{max}}+1) + \log(m))$ and at most $m + \mone - 1$ ancilla.

\item \label{it:mainCountQNC}
a QNC circuit which implements $\ctU$ exactly with
depth
$$\mc O(\log (n-m +1)\log m ) \leq \mc O((\log n)^2)$$
and no more than $\mzero < n - m$ ancilla.

Notably, when given a Moore-Nilsson cascade, we have $\mzero = 0$ and a circuit depth of $\mc O(\log m) = \mc O(\log n)$ which matches the result from \cite{BWCHSstoc2026}.

 \item \label{it:mainCountQAC}
a circuit which implements $\ctU$ exactly with MultiC1-depth $\mc O(\log m)$ and no ancilla.

 \een
In all cases, a description of the parallelized circuit can be calculated from an input $(\ourvec \tau,$ $\ourvec U)$ using at most
$\matcalc$ standard $2 \times 2$ matrix operations (i.e. multiplication, diagonalization, CS Decompositions).

\end{theorem}

The proof is long and requires a strong understanding of the CS Decomposition of valleys of multicontrolled unitaries.
A collection of results about CS Decompositions of valleys in \Cref{sec:preCompdeepV}
accomplishes this.

\proof

This theorem follows from results found in~\Cref{sec:proofs} of this paper. \Cref{it:mainCountAdam}
follows from
\Cref{cor:QNCParallelizationDepth}. \Cref{it:mainCountQNC} is a special case of \Cref{thm:mainGenCount}, using \Cref{lem:multicontrolDepth}, and \Cref{it:mainCountQAC} follows from the same construction.
 This is done in \Cref{subsubsec:ProofMainThm}, and in particular in \Cref{subsubsec:proof_of_main_thm}.

\qed

This theorem generalizes  \cite{BWCHSstoc2026} which proved depth $\cO(\log  n)$ for
the special case $ \tau_{\text{max}} = 0$.
Beyond their application to a wider class of circuits, the proofs in this paper give explicit decompositions of cascades into multi-controlled single qubit gates,
as opposed to the less constructive proofs in \cite{BWCHSstoc2026}.

\begin{figure}[H]
    \centering
    \includegraphics[scale = 0.4]{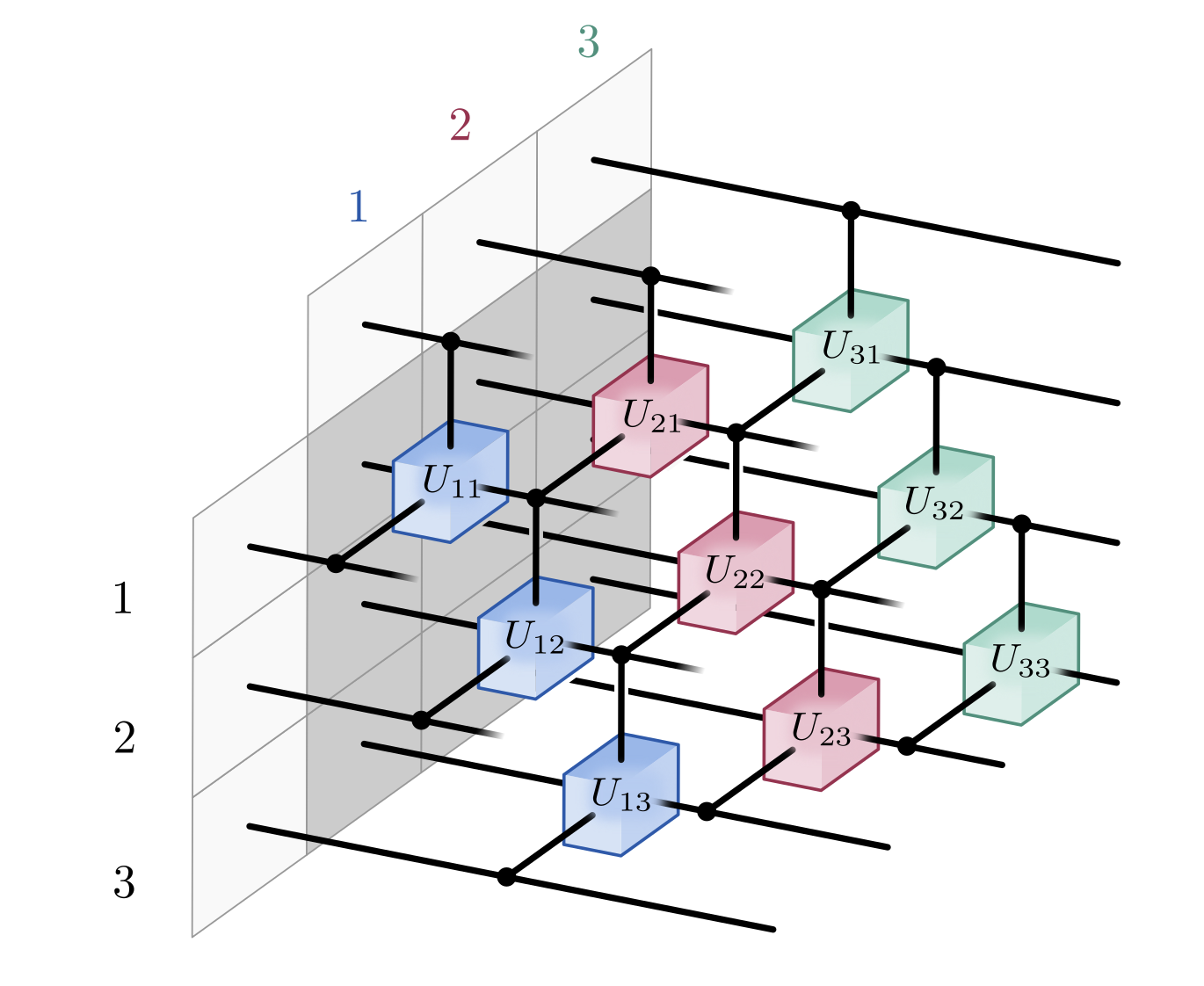}
    \caption{A 2D cascade on a $3 \times 3$ grid. Counterintuitively,
    the labeling across the top denotes row 1, row 2, and row 3,
    whereas along the side the labeling denotes column 1, column 2, and column 3}
    \label{fig:2DCascade}
\end{figure}

Another type of results concerns a second class of circuits we call ``two dimensional cascades" of controlled
1 qubit unitaries, see \Cref{fig:2DCascade}. We use the main theorem above to prove modest parallelization results for these.
For definitions and results see \Cref{sec:2Dcascades}.

\subsubsection{Closed-open unitaries can be treated as closed control}
\label{subsec:clopen-to-closed}
The main theorem succeeds for more general circuits having
each of the
$m$ multicontrolled unitaries being
not just closed controlled, but having
closed-open controls as in
\Cref{eq:singlemultiplexer}.
To see the idea behind this, consider the following circuit:

\begin{align}
    \begin{quantikz}[wire types = {q,b}, classical gap = 2pt]
        & \coctrl{0}\wire[d]{q} & \\
        & \gate{\bigvec{U^{(j)}}} &
    \end{quantikz} =
    \begin{quantikz}[wire types = {q,b}, classical gap = 2pt]
        & \octrl{1} & \ctrl{1} & \\
        & \gate{U_0^{(j)}} & \gate{U_1^{(j)}} &
    \end{quantikz}
    =
    \begin{quantikz}[wire types = {q,b}, classical gap = 2pt]
        && \ctrl{1} & \ctrl{1} & \\
        & \gate{U_0^{(j)}} & \gate{U_0^{(j) \dagger}} & \gate{U_1^{(j)}} &
    \end{quantikz}
    =
    \begin{quantikz}[wire types = {q,b}, classical gap = 2pt]
        && \ctrl{1}& \\
        & \gate{U_0^{(j)}} & \gate{U_0^{(j) \dagger} U_1^{(j)}} &
    \end{quantikz}
\end{align}

Notice that the left circuit is closed-open controlled unitaries $\bigvec{U^{(j)}} = (U_0^{(j)}, U_1^{(j)})$ and the right circuit is a single closed control. This represents the multiplexer in the left-hand circuit in terms of the closed control in the right-hand circuit and a
$U_0^{(j)}$ with no control ($U_0^{(j)}$ simply gets commuted to the left most layer), which allows us to take statements about cascades with just closed controls and apply them to closed-open controlled cascades.
Consequently, parallelizing the closed control cascade from \Cref{eq:mcCascade} implies a parallelization of the corresponding cascade with closed-open controls, provided these are given on the topmost wire (but not the bundles of $\tau_j$ wires).

The same technique can be used to convert an open control into a closed control. Therefore, our parallelization results will also hold if the multicontrolled wire sets (of $\tau_j$ wires) are any combination of open and closed controls.

We only treat the closed control multicontrol
situation throughout.

\def\hU{{\widehat U}}

\subsection{Guide to Reader}

The next three sections of the paper give a proof of~\Cref{thm:mainCountINTRO}.

A basic tool used in  \cite{BWCHSstoc2026} is its Lemma 1.7, called the Precomputation Lemma (for 1-qubit cascades).
(Note that theorems and lemmas we cite in \cite{BWCHSstoc2026} always use the numbering from the arXiv version, since it is more detailed than STOC). A more powerful version of it,
 which  incorporates the special multicontrol
 structure in our cascade, is derived in
 \Cref{sec:precomputation} and \Cref{sec:MC1qbit} through \Cref{subsec:DeepValleyPrecomputation}.
 These sections alone provide a sufficient foundation for understanding the proof of \Cref{it:mainCountAdam} of \Cref{thm:mainCountINTRO}. \Cref{sec:CSDmcValley} and \Cref{sec:CSDmcValleyProof} derive an even stronger Precomputation Lemma which is needed for proving the rest of \Cref{thm:mainCountINTRO}.

\Cref{lem:DivideAndConquerStep} divides a cascade of $m$ unitaries into chunks of cascades of $\ell$ unitaries and applies the Precomputation Lemma
to each chunk. Recursive application of \Cref{lem:DivideAndConquerStep} is used in \Cref{sec:item1proof} to prove \Cref{it:mainCountAdam} of \Cref{thm:mainCountINTRO} and also in \Cref{subsec:proof_of_mainGenCount} to prove \Cref{thm:mainGenCount}, which is a general version of our main theorem. \Cref{it:mainCountQNC} and \Cref{it:mainCountQAC} of \Cref{thm:mainCountINTRO} are derived from \Cref{thm:mainGenCount} in \Cref{subsubsec:proof_of_main_thm}.

\Cref{sec:2Dcascades} introduces 2D cascades, whose wires are indexed by the points of an $\nxr$ grid,
and which can be thought of as a 2D generalization of the Moore-Nilsson cascade studied in~\cite{BWCHSstoc2026}. We then use \Cref{thm:mainCountINTRO} to give an asymptotically effective parallelization of 2D cascades on wide short grids, that is, as $c \to \infty$ with $n$ fixed.

\subsection{Acknowledgments}

Many thanks are due to
Joe Slote who made serious contributions during the early part of this effort, especially to the 2D Cascade topic. He also provided the 3D figures of the
2D cascades.
Our hearty thanks go out to Jonathan Irons for his careful reading of early drafts which led to a number of improvements.

Use of AI, primarily Claude Opus 5.5, was for proofreading and subsequent fixes.
The AI use, in terms of a standard questionnaire, follows.
 \begin{center}

\begin{tabular}{ll}

\textbf{Activity} & \textbf{AI used} \\[6pt]
Asking the research question & No \\

Coming up with the approach & No \\

Proof development & No \\

Writing and exposition & Not much, mostly in \Cref{sec:chunkingStrategy} \\

Checking for bugs & Yes: then helped with writing explanations \\

Other supporting tasks & Latex editing on Ipad

\end{tabular}

\end{center}

\section{The Precomputation Lemma obtained from the CS Decompositions of a shallow valley}
\label{sec:precomputation}

\subsection{Notation for general multiplexers}
\label{subsec:mux}

Now we give more detailed discussion of notation in preparation for proofs.

We call a product of multicontrolled unitaries with consistent control and target qubits (as in ~\Cref{eq:multiplexer}) a \df{multiplexer}. In text, we describe multiplexers using a vector of matrices~$\bigvec{M}$. We will label the entries of $\bigvec{M}$ by $M_j$, where each $j$ indexes a combination of controls, and $M_j$ gives the unitary implemented on the target for those controls. This
generalizes the $\ourvec M = (M_0, M_1)$
convention in \Cref{eq:singlemultiplexer}. We shall also use extensions of this notation to describe
multiplexers controlled from above and below. In this case we label each entry of a multiplexer $\bigvec{M}$ by $M_{i,j}$ where $i$ indexes the controls above and $j$ the controls from below. For example, the notation $\bigvec M= ( M_{00,0}, \dots, M_{11,1} )$ where each $M_{i,j}$ is a 1 qubit unitary can refer to the multiplexer:
 \begin{align}
 \label{eq:multiplexer}
    \begin{quantikz}[wire types = {q,q,q,q}, classical gap = 2pt]
        & \coctrl{0}\wire[d]{q} & \\
        & \coctrl{0}\wire[d]{q} & \\
        & \gate{\bigvec M} & \\
        & \coctrl{0}\wire[u]{q} &
    \end{quantikz}
   :=
    \begin{quantikz}[wire types = {q,q,q,q}, classical gap = 2pt]
        & \octrl{1} & \octrl{1} & \octrl{1} & \octrl{1} & \ctrl{1} & \ctrl{1} & \ctrl{1} & \ctrl{1} & \\
        & \octrl{1} & \octrl{1} & \ctrl{1} & \ctrl{1} & \octrl{1} & \octrl{1} & \ctrl{1} & \ctrl{1} & \\
        & \gate{M_{00,0}} & \gate{M_{00,1}} &  \gate{M_{01,0}} & \gate{M_{01,1}} & \gate{M_{10,0}} & \gate{M_{10,1}} & \gate{M_{11,0}} & \gate{M_{11,1}} & \\
        & \octrl{-1} & \ctrl{-1} & \octrl{-1} & \ctrl{-1} & \octrl{-1} & \ctrl{-1} & \octrl{-1} & \ctrl{-1} &
    \end{quantikz}
\end{align}
We stress that, when used in this way, the notation $\bigvec{M}$ refers to the unitary obtained by multiplying each of the appropriately controlled $M_i$ or $M_{i,j}$ unitaries. Certain information about multiplexers (for example, the location of control and target wires) is not specified by the $\bigvec{M}$ notation. For this reason, this notation will always be used in conjunction with a circuit diagram clearly identifying the multiplexer.

For a multiplexer controlled from multiple qubits from above and below let the list $\qone$
of 0's and 1's describe the controlled qubits from above, and let $\qtwo$ be the list
of controls from below, for example, the first multicontrolled unitary $M_{00,0} $ is
$M_\qonetwo $  with  $\qone = 00, \qtwo=0$.

In the next two displays, the controls drawn on $M_{\qonetwo}$ are activated by $\ket{\qone}$ and $\ket{\qtwo}$ rather than by all ones; in general they are a mixture of open and closed controls. When compressing one of the multicontrolled $M_{\qonetwo}$ with computational basis states $\ket{\psi_1}$ for the top wires and $\ket{\psi_2}$ for the bottom wires, if $\ket{\psi_1} = \ket{\qone}$ and $\ket{\psi_2} = \ket{\qtwo}$, then
\begin{align}
    \begin{quantikz}[wire types = {b,q,b}, classical gap = 2pt]
        \lstick[1]{$\bra{\psi_1}$} & \ctrl{1} & \rstick[1]{$\ket{\psi_1}$} \\
        & \gate{M_{\qonetwo}} & \\
        \lstick[1]{$\bra{\psi_2}$} & \ctrl{-1} & \rstick[1]{$\ket{\psi_2}$}
    \end{quantikz} = \begin{quantikz}
        & \gate{M_{\qonetwo}} &
    \end{quantikz}.
\end{align}
For any other computational basis states $\ket{\psi_1}$ and $\ket{\psi_2}$, we have
\begin{align}
    \begin{quantikz}[wire types = {b,q,b}, classical gap = 2pt]
        \lstick[1]{$\bra{\psi_1}$} & \ctrl{1} & \rstick[1]{$\ket{\psi_1}$} \\
        & \gate{M_{\qonetwo}} & \\
        \lstick[1]{$\bra{\psi_2}$} & \ctrl{-1} & \rstick[1]{$\ket{\psi_2}$}
    \end{quantikz} = \begin{quantikz}
        & \gate{I} &
    \end{quantikz}.
\end{align}

More generally, since $M_{\qonetwo}$ acts when compressed by $\ket{\qone}$ and $\ket{\qtwo}$ and gives the identity otherwise, compressing a multiplexer by $\ket{\qone}$ and $\ket{\qtwo}$ returns a single $1$-qubit gate:
\begin{align}
    \begin{quantikz}[wire types = {b,q,b}, classical gap = 2pt]
        \lstick[1]{$\bra{\qone}$} & \coctrl{0}\wire[d]{q} & \rstick[1]{$\ket{\qone}$} \\
        & \gate{\bigvec{M}} &\\
        \lstick[1]{$\bra{\qtwo}$} & \coctrl{0}\wire[u]{q} & \rstick[1]{$\ket{\qtwo}$}
    \end{quantikz}
    =
    \begin{quantikz}
        & \gate{M_{\qonetwo}} &
    \end{quantikz}.
\end{align}
which is equivalent to the $2 \times 2$ matrix in the equation
\begin{align}
    M_\qonetwo = (\bra{\qone} \otimes I_2 \otimes \bra{\qtwo}) \ \ \bigvec{M} \ \ (\ket{\qone} \otimes I_2 \otimes \ket {\qtwo})
\end{align}
Although the circuits above contain open as well as closed controls, our proofs will be written in terms of closed controls only since, as we saw in \Cref{subsec:clopen-to-closed}, results for closed controls imply those for combinations of open and closed controls.

\subsection{The CS Decomposition}

The primary tool we will be working with is a matrix decomposition known as the Cosine-Sine Decomposition, or CS Decomposition for short.

\begin{lemma}[\df{Cosine-sine decomposition}]
\label{lem:CSD}
Consider any $2N \times 2N$ unitary
    \[U = \begin{pmatrix}
        U_{00} & U_{01}\\
        U_{10} & U_{11}
    \end{pmatrix}\,.
    \]
    Then there exist $N\times N$ unitaries $S_0,S_1,T_0,T_1$ such that
    $$
    U
    =
     \begin{pmatrix}
        S_0 & 0\\
        0 & S_1
    \end{pmatrix}
    \begin{pmatrix}
        \Sigma_1 & \Sigma_2\\
        - \Sigma_2 &   \Sigma_1
    \end{pmatrix}\,
    \begin{pmatrix}
        T_0 & 0\\
        0 & T_1
    \end{pmatrix}
    $$
    where $\Sigma_1$ is a diagonal matrix of the singular values of $U_{00}$, and $\Sigma_2$ is a diagonal matrix of the singular values of $U_{01}$, each in some order; the decomposition may be arranged so that $\Sigma_1$ is ascending and $\Sigma_2$ is descending. Also, $\Sigma_1^2+\Sigma_2^2=I$.
\end{lemma}

Henceforth, a CS Decomposition of $U$ means any factorization of the above form with $\Sigma_1$ and $\Sigma_2$ nonnegative diagonal matrices.

In \cite{BWCHSstoc2026},
we showed how the matrix CS Decomposition corresponds to the following circuit decomposition.

\begin{corollary}[Cosine-sine circuit decomposition]
\label{cor:circuit_CS_decomp}
Any $k$-qubit unitary $U$
can be written as
\[\mbox{\begin{quantikz}[wire types={q,b},classical gap=2pt, row sep={2em,between origins}]
&  \gate[2]{U} & \\
&  \ghost{U} &
\end{quantikz}}
= \mbox{\begin{quantikz}
[wire types
= {q, b}, classical gap = 2pt, row sep={2em,between origins}]
& \coctrl{}\wire[d]{q} & \gate{\Phi^\dagger} & \gate[2]{D} & \gate{\Phi} &
 \coctrl{}\wire[d]{q} & \\
 & \gate{\bigvec S} & & \ghost{D} & & \gate{\bigvec T} & \rstick{$k-1$ wires}
\end{quantikz}}
\]
with $\Phi
   = \frac 1 {\sqrt{2}}
   \begin{pmatrix}
        1 & i \\
        i & 1
    \end{pmatrix},$
 $D$ a diagonal matrix, and multiplexers $\bigvec{S}$ and $\bigvec{T}$. The edge case of $k=1$ and the resulting 0 qubit wires will be elucidated in
 \Cref{sec:zeroqb}.
\end{corollary}
In this paper, we work with a similar form of the CS Decomposition that relies on the properties of $\Sigma$ instead of diagonalizing into $D$ and $\Phi$.
\begin{corollary}
Any $k$-qubit unitary $U$
can be written as
    \begin{align}
    U = \begin{quantikz}[wire types = {q,b}, classical gap = 2pt]
        & \coctrl{0}\wire[d]{q} & \gate[2]{\Sigma^U} & \coctrl{0}\wire[d]{q} & \\
        & \gate{\bigvec {S^U}} && \gate{\bigvec{T^U}} & \rstick{$k-1$}
    \end{quantikz}
\end{align}
where we take
\begin{align}
    \Sigma^U = \begin{quantikz}[wire types = {q,b}, classical gap = 2pt]
        & \gate{\Phi^\dagger} & \gate[2]{D^U} & \gate{\Phi} & \\
        &&&&
    \end{quantikz} = \begin{pmatrix}
        \Sigma_1^U & \Sigma_2^U \\ -\Sigma_2^U & \Sigma_1^U
    \end{pmatrix}
\end{align}
where $\Sigma_1^U$ and $\Sigma_2^U$ are nonnegative diagonal matrices.

\end{corollary}

From here on, whenever we write $\bigvec{S^U}$ for any unitary $U$, we will be referencing the $\bigvec{S}$ of a CS Decomposition for $U$. The same will hold for $\Sigma, \Sigma_1, \Sigma_2$, and $\bigvec{T}$. While CS Decompositions are non-unique, in this paper we will be selecting specific CS Decompositions that allow for reductions in circuit depth. For multicontrol unitaries, we will use CS Decompositions in \Cref{lem:hatCS}. For valley circuits, the CS Decomposition used is \Cref{prop:CSDecFlippedP}, and for valleys of multicontrols, we use \Cref{prop:CSDmulticontrolValley}.

\subsubsection{CS Decomposition of 1-qubit unitaries and 0 qubit wires}\label{sec:zeroqb}

Taking the CS Decomposition of 1-qubit unitaries leads to multiplexers that act on 0 qubit wires. Such multiplexers need to be defined precisely. By definition of a multiplexer on $k$ wires,
    \begin{align}
        \begin{quantikz}[wire types = {q,b}, classical gap = 2pt] & \coctrl{0} \wire[d]{q} & \\ & \gate{\bigvec{M}} &
    \end{quantikz} = |0\rangle \langle0| \otimes M_0 +|1\rangle \langle1| \otimes M_1
    \end{align}
where $M_0$ and $M_1$ are $k-1$ qubit unitaries.
If $k=1$, then $M_0$ and $M_1$ are scalars. So this circuit becomes
    \begin{align}
        \begin{quantikz}[wire types = {q,n}, classical gap = 2pt] & \coctrl{0} \wire[d]{q} & \\ & \gate{\bigvec{M}} &
        \end{quantikz} = |0\rangle \langle0| \otimes M_0 +|1\rangle \langle1| \otimes M_1 = \begin{pmatrix}
        M_0&0\\0&M_1
        \end{pmatrix}
    \end{align}
With this notation, \Cref{cor:circuit_CS_decomp} specializes as follows.

\begin{corollary}[Cosine-sine circuit decomposition]
\label{cor:oneqb_circuit_CS_decomp1}
Any $1$-qubit unitary $U$ can be written as
\[\mbox{\begin{quantikz}[wire types={q},classical gap=2pt, row sep={2em,between origins}]
&  \gate{U} &
\end{quantikz}}
= \mbox{\begin{quantikz}
[wire types
= {q, n}, classical gap = 2pt, row sep={2em,between origins}]
& \coctrl{}\wire[d]{q} & \gate{\Phi^\dagger} & \gate[1]{D} & \gate{\Phi} &
 \coctrl{}\wire[d]{q} & \\
 & \gate{\bigvec S} & & \ghost{D} & & \gate{\bigvec T} &
\end{quantikz}}
\]
with $\Phi
   = \frac 1 {\sqrt{2}}
   \begin{pmatrix}
        1 & i \\
        i & 1
    \end{pmatrix},$
 $D$ a diagonal matrix, and multiplexers $\bigvec{S}$ and $\bigvec{T}$.
\end{corollary}

\subsection{Precomputation Lemma}
We can connect the cascades with CS Decompositions by using a precomputation lemma from \cite{BWCHSstoc2026}
. Here, we state the most general version, but will refine it for multicontrol cascades in \Cref{lem:MCPrecomputation}.

We require one additional piece of notation to state the precomputation lemma.
Let $\mathdf{\rev(M)}$ of a unitary (or circuit) $M$ stand for
the circuit
obtained by completely reversing the order of the wires
going into $M$ and out of $M$.

\begin{lemma}
\label{lem:q4rid-Intro}

Let $\bigvec U=(U_0,U_1)$ be a multiplexer on $k$-qubits with $k \geq 2$, whose entries $U_0$ and $U_1$ are $k-1$ qubit unitaries.
Then there exists $(k-1)$-qubit unitary $P$, $(k-1)$-qubit \textit{diagonal} unitary $D$,  and multiplexer $\bigvec{\flip R}$ on $k$ qubits with two controls such that

\[
    \begin{quantikz}[wire types = {q, b, q}, classical gap = 2pt, row sep = {2em, between origins}]
        & \coctrl{}\wire[d]{q}  & \\
        & \gate[2]{\bigvec U} & \\
        & &
    \end{quantikz}
    \;=\;
    \begin{quantikz}[wire types = {q, b, q}, classical gap = 2pt, row sep = {2em, between origins}]
        &      & \ctrl{1} &  & \coctrl{}\wire[d]{q} &\\
        & \gate[2]{P} & \gate[2]{D} & & \gate{\bigvec {\flip R}}   &\rstick[1]{$k-2$ wires}\\
        & \ghost{P} & \ghost{D} & \gate{\Phi} & \coctrl{}\wire[u]{q}     &
    \end{quantikz}\,.
\]
Here $\mathdf{\Phi}:=\frac1{\sqrt2}\left(\begin{smallmatrix}
    1 & i \\ i & 1
\end{smallmatrix}\right)=\sqrt{Z}H\sqrt{Z}$.

Moreover, we can write each gate in terms of the CS Decomposition of $W = \rev(U_0^\dagger U_1)$. We have:
\begin{align}
\label{eq:precomputationPDR}
    P = \begin{quantikz}[wire types = {b,q}, classical gap = 2pt]
        &\gate[2]{U_0} & \gate{\bigvec{\flip {S}}} &&
        \\
        && \coctrl{0}\wire[u]{q} & \gate{\Phi^\dagger} &
    \end{quantikz}
    \quad D = \begin{quantikz}[wire types = {b,q}, classical gap = 2pt]
        && \gate[2]{\flip \Sigma} &&
        \\
        & \gate{\Phi} && \gate{\Phi^\dagger} &
    \end{quantikz}
    \quad \bigvec{\flip R} =
    \begin{quantikz}[wire types = {q,b,q}, classical gap = 2pt]
        & \octrl{1} & \ctrl{1} &
        \\
        &\gate{\bigvec{\flip S}^\dagger} & \gate{\bigvec{\flip T}} & \\
        & \coctrl{0}\wire[u]{q} & \coctrl{0}\wire[u]{q} &
    \end{quantikz}
\end{align}
where $\bigvec{\flip S} = \rev(S^W)$, $\flip \Sigma = \rev(\Sigma^W)$, and $\bigvec{\flip T} = \rev(T^W)$.

\end{lemma}

\begin{proof}
This is a refinement of the Precomputation Lemma stated as Lemma 1.6 of
\cite{BWCHSstoc2026}.

\end{proof}

\subsection{From cascades to deep valleys}
\label{sec:cascadeTOvalley}

Applying the Precomputation Lemma to a cascade leads naturally to the study of the CS Decomposition of a family of unitaries
we call valleys. (This is as in \cite{BWCHSstoc2026} Proposition A.1). We briefly review that connection. Beginning with a cascade $\mc C( \ourvec \tau, \bigvec{U})$ we can view the whole cascade as a multiplexer controlled by the top qubit, with entries
$\mc C(\bigvec{U})_0$ and $\mc C(\bigvec{U})_1$ given by the circuits
\begin{align}{\label{eq:cu0cu1}}
    \mathdf{\mc C(\bigvec{U})_0}: =
    \begin{quantikz}[wire types={b,q,b,q,n,b,q,b,q},classical gap=2pt, row sep={2em,between origins}]
        & & & & & \\
        & \ctrl{1} & & & & \\
        & \ctrl{1} & & & & \\
        & \gate{U^{(2)}} & \ctrl{1} & & & \\
        \newwave[minimum height=3em]&& \defer{\hspace{3em}\rotatebox{-45}{$\cdots$}}&& \\[.5em]
        & & & \ctrl{1}\wire[u]{q} &  & \\
        & & & \gate{U^{(m-1)}} & \ctrl{1} & \\
        & & & & \ctrl{1} & \\
        & & & & \gate{U^{(m)}} &
    \end{quantikz}
    \quad
    \mathdf{\mc C(\bigvec{U})_1} := \begin{quantikz}[wire types={b,q,b,q,n,b,q,b,q},classical gap=2pt, row sep={2em,between origins}]
        & \ctrl{1} & & & & & \\
        & \gate{U^{(1)}} & \ctrl{1} & & & & \\
        & & \ctrl{1} & & & & \\
        & & \gate{U^{(2)}} & \ctrl{1} & & & \\
        \newwave[minimum height=3em] &&& \defer{\hspace{3em}\rotatebox{-45}{$\cdots$}}&&&\\[.5em]
        & & & & \ctrl{1}\wire[u]{q} & & \\
        & & & & \gate{U^{(m-1)}} & \ctrl{1} & \\
        & & & & & \ctrl{1} & \\
        & & & & & \gate{U^{(m)}}&
    \end{quantikz}.
\end{align}
Then we find $\rev (\mc C(\bigvec{U})_0^\dagger \mc C(\bigvec{U})_1)$ is given by the valley
\begin{align}
\label{ea:valDeep}
\mathdf{\mc V \tauU} :
   = \begin{quantikz}[wire types={q,b,q,b,n,q,b,q,b},classical gap=2pt, row sep = {1.75em, between origins}, column sep = {0.5em}]
        &\gate{{U^{(m )\dagger}}} &&&&&&&& \gate{U^{(m )}} & \\
        & \ctrl{-1} &&&&&&&& \ctrl{-1}  & \\
        &\ctrl{-1} & \gate{{U^{(m - 1)\dagger}}}\wire[d]{q} &&& & && \gate{U^{(m - 1)}}\wire[d]{q} & \ctrl{-1} & \\
        && \ctrl{-1}\wire[d]{q} &&& & && \ctrl{-1}\wire[d]{q} && \\[0.3em]
        \newwave &&\defer{\hspace{2em}\rotatebox{-45}{$\cdots$}}&&&&&\defer{\hspace{1em}\rotatebox{45}{$\cdots$}\hspace{-1em}}&& &\\
        &&&\ctrl{-1}& \gate{U^{(2)\dagger}} && \gate{U^{(2)}} & \ctrl{-1} &&& \\
        &&&& \ctrl{-1} && \ctrl{-1} &&&& \\
        &&&&\ctrl{-1}& \gate{U^{(1)}} & \ctrl{-1} & & & & \\
        &&&&& \ctrl{-1} & & & & &
    \end{quantikz}
\end{align}

Consistent with the ${\mc C}\tauU$
notation, the valley \
\Cref{ea:valDeep} is denoted $\tvalU$
where $\bigvec U =(U^{(1)}, \dots, U^{(m)} )$ and $U^{(j)}$ is $\tau_j + 1$
multicontrolled.
We call the above valley a deep valley because it is specified by more than two unitaries.
However, to prove properties about valleys,
we will use shallow valleys defined in the next section.
Subsequently, we apply
shallow valleys  recursively to deep valleys.

\subsection{General shallow valley CS Decomposition Formulas}

For any unitaries $U$ and $V$, acting on $n_U$ and $n_V$ qubits respectively, let the \df{shallow valley} of $(U,V)$ be the unitary $W$ acting on $n_U + n_V$ qubits which is defined by the circuit

\begin{align}
\label{eq:Shallowvalley}
    W =
    \begin{quantikz}[wire types = {b, q, b}, classical gap = 2pt]
        & \gate{U^\dagger} & & \gate{U} & \rstick[1]{$\n U$ wires} \\
        & \ctrl{-1} & \gate[2]{V} & \ctrl{-1} & \rstick[2]{$\n V$ wires} \\
        &&&&
    \end{quantikz}
\end{align}

\begin{proposition}
    \label{prop:CSDecFlippedP}
    Let $U$ and $V$ be unitaries, and let $W$ be the shallow valley of $(U,V)$, defined as in \Cref{eq:Shallowvalley}. Recall that $\Sigma^U, \bigvec {S^U}, \bigvec {T^U}$ denote the components of a CS Decomposition of $U$, and similarly for $V$.
    Then a CS Decomposition of $W$
    \begin{align}
        W =
        \begin{quantikz}[wire types = {q,b,q,b}, classical gap = 2pt]
            & \coctrl{0}\wire[d]{q} & \gate[4]{\Sigma^W} & \coctrl{0}\wire[d]{q} & \\
            & \gate[3]{\bigvec {S^W}} && \gate[3]{\bigvec{T^W}} & \rstick[1]{$\n U - 1$ wires}\\
            &&&& \\
            &&&& \rstick[1]{$\n V - 1$ wires}
        \end{quantikz}
    \end{align}
    can be built with the following
    components.
    \begin{enumerate}
        \item\label{it:shallowValleySigma}
        \begin{align}
            \Sigma^W := \begin{pmatrix}
            \Sigma_1^W & \Sigma_2^W \\
            -\Sigma_2^W & \Sigma_1^W
        \end{pmatrix}
        \qquad \text{with} \qquad
        \Sigma_2^W := \begin{quantikz}[wire types = {b,q,b}, classical gap = 2pt]
            & \gate{\Sigma_2^U} & \\
            && \\
            & \gate{\Sigma_2^V} &
        \end{quantikz}
        \qquad \text{and} \qquad
        \Sigma_1^W := \sqrt{I - (\Sigma_2^W)^2}
        \end{align}

        \item\label{it:shallowValleySWTW}
        \begin{align}\label{eq:SandTshallowformulas}
            \adjustbox{scale = 0.9}{\begin{quantikz}[wire types = {q,b,q,b}, classical gap = 2pt]
                & \coctrl{0}\wire[d]{q} & \\
                & \gate[3]{\bigvec{S^W}} & \\
                && \\
                &&
            \end{quantikz}} = \adjustbox{scale = 0.8}{\begin{quantikz}[wire types = {q,b,q,b}, classical gap = 2pt]
                && \coctrl{0}\wire[d]{q} && \octrl{2} & \\
                && \gate{\bigvec{R^{U}}^\dagger} & \coctrl{0}\wire[d]{q} && \\
                & \coctrl{0}\wire[d]{q} & \coctrl{0}\wire[u]{q} & \gate{\bigvec{L}^\dagger} & \gate{Z} & \\
                & \gate{\bigvec{S^V}} && \coctrl{0}\wire[u]{q} &&
            \end{quantikz}}
            \qquad \text{and} \qquad
            \adjustbox{scale = 0.9}{\begin{quantikz}[wire types = {q,b,q,b}, classical gap = 2pt]
                & \coctrl{0}\wire[d]{q} & \\
                & \gate[3]{\bigvec{T^W}} & \\
                && \\
                &&
            \end{quantikz}} = \adjustbox{scale = 0.8}{\begin{quantikz}[wire types = {q,b,q,b}, classical gap = 2pt]
                & \ctrl{2} &&& \coctrl{0}\wire[d]{q} && \\
                && \coctrl{0}\wire[d]{q} && \gate{\bigvec{R^U}} && \\
                & \gate{Z} & \gate{\bigvec{L}}& \gate{X} & \coctrl{0}\wire[u]{q} & \coctrl{0}\wire[d]{q} & \\
                && \coctrl{0}\wire[u]{q} &&& \gate{\bigvec{T^V}} &
            \end{quantikz}}
        \end{align}
        \end{enumerate}
        The two multiplexers that appear in \Cref{eq:SandTshallowformulas} are as follows.
        \begin{enumerate}[resume]
        \item\label{it:shallowValleyR}
        $\bigvec{R^U}$ is represented by:
        \begin{align}
            \bigvec{R^U} =
            \begin{quantikz}[wire types = {q,b,q}, classical gap = 2pt]
                & \coctrl{0}\wire[d]{q} & \\
                & \gate{\bigvec{R^U}} & \\
                & \coctrl{0}\wire[u]{q} &
            \end{quantikz} =
            \begin{quantikz}[wire types = {q,b,q}, classical gap = 2pt]
                & \coctrl{0}\wire[d]{q} & \coctrl{0}\wire[d]{q} & \\
                & \gate{\bigvec{S^{U}}^\dagger} & \gate{\bigvec{T^U}} & \\
                & \octrl{-1} & \ctrl{-1} &
            \end{quantikz} =
            \begin{quantikz}[wire types = {q,b,q}, classical gap = 2pt]
                & \octrl{1} & \ctrl{1} & \octrl{1} & \ctrl{1} & \\
                & \gate{S_0^{U\dagger}} & \gate{S_1^{U\dagger}} & \gate{T_0^{U}} & \gate{T_1^{U}} & \\
                & \octrl{-1} & \octrl{-1} & \ctrl{-1} & \ctrl{-1} &
            \end{quantikz}
        \end{align}

        \item\label{it:shallowValleyL}

The entries of the multiplexer $\bigvec L$ can be taken to be the
$2 \times 2$ matrices
$$
 L_\qonetwo = L(\aqq, \bqq )
 $$
where

\begin{align} \label{eq:Ljformula}
    L(a,b) =
    \begin{cases}
            \frac{1}{\sqrt{2c}}
        \begin{pmatrix}
            \sqrt{c+b}&\sqrt{c-b} \\ \sqrt{c-b}&-\sqrt{c+b}
        \end{pmatrix} & \qquad if\ c > 0
            \\
         I_2 & \qquad if\ c = 0
    \end{cases}
\end{align}
where $c=\sqrt{a^2+b^2}\geq0$ and
 \index{$a_\qonetwo$}  \index{$b_\qonetwo$}
  \begin{align}
  \label{eq:aqbq}
            a_\qonetwo = \bra{\qtwo} \Sigma_1^V \ket{\qtwo} \qquad b_\qonetwo = \bra{\qtwo} \Sigma_2^V \ket{\qtwo} \bra{\qone}\Sigma_1^U\ket{\qone}
        \end{align}

Note that $a_\qonetwo$ and $b_\qonetwo$ are non-negative.
In each block with $c>0$, all suitable real multiplexer gates have the form $\bigvec DL(a,b)$, where $D=\pm I_2$ or $D=\pm Z$ can be chosen separately for each block. When $c=0$, any real $2 \times 2$ unitary works.

    \end{enumerate}
\end{proposition}

   \subsection{Proof of the formulas in \Cref{prop:CSDecFlippedP} }

The proof is based on two lemmas each presented in its own subsubsection.

\subsubsection{Reduction from a general valley to a valley of diagonal matrices}

\begin{lemma}\label{lem:ValleyReduction}
    Given CS Decompositions of $U$ and $V$
    \begin{align}
        U = \begin{quantikz}[wire types = {q,b}, classical gap = 2pt]
            & \coctrl{0}\wire[d]{q} & \gate[2]{\Sigma^U} & \coctrl{0}\wire[d]{q} & \\
            & \gate{\bigvec{S^U}} & \ghost{\Sigma^U} & \gate{\bigvec{T^U}} &
        \end{quantikz}
        \qquad \text{and} \qquad
        V = \begin{quantikz}[wire types = {q,b}, classical gap = 2pt]
            & \coctrl{0}\wire[d]{q} & \gate[2]{\Sigma^V} & \coctrl{0}\wire[d]{q} & \\
            & \gate{\bigvec{S^V}} & \ghost{\Sigma^V} & \gate{\bigvec{T^V}} &
        \end{quantikz}.
    \end{align}
    We can factor the valley $W$ defined as
    \begin{align}
        W = \begin{quantikz}[wire types = {q,b,q,b}, classical gap = 2pt]
            & \gate[2]{U^\dagger} && \gate[2]{U} & \\
            & \ghost{U} && \ghost{U^\dagger} & \\
            & \ctrl{-1} & \gate[2]{V} & \ctrl{-1} & \\
            && \ghost{V} &&
        \end{quantikz}
    \end{align}
    into
    \begin{align}\label{eq:valleyReductionFormula}
        W =
        \begin{quantikz}[wire types = {q,b,q,b}, classical gap = 2pt]
            & \coctrl{0}\wire[d]{q} && \\
            & \gate{\bigvec {R^{U}}^\dagger} && \\
            & \coctrl{0}\wire[u]{q} & \coctrl{0}\wire[d]{q} & \\
            && \gate{\bigvec{S^V}} &
        \end{quantikz}\cdot
        \begin{quantikz}[wire types = {q,b,q,b}, classical gap = 2pt]
            & \gate[2]{\Sigma^{U\dagger}} && \gate[2]{\Sigma^{U}} & \\
            & \ghost{U} && \ghost{U} & \\
            & \ctrl{-1} & \gate[2]{\Sigma^V} & \ctrl{-1} & \\
            && \ghost{V} &&
        \end{quantikz}\cdot
        \begin{quantikz}[wire types = {q,b,q,b}, classical gap = 2pt]
            & \coctrl{0}\wire[d]{q} && \\
            & \gate{\bigvec{R^{U}}} && \\
            & \coctrl{0}\wire[u]{q} & \coctrl{0}\wire[d]{q} & \\
            && \gate{\bigvec{T^V}} &
        \end{quantikz}
    \end{align}
    where the multiplexer $\bigvec{ R^{U}}$ refers to the following circuit:
    \begin{align}
        \begin{quantikz}[wire types = {q,b,q}, classical gap = 2pt]
            & \coctrl{0}\wire[d]{q} & \\
            & \gate{\bigvec{ R^{U}}} & \\
            & \coctrl{0}\wire[u]{q} &
        \end{quantikz} =
        \begin{quantikz}[wire types = {q,b,q}, classical gap = 2pt]
            & \coctrl{0}\wire[d]{q} & \coctrl{0}\wire[d]{q} & \\
            & \gate{\bigvec{S^{U}}^\dagger} & \gate{\bigvec{T^U}} & \\
            & \octrl{-1} & \ctrl{-1} &
        \end{quantikz} =
        \begin{quantikz}[wire types = {q,b,q}, classical gap = 2pt]
            & \octrl{1} & \ctrl{1} & \octrl{1} & \ctrl{1} & \\
            & \gate{S_0^{U\dagger}} & \gate{S_1^{U\dagger}} & \gate{T_0^{U}} & \gate{T_1^{U}} & \\
            & \octrl{-1} & \octrl{-1} & \ctrl{-1} & \ctrl{-1} &
        \end{quantikz}
    \end{align}
\end{lemma}

\begin{proof}
    We start by substituting $U$ and $V$ with their CS Decompositions
    $$
    W =
    \begin{quantikz}[wire types = {q,b,q,b}, classical gap = 2pt]
        & \coctrl{0}\wire[d]{q} & \gate[2]{{\Sigma^{U}}^\dagger} & \coctrl{0}\wire[d]{q} &&&& \coctrl{0}\wire[d]{q} & \gate[2]{\Sigma^{U}} & \coctrl{0}\wire[d]{q} & \\
        & \gate{\bigvec{T^{U}}^\dagger} & \ghost{\Sigma^U} & \gate{\bigvec{S^{U}}^\dagger} &&&& \gate{\bigvec{S^{U}}} & \ghost{\Sigma^U} & \gate{\bigvec{T^{U}}} & \\
        & \ctrl{0}\wire[u]{q} & \ctrl{0}\wire[u]{q} & \ctrl{0}\wire[u]{q} & \coctrl{0}\wire[d]{q} & \gate[2]{\Sigma^V} & \coctrl{0}\wire[d]{q} & \ctrl{0}\wire[u]{q} & \ctrl{0}\wire[u]{q}& \ctrl{0}\wire[u]{q} & \\
        &&&& \gate{\bigvec{S^V}} & \ghost{\Sigma^V} & \gate{\bigvec{T^V}} &&&&
    \end{quantikz}
    $$
    We multiply on both the left and right by
    $\begin{quantikz}[wire types = {q,b,q,b}, classical gap = 2pt]
        & \coctrl{0}\wire[d]{q} & \coctrl{0}\wire[d]{q} & \\
        & \gate{\bigvec{S^{U}}} & \gate{\bigvec{S^{U}}^\dagger} & \\
        & \octrl{-1} & \octrl{-1} &
    \end{quantikz}$
    which is the identity.
    Then we commute parts of the circuit through the closed controls to get
    \begin{align}
        W = \begin{quantikz}[wire types = {q,b,q,b}, classical gap = 2pt]
            & \coctrl{0}\wire[d]{q} & \coctrl{0}\wire[d]{q} & \gate[2]{\Sigma^{U\dagger}} & \coctrl{0}\wire[d]{q} &&&& \coctrl{0}\wire[d]{q} & \gate[2]{\Sigma^{U}} & \coctrl{0}\wire[d]{q} & \coctrl{0}\wire[d]{q} & \\
            & \gate{\bigvec{T^{U}}^\dagger} & \gate{\bigvec{S^{U}}} & \ghost{\Sigma^U} & \gate{\bigvec{S^{U}}^\dagger} &&&& \gate{\bigvec{S^{U}}} & \ghost{\Sigma^U} & \gate{\bigvec{S^{U}}^\dagger} & \gate{\bigvec{T^U}} & \\
            & \ctrl{0}\wire[u]{q} & \octrl{-1} & \ctrl{0}\wire[u]{q} && \coctrl{0}\wire[d]{q} & \gate[2]{\Sigma^V} & \coctrl{0}\wire[d]{q} && \ctrl{0}\wire[u]{q} & \octrl{0}\wire[u]{q} & \ctrl{-1} & \\
            &&&&& \gate{\bigvec{S^V}} & \ghost{\Sigma^V} & \gate{\bigvec{T^V}} &&&&&
        \end{quantikz}
    \end{align}
    The center $\bigvec {S^U}$ terms cancel, the $\bigvec{S^V}$ and $\bigvec{T^V}$ terms commute to the outside,
    and the $\bigvec{S^U}$ and $\bigvec{T^U}$ terms combine into $\bigvec{R^U}$ to get
    \begin{align}
        W = \begin{quantikz}[wire types = {q,b,q,b}, classical gap = 2pt]
            && \coctrl{0}\wire[d]{q} & \gate[2]{\Sigma^{U\dagger}} && \gate[2]{\Sigma^{U}} & \coctrl{0}\wire[d]{q} && \\
            && \gate{\bigvec{ R^{U}}^\dagger} & \ghost{\Sigma^U} && \ghost{\Sigma^U} & \gate{\bigvec{ R^U}} && \\
            & \coctrl{0}\wire[d]{q} & \coctrl{0}\wire[u]{q} & \ctrl{-1} & \gate[2]{\Sigma^V} & \ctrl{-1} & \coctrl{0}\wire[u]{q} & \coctrl{0}\wire[d]{q} & \\
            & \gate{\bigvec{S^V}} &&& \ghost{\Sigma^V} &&& \gate{\bigvec{T^V}} &
        \end{quantikz}
    \end{align}
    which confirms the factorization.
\end{proof}

\subsubsection{Valleys of $\Sigma$ matrices}

\begin{lemma}
\label{lem:SigmaValley}
    Let $\Sigma^U = \begin{pmatrix}
        \Sigma_1^U & \Sigma_2^U \\ -\Sigma_2^U & \Sigma_1^U
    \end{pmatrix}$ be a unitary matrix where $\Sigma_1^U$ and $\Sigma_2^U$ are diagonal and with nonnegative entries, and let $\Sigma^V$ be similarly defined.
    Given a valley circuit $W(\Sigma)$ of $\Sigma^U$ and $\Sigma^V$ in accordance with
    \begin{align}
        W(\Sigma) = \begin{quantikz}[wire types = {q,b,q,b}, classical gap = 2pt]
            & \gate[2]{\Sigma^{U\dagger}} && \gate[2]{\Sigma^{U}} & \\
            & \ghost{\Sigma^U} && \ghost{\Sigma^U} & \\
            & \ctrl{-1} & \gate[2]{\Sigma^V} & \ctrl{-1} & \\
            && \ghost{\Sigma^V} &&
        \end{quantikz},
    \end{align}
    a CS Decomposition of $W(\Sigma)$ is given by

    \begin{align}
        \Sigma_2^{W(\Sigma)} := \begin{quantikz}[wire types = {b,q,b}, classical gap = 2pt]
            & \gate{\Sigma_2^U} & \\
            && \\
            & \gate{\Sigma_2^V} &
        \end{quantikz}
        \qquad \text{and} \qquad
        \Sigma_1^{W(\Sigma)} := \sqrt{I - (\Sigma_2^{W(\Sigma)})^2}
        \\
        \bigvec{S^{W(\Sigma)}} = \begin{quantikz}[wire types = {q,b,q,b}, classical gap = 2pt]
            && \octrl{2} & \\
            & \coctrl{0}\wire[d]{q} && \\
            & \gate{\bigvec{L}^\dagger} & \gate{Z} & \\
            & \coctrl{0}\wire[u]{q} &&
        \end{quantikz}
        \qquad \text{and} \qquad
        \bigvec{T^{W(\Sigma)}} = \begin{quantikz}[wire types = {q,b,q,b}, classical gap = 2pt]
            & \ctrl{2} &&& \\
            && \coctrl{0}\wire[d]{q} && \\
            & \gate{Z} & \gate{\bigvec{L}} & \gate{X} & \\
            && \coctrl{0}\wire[u]{q} &&
        \end{quantikz}
    \end{align}
    where $\bigvec{L}$ is the list of $\dim W/4$ one-qubit unitaries given by  \Cref{eq:Ljformula}.
\end{lemma}
\begin{proof}
    We write $W(\Sigma)$ as a block  $ 2 \times 2$ matrix, based on inputs and outputs on the middle wire.
    This allows us to write $W(\Sigma)$ as the sum of the $4$ blocks.
    We will use  a matrix $\ketbra{a}{b}$
    on the middle wire to produce the block which is selected.
    The sum of the four blocks can be written:
    \begin{align*}
        W(\Sigma) =
        \begin{quantikz}[wire types = {q,b,q,b}, classical gap = 2pt]
            & \ghost{\Sigma^U} & \\
            & \ghost{\Sigma^U} & \\
            & \gate{\ketbra00} & \\
            & \gate{\Sigma_1^V} &
        \end{quantikz}
        \ + \
        \begin{quantikz}[wire types = {q,b,q,b}, classical gap = 2pt]
            & \ghost{\Sigma^U} & \\
            & \ghost{\Sigma^U} & \\
            & \gate{\ketbra11} & \\
            & \gate{\Sigma_1^V} &
        \end{quantikz}
        \ + \
        \begin{quantikz}[wire types = {q,b,q,b}, classical gap = 2pt]
            & \gate[2]{\Sigma^U} & \\
            & \ghost{\Sigma^U} & \\
            & \gate{\ketbra01} & \\
            & \gate{\Sigma_2^V} &
        \end{quantikz}
        \ + \
        \begin{quantikz}[wire types = {q,b,q,b}, classical gap = 2pt]
            & \gate[2]{\Sigma^{U\dagger}} & \\
            & \ghost{\Sigma^U} & \\
            & \gate{\ketbra10} & \\
            & \gate{-\Sigma_2^V} &
        \end{quantikz}
    \end{align*}

We next consider the blocks of $W(\Sigma)$ individually. We can express $ W(\Sigma)$ naturally as the block matrix
    \begin{align}
        W(\Sigma) = \begin{pmatrix}
            W(\Sigma)_{00} & W(\Sigma)_{01} \\
            W(\Sigma)_{10} & W(\Sigma)_{11}
        \end{pmatrix}
    \end{align}
    and we now want to diagonalize the blocks of $W(\Sigma)$ simultaneously to obtain the diagonal matrices
    $(\Sigma^{W(\Sigma)})_{i,j}$; with $i,j= 0,1$.
    Note that each $W(\Sigma)_{ij}$ is unitary only in highly degenerate cases.
    First, we start by analyzing the off-diagonal blocks.

\bs

\noindent
    {\bf Off-diagonal blocks.}
    $W(\Sigma)_{01}$ is the off-diagonal block where we
    take $\bra0$ on the left and take  $\ket1$ on the right of the top wire.
    With the identity on the top wire, the first two terms of $W(\Sigma)_{01}$ are $0$ and we are left with
    \begin{align}
    \label{eq:WSigma01}
        W(\Sigma)_{01} = \begin{quantikz}[wire types = {q,b,q,b}, classical gap = 2pt]
            \bra0 & \gate[4]{W(\Sigma)} & \ket{1} \\
            & \ghost{W} & \\
            & \ghost{W} & \\
            & \ghost{W} &
        \end{quantikz}
        =
        \begin{quantikz}[wire types = {b,q,b}, classical gap = 2pt]
            & \gate{\Sigma_2^U} & \\
            & \gate{\ketbra01} & \\
            & \gate{\Sigma_2^V} &
        \end{quantikz} +
        \begin{quantikz}[wire types = {b,q,b}, classical gap = 2pt]
            & \gate{-\Sigma_2^U} & \\
            & \gate{\ketbra10} & \\
            & \gate{-\Sigma_2^V} &
        \end{quantikz}
        =
        \begin{quantikz}[wire types = {b,q,b}, classical gap = 2pt]
            & \gate{\Sigma_2^U} & \\
            & \gate{X} & \\
            & \gate{\Sigma_2^V} &
        \end{quantikz}
        =
        \begin{quantikz}[wire types = {b,q,b}, classical gap = 2pt]
            & \gate[3]{\Sigma_2^{W(\Sigma)}} && \\
            && \gate{X} & \\
            &&&
        \end{quantikz}
    \end{align}
    because $\ketbra01 + \ketbra10 = X$.

    We can perform similar operations to find $W(\Sigma)_{10}$
    \begin{align}
    \label{eq:WSigma10}
        W(\Sigma)_{10} =
        \begin{quantikz}[wire types = {q,b,q,b}, classical gap = 2pt]
            \bra1 & \gate[4]{W(\Sigma)} & \ket{0} \\
            & \ghost{W} & \\
            & \ghost{W} & \\
            & \ghost{W} &
        \end{quantikz}
        =
        \begin{quantikz}[wire types = {b,q,b}, classical gap = 2pt]
            & \gate{-\Sigma_2^U} & \\
            & \gate{\ketbra01} & \\
            & \gate{\Sigma_2^V} &
        \end{quantikz} +
        \begin{quantikz}[wire types = {b,q,b}, classical gap = 2pt]
            & \gate{\Sigma_2^U} & \\
            & \gate{\ketbra10} & \\
            & \gate{-\Sigma_2^V} &
        \end{quantikz}
        =
        \begin{quantikz}[wire types = {b,q,b}, classical gap = 2pt]
            & \gate{\Sigma_2^U} & \\
            & \gate{X} & \\
            & \gate{-\Sigma_2^V} &
        \end{quantikz}
        =
        \begin{quantikz}[wire types = {b,q,b}, classical gap = 2pt]
            & \gate[3]{-\Sigma_2^{W(\Sigma)}} && \\
            && \gate{X} & \\
            &&&
        \end{quantikz}
    \end{align}
    This concludes the proof that the off diagonal blocks are themselves diagonal matrices multiplied by an $X$ gate on the middle wire.

    \noindent
    {\bf Diagonal blocks.}
    Next, we consider the diagonal blocks. First, we observe that $W(\Sigma)_{00}$ is the same as $W(\Sigma)_{11}$ from the fact that the diagonal blocks of $\Sigma^U$ and $I$ are equal. WLOG, consider the $W(\Sigma)_{00}$ block. We have
    \begin{align}
        W(\Sigma)_{00} = \begin{quantikz}[wire types = {b,q,b}, classical gap = 2pt]
            & \ghost{\Sigma^U} & \\
            & \gate{\ketbra00} & \\
            & \gate{\Sigma_1^V} &
        \end{quantikz}
        +
       \begin{quantikz}[wire types = {b,q,b}, classical gap = 2pt]
            & \ghost{\Sigma^U} & \\
            & \gate{\ketbra11} & \\
            & \gate{\Sigma_1^V} &
        \end{quantikz}
        +
        \begin{quantikz}[wire types = {b,q,b}, classical gap = 2pt]
            & \gate{\Sigma_1^U} & \\
            & \gate{\ketbra01} & \\
            & \gate{\Sigma_2^V} &
        \end{quantikz}
        +
        \begin{quantikz}[wire types = {b,q,b}, classical gap = 2pt]
            & \gate{\Sigma_1^U} & \\
            & \gate{\ketbra10} & \\
            & \gate{-\Sigma_2^V} &
        \end{quantikz}
    \end{align}
    We can combine the first two terms as $\ketbra00 + \ketbra11 = I_2$ and
    we can combine the second two terms as $\ketbra01 - \ketbra10 = ZX$.
    $W(\Sigma)_{00}$ can then be written as
    \begin{align}
    \label{eq:WSigma00}
        W(\Sigma)_{00} = \begin{quantikz}[wire types = {b,q,b}, classical gap = 2pt]
            & \ghost{\Sigma} & \\
            & \ghost{X} & \\
            & \gate{\Sigma_1^V} &
        \end{quantikz} + \begin{quantikz}[wire types = {b,q,b}, classical gap = 2pt]
            & \gate{\Sigma_1^U} & \\
            & \gate{ZX} & \\
            & \gate{\Sigma_2^V} &
        \end{quantikz}
    \end{align}
    We observe that $W(\Sigma)_{00}$ is diagonal except for the permutation $ZX$ on the middle wire.

    Consequently, we have
    \begin{align}
    \left(\bra{\qone} \otimes I_2 \otimes \bra{\qtwo}\right) W(\Sigma)_{00}\left( \ket{\tilde{q}^{\uparrow}} \otimes I_2 \otimes \ket{\tilde{q}^{\downarrow}} \right)= 0
    \end{align}
    whenever $\qone \neq \tilde{q}^{\uparrow}$ or $\qtwo \neq \tilde{q}^{\downarrow}$.

    These vanishing cross terms mean that we can write $W(\Sigma)_{00}$ as a multiplexer on the middle wire: in particular we have
    \begin{align*}
        W(\Sigma)_{00} &= \sum_{\qone,\qtwo} \left( \ketbra{\qone}{\qone} \otimes I_2 \otimes \ketbra{\qtwo}{\qtwo} \right)  W(\Sigma)_{00} \left( \ketbra{\qone}{\qone} \otimes I_2 \otimes \ketbra{\qtwo}{\qtwo} \right) \\
        &= \sum_{\qone,\qtwo}  \ketbra{\qone}{\qone} \otimes B_\qonetwo \otimes \ketbra{\qtwo}{\qtwo}
    \end{align*}
    where we have defined $B_\qonetwo$ to be the compression of $W(\Sigma)_{00}$ from above by computational basis state $\qone$ and below by $\qtwo$, so
    \begin{align}
        B_\qonetwo = \left(\bra{\qone} \otimes I_2 \otimes \bra{\qtwo} \right) W(\Sigma)_{00} \left(\ket{\qone} \otimes I_2 \otimes \ket{\qtwo} \right)
        = a_\qonetwo I_2 + b_\qonetwo ZX
    \end{align}
    using \Cref{eq:WSigma00}.
    Here
      $ a_\qonetwo = \bra{\qtwo}\Sigma_1^V \ket{\qtwo} \ \text{ and } \  b_\qonetwo = \bra{\qone}\Sigma_1^U \ket{\qone} \bra{\qtwo}\Sigma_2^V \ket{\qtwo},
      $
    as in \Cref{eq:aqbq}.
    Letting  $\bigvec B$ denote the list of $B_\qonetwo$s we can write $ W(\Sigma)_{00}$ as the multiplexer
   \begin{align}
        W(\Sigma)_{00} = \begin{quantikz}[wire types = {b,q,b}, classical gap = 2pt]
            & \coctrl{0}\wire[d]{q} & \\
            & \gate{\bigvec B} & \\
            & \coctrl{0} \wire[u]{q} &
        \end{quantikz}.
    \end{align}

    As seen in \Cref{eq:WSigma01} and \Cref{eq:WSigma10}, multiplying by an $X$ gate on the middle wire gives $W(\Sigma)_{01}X = \Sigma_2^W$ and $W(\Sigma)_{10}X = -\Sigma_2^W$. These are the desired off-diagonal blocks. This suggests multiplying all of $W(\Sigma)$, including its diagonal blocks, by $X$ on the middle wire, which motivates defining
    $\bigvec{B^W}$ as
    \begin{align}
    \label{eq:defBW}
        \begin{quantikz}[wire types = {b,q,b}, classical gap = 2pt]
            & \coctrl{0}\wire[d]{q} & \\
            & \gate{\bigvec{B^W}} & \\
            & \coctrl{0}\wire[u]{q} &
        \end{quantikz}
        :=
        \begin{quantikz}[wire types = {b,q,b}, classical gap = 2pt]
            & \coctrl{0}\wire[d]{q} && \\
            & \gate{\bigvec B} & \gate{X} & \\
            & \coctrl{0}\wire[u]{q} &&
        \end{quantikz}
        =
        \begin{quantikz}[wire types = {b,q,b}, classical gap = 2pt]
            & \gate[3]{W(\Sigma)_{00}} && \\
            && \gate{X} & \\
            &&&
        \end{quantikz}
        =
        \begin{quantikz}[wire types = {b,q,b}, classical gap = 2pt]
            & \ghost{\Sigma} & \\
            & \gate{X} & \\
            & \gate{\Sigma_1^V} &
        \end{quantikz} + \begin{quantikz}[wire types = {b,q,b}, classical gap = 2pt]
            & \gate{\Sigma_1^U} & \\
            & \gate{Z} & \\
            & \gate{\Sigma_2^V} &
        \end{quantikz}
    \end{align}
so
$\bigvec {B^W}$ is a list of $B^W_\qonetwo := B_\qonetwo X$, that is
$$B^W_\qonetwo = \begin{pmatrix}
    b_\qonetwo & a_\qonetwo \\ a_\qonetwo & -b_\qonetwo
\end{pmatrix}
= a_\qonetwo X + b_\qonetwo Z
.$$
        Its eigenvalues are positive and negative $c_\qonetwo$ where $c_\qonetwo = \sqrt{a_\qonetwo ^2 + b_\qonetwo^2}$. Note that $a_\qonetwo$ and $b_\qonetwo$ are non-negative because the $\Sigma$'s in the circuit are non-negative.
        We claim that the matrix $\bigvec{L}$ in \Cref{eq:Ljformula} diagonalizes $B^W_\qonetwo$ (proved in \Cref{lem:LstDef}) so that

    \begin{align}
        B^W_\qonetwo = L_\qonetwo^\dagger \begin{pmatrix}
            c_\qonetwo & 0 \\ 0 & -c_\qonetwo
        \end{pmatrix} L_\qonetwo = L_\qonetwo^\dagger c_\qonetwo Z L_\qonetwo
    \end{align}

    We can then form the multiplexer $\bigvec L$ as a list of $L_\qonetwo$ so
    \begin{align}
    \label{eq:BW}
        \begin{quantikz}[wire types = {b,q,b}, classical gap = 2pt]
            & \coctrl{0}\wire[d]{q} & \\
            & \gate{\bigvec{B^W}} & \\
            & \coctrl{0}\wire[u]{q} &
        \end{quantikz}
        =
        \begin{quantikz}[wire types = {b,q,b}, classical gap = 2pt]
            & \coctrl{0}\wire[d]{q} & \coctrl{0}\wire[d]{q} && \coctrl{0}\wire[d]{q} & \\
            & \gate{\bigvec{L}^\dagger} & \gate{\bigvec C} & \gate{Z} & \gate{\bigvec{L}} & \\
            & \coctrl{0}\wire[u]{q} & \coctrl{0}\wire[u]{q} && \coctrl{0}\wire[u]{q} &
        \end{quantikz}
    \end{align}
    where $\bigvec C$ is a list of $c_\qonetwo I$.  Let
    \begin{align}
        \begin{quantikz}[wire types = {b,q,b}, classical gap = 2pt]
            & \gate[3]{C} & \\
            && \\
            &&
        \end{quantikz}
        =
        \begin{quantikz}[wire types = {b,q,b}, classical gap = 2pt]
            & \coctrl{0}\wire[d]{q} & \\
            & \gate{\bigvec C} & \\
            & \coctrl{0}\wire[u]{q} &
        \end{quantikz}
    \end{align}
    Notably, $C$ is a non-negative real diagonal matrix as each $c_\qonetwo$ is non-negative real.

    \bs

    \noindent \textbf{Proof that the formulas in \Cref{lem:SigmaValley} give a
 CS Decomposition for $W(\Sigma)$}

    In terms of circuits what we want to show is
    \begin{align}
        W(\Sigma)
        =
        \begin{quantikz}[wire types = {q,b,q,b}, classical gap = 2pt]
            && \octrl{2} & \gate[4]{\Sigma^{W(\Sigma)}} & \ctrl{2} &&& \\
            & \coctrl{0}\wire[d]{q} &&&& \coctrl{0}\wire[d]{q} && \\
            & \gate{\bigvec{L^\dagger}} & \gate{Z} && \gate{Z} & \gate{\bigvec{L}} & \gate{X} & \\
            & \coctrl{0}\wire[u]{q} &&&& \coctrl{0}\wire[u]{q} &&
        \end{quantikz}
    \end{align}
    We can move $\bigvec{L}$ and $X$ circuits to the other side to get that the CS Decomposition is equivalent to
    \begin{align}
    \label{eq:ShallowCSConfirmation}
        \begin{quantikz}[wire types = {q,b,q,b}, classical gap = 2pt]
            && \gate[4]{W(\Sigma)} &&& \\
            & \coctrl{0}\wire[d]{q} &&& \coctrl{0}\wire[d]{q} & \\
            & \gate{\bigvec L} && \gate{X} & \gate{\bigvec{L^\dagger}} & \\
            & \coctrl{0}\wire[u]{q} &&& \coctrl{0}\wire[u]{q} &
        \end{quantikz}
        =
        \scalebox{1.2}{
        \begin{quantikz}[wire types = {q,b,q,b}, classical gap = 2pt]
            & \octrl{2} & \gate[4]{\Sigma^{W(\Sigma)}} & \ctrl{2} & \\
            &&&& \\
            & \gate{Z} && \gate{Z} & \\
            &&&&
        \end{quantikz}
        }
    \end{align}
    \bs
    Now, we will prove \Cref{eq:ShallowCSConfirmation}. We start by analyzing the blocks of the right hand side. Afterwards, we will show the left hand side's blocks are equal to the right hand side's blocks.

    \bs
    \noindent
    \textbf{Off-Diagonal Blocks for the RHS}
    \quad
    For the off-diagonal blocks, the input is different from the output, so either both
    $\ITIdim$
    are activated or neither is activated.
    Abbreviate $\ITIdim$ to $I \otimes Z \otimes I$,
    since the dimensions will be obvious from context.

    In the $10$ block case, neither $\ITI$ is activated, so the remaining circuit is $-\Sigma^{W(\Sigma)}_2$.
    In the case of the ${01}$ block, both $I \otimes Z \otimes I$ are activated, they commute with the diagonal matrix  $\Sigma_2^{W(\Sigma)}$, so
    \begin{align}
        \begin{quantikz}[wire types = {b,q,b}, classical gap = 2pt]
            && \gate[3]{\Sigma^{W(\Sigma)}_2} && \\
            & \gate{Z} && \gate{Z} &\\
            &&&&
        \end{quantikz}
        =
        \begin{quantikz}[wire types = {b,q,b}, classical gap = 2pt]
            && \gate{\Sigma^U_2} && \\
            & \gate{Z} && \gate{Z} &\\
            &&\gate{\Sigma_2^V}&&
        \end{quantikz}
        =
        \begin{quantikz}[wire types = {b,q,b}, classical gap = 2pt]
            & \gate{\Sigma^U_2} & \\
            && \\
            &\gate{\Sigma_2^V}&
        \end{quantikz}
        =
        \Sigma_2^{W(\Sigma)}.
    \end{align}
    The $01$ block is $\Sigma_2^{W(\Sigma)}$ and the $10$ block is $-\Sigma_2^{W(\Sigma)}$.
    \\

    \textbf{Diagonal Blocks for the RHS of \Cref{eq:ShallowCSConfirmation}}
    \quad
    For the diagonal blocks, the input is equal to the output, so we have exactly one of the $I \otimes Z \otimes I$ gates applied to each $\Sigma_1^{W(\Sigma)}$. However,
    \begin{align}
        \Sigma_1^{W(\Sigma)} = \sqrt{I - (\Sigma_2^{W(\Sigma)})^2}
    \end{align}
    so $\Sigma_1^{W(\Sigma)}$ shares the $I_2$ on the middle wire. $Z$ commutes with $I_2$ so $I \otimes Z \otimes I$ commutes with $\Sigma_1^{W(\Sigma)}$ and the diagonal blocks for the right hand side is just
    $\Sigma_1^{W(\Sigma)} \ITI $.
    Putting the diagonal and off-diagonal blocks together,
    the RHS of \Cref{eq:ShallowCSConfirmation} is
    \begin{align}
    \label{eq:ShallowCSConfirmationRHS}
        \begin{pmatrix}
            \Sigma_1^{W(\Sigma)} (\ITI )
            & \Sigma_2^{W(\Sigma)} \\
            -\Sigma_2^{W(\Sigma)} & \Sigma_1^{W(\Sigma)} ( \ITI ).
        \end{pmatrix}
    \end{align}
    All that is left is to show the left hand side is equal.

\bs
    \noindent \textbf{Off-Diagonal Blocks for the LHS of \Cref{eq:ShallowCSConfirmation}}
\quad
    From \Cref{eq:WSigma01} and \Cref{eq:WSigma10}, the product of $W(\Sigma)$ and $X$ on the off-diagonal blocks gives $\Sigma_2^{W(\Sigma)}$ and $-\Sigma_2^{W(\Sigma)}$ for the ${01}$ and ${10}$ blocks.
    If we then conjugate these $\pm \Sigma_2^{W(\Sigma)}$ by $\bigvec L$,
    it suffices to consider conjugating just $\Sigma_2^{W(\Sigma)}$ by $\bigvec L$.
    Since \begin{align}
        \Sigma_2^{W(\Sigma)} = \Sigma_2^U \otimes I_2 \otimes \Sigma_2^V
    \end{align} has $I_2$ in the middle wire, conjugating \begin{align}
        \begin{quantikz}[wire types ={b,q,b}, classical gap = 2pt]
            & \coctrl{0}\wire[d]{q} & \gate[3]{\Sigma_2^{W(\Sigma)}} & \coctrl{0}\wire[d]{q} & \\
            & \gate{\bigvec{L}} && \gate{\bigvec{L^\dagger}} && \\
            & \coctrl{0}\wire[u]{q} && \coctrl{0}\wire[u]{q} &
        \end{quantikz} = \begin{quantikz}[wire types ={b,q,b}, classical gap = 2pt]
            & \coctrl{0}\wire[d]{q} & \gate{\Sigma_2^U} & \coctrl{0}\wire[d]{q} & \\
            & \gate{\bigvec{L}} && \gate{\bigvec{L^\dagger}} && \\
            & \coctrl{0}\wire[u]{q} & \gate{\Sigma_2^V}& \coctrl{0}\wire[u]{q} &
        \end{quantikz} =
        \begin{quantikz}[wire types ={b,q,b}, classical gap = 2pt]
            & \gate{\Sigma_2^U} & \\
            && \\
            & \gate{\Sigma_2^V} &
        \end{quantikz} =\Sigma_2^{W(\Sigma)}
    \end{align}
    as the $\Sigma_2$ are all diagonal.
    Thus, on the left hand side the off-diagonal blocks are simply the off-diagonal blocks $\Sigma_2^{W(\Sigma)}$ and $-\Sigma_2^{W(\Sigma)}$ from the $W(\Sigma)_{01}$ and $W(\Sigma)_{10}$. Checking with \Cref{eq:ShallowCSConfirmationRHS}, we see that the off-diagonal blocks of \Cref{eq:ShallowCSConfirmation} are equal.

    \noindent \textbf{Diagonal Blocks of the LHS of \Cref{eq:ShallowCSConfirmation}}
    Now we move onto the diagonal blocks. We know that on the diagonal blocks, the product of $W(\Sigma)_{00}$ and $W(\Sigma)_{11}$ by $I \otimes X \otimes I$
    is defined as $\bigvec{B^W}$. From \Cref{eq:BW} conjugating by $\bigvec{L}$ gives
    \begin{align}
        \begin{quantikz}[wire types = {b,q,b}, classical gap = 2pt]
            & \coctrl{0}\wire[d]{q} & \coctrl{0}\wire[d]{q} & \coctrl{0}\wire[d]{q} & \\
            & \gate{\bigvec{L}} & \gate{\bigvec{B^W}} & \gate{\bigvec{L^\dagger}} & \\
            & \coctrl{0}\wire[u]{q} & \coctrl{0}\wire[u]{q} & \coctrl{0}\wire[u]{q} &
        \end{quantikz}
        =
        \begin{quantikz}[wire types = {b,q,b}, classical gap = 2pt]
            & \gate[3]{C} && \\
            && \gate{Z} & \\
            & &&
        \end{quantikz}
    \end{align}
    where $C$ is a non-negative real diagonal matrix (because $\bigvec L$ diagonalizes $\bigvec{B^W}$ to a scalar multiple of $Z$).
    Now, we make use of the fact that we know the off-diagonal blocks of the LHS of \Cref{eq:ShallowCSConfirmation} are $\pm \Sigma_2^{W(\Sigma)}$. Since the left hand side is unitary, we know
    \begin{align}
        (\Sigma_2^{W(\Sigma)})^2 + C^2 = I
    \end{align}
    Since
    \begin{align}
        (\Sigma_1^{W(\Sigma)})^2 + (\Sigma_2^{W(\Sigma)})^2 = I
    \end{align}
    as well, we get $|C| = |\Sigma_1^{W(\Sigma)}|$. Moreover, since $C$ and $\Sigma_1^{W(\Sigma)}$ are defined to be non-negative, we get $C = \Sigma_1^{W(\Sigma)}$.
    Thus, the diagonal blocks of the LHS of \Cref{eq:ShallowCSConfirmation} is $\Sigma_1^{W(\Sigma)}(\ITI)$
    which is equal to the diagonal blocks of the RHS given in \Cref{eq:ShallowCSConfirmationRHS}.

    With that, the diagonal blocks and the off-diagonal blocks of the left and right hand side of \Cref{eq:ShallowCSConfirmation} are equal, so we have proven the validity of the CS Decomposition.

    The above proves the lemma, except for \Cref{eq:Ljformula} describing $L_\qonetwo$.
    To prove this formula for $L_\qonetwo$ just use \Cref{lem:LstDef} below.

\end{proof}

    \begin{lemma}
\label{lem:LstDef}
Given non-negative scalars $a$ and $b$,
the equation for $L$
$$ (a X + b Z) = L^\dagger Z \sqrt{a^2 + b^2}L, \quad or \ its \ linear \
equivalent \quad
 L(a X + b Z) = Z \sqrt{a^2 + b^2}L$$
has a unitary solution of the
form $L(a,b)$ which was defined in
\Cref{eq:Ljformula}. Note that if $L$ is a solution, then $DL$ is also a solution where $D$ is any diagonal $2\times 2$ unitary. Note that the only $2 \times 2$ real diagonal unitaries are $\pm I_2$ and $\pm Z$.

\end{lemma}

\proof If $c=0$ then $L=I_2$ is a solution. If $c>0$, put $p=\sqrt{c+b}$ and $q=\sqrt{c-b}$, so $p^2-q^2=2b$ and $pq=a$ as $a\geq0$. Then $L(a,b)=\frac1{\sqrt{2c}}\left(\begin{smallmatrix}p&q\\q&-p\end{smallmatrix}\right)$ is real, symmetric and unitary, and it follows from a calculation that $L\,cZ\,L=aX+bZ$.

The key observation is that $\pm c$ are the eigenvalues of $aX+bZ$. If $L$ is a solution and $D$ is a diagonal $2 \times 2$ unitary, then $DL$ is also a solution.
Since the two eigenvalues $\pm c $ are distinct when $c \neq 0$, each row of $L$ is determined up to a scalar. So when $c \neq 0$,
all solutions have the  form $DL$.

\qed

\subsubsection{Proof of \Cref{prop:CSDecFlippedP}}

\begin{proof}[Proof of \Cref{prop:CSDecFlippedP}]

\Cref{it:shallowValleySigma}, \Cref{it:shallowValleySWTW}, and \Cref{it:shallowValleyR} of \Cref{prop:CSDecFlippedP} follow from taking the formula for $W$ given in \Cref{eq:valleyReductionFormula}, and substituting the valley consisting of $\Sigma^{U \dagger}$, $\Sigma^V$, and $\Sigma^U$ with $\bigvec{S^{W(\Sigma)}}\Sigma^{W(\Sigma)}\bigvec{T^{W(\Sigma)}}$ as defined in \Cref{lem:SigmaValley}.
Note that each gate of $\ourvec{S^W}$ and $\ourvec{T^W}$ is either controlled by the top wire or does not touch the top wire, meaning $\ourvec{S^W}$ and $\ourvec{T^W}$ are multiplexers controlled by the top wire and thus form a valid CS Decomposition of $W$.
Lastly, \Cref{it:shallowValleyL} follows from \Cref{lem:LstDef}.

\end{proof}

\section{A Precomputation Lemma for Multicontrolled Cascades: Deep Valleys}
\label{sec:preCompdeepV}

We have converted cascades to deep valleys. We shall treat deep valleys by breaking them into two pieces, which we did in \Cref{sec:cascadeTOvalley}. And these two pieces constitute a shallow valley. The previous section gave the Precomputation Lemma arising from shallow valleys. In this section, we shall apply this inductively to obtain a powerful  Precomputation Lemma for deep valleys.

Behind this is the
surprising and crucial fact that the CS Decomposition of a valley of multicontrolled 1-qubit unitaries
has very well behaved ingredients. This phenomenon was discovered in and underlies \cite{BWCHSstoc2026}.

\subsection{Notation and Basic Properties of Multicontrolled 1 qubit unitaries}
\label{sec:MC1qbit}

\bs

Given a unitary $U$, we use the notation
$\mathdf{\mcU{U}}$ to denote the unitary $U$ controlled from below by $\tau$ qubits, i.e.
\begin{align}
    \begin{quantikz}[wire types = {b,b}, classical gap = 2pt]
        & \gate[2]{\mcU{U}} &\\
        &&
    \end{quantikz}
    =
    \begin{quantikz}[wire types = {b,b}, classical gap = 2pt]
        & \gate{U} &\\
        & \ctrl{-1} & \rstick{$\tau$ wires}
    \end{quantikz}
\end{align}
For any such unitary, we use the notation $\mathdf{\tauC{U}{}} \in \tauqbit{\tau}$ to indicate the combination of closed and open controls which activate this unitary. Equivalently, we can say the unitary is activated by the computational basis state $\ket{\tauC{U}{}}$. For simplicity we shall henceforth take the $\tauC{U}{}$ to be the bit string of $1$s for every unitary $\mcUs U{}$.

The next two lemmas give simple facts (essentially reformulations)
which shall prove useful.

\begin{lemma}
\label{lem:Umctrl}
For
a $1$-qubit unitary $U$,
    compressing the multicontrol gate $\mcUs U{}$ using $\ket{\tauC U{}}$ on the bottom wires gives
    \begin{align}
    \label{eq:q_U}
        \begin{quantikz}[wire types = {q,b}, classical gap = 2pt]
            & \gate{U} & \\
            \lstick[1]{$\bra{\tauC U{}}$} & \ctrl{-1} & \rstick[1]{$\ket{\tauC U{}}$}
        \end{quantikz}
        =
        \begin{quantikz}[wire types = {q}, classical gap = 2pt]
            & \gate{U} & \\
        \end{quantikz},
    \end{align}
which algebraically is
\begin{align}
\label{eq:Ctblock}
  \mcUs{U}{}   = U \otimes \ket{\tauC{U}{}}\bra{\tauC{U}{}}
    + I_2 \otimes ( I_{2^\tau}- \ket{\tauC{U}{}}\bra{\tauC{U}{}} ) .
\end{align}

\end{lemma}

\begin{proof}

We can determine the entries of $\mcUs{U}{}$ by considering application to computational basis vectors.
    \begin{align}
        \bra{sq_i}\mcUs{U}{}\ket{tq_j} &=
        \begin{cases}
        0 & \quad if \quad i \neq j \\
         \bra s U\ket t =  U_{s, t}&    \quad  if \quad   i = j \ and  \  q_i = \mcq{\mcUs{U}{}}
            \\
            \bra s I \ket t = \delta_{s, t} &   \quad if \quad   i = j \ and  \  q_i \neq  \mcq{\mcUs{U}{}}
        \end{cases}
    \end{align}
where $s,t=0,1$. One can easily see this amounts to the formula \Cref{eq:Ctblock}.

\end{proof}

The adventurous reader who wants more generality could take
$\tauC{U}{}$ to be any bit string in  $\tauqbit{\tau}$ in the forthcoming
explanations.

A CS Decomposition for $\mcUs{U}{}$ can
be written in terms of $\cvsu$, $\mcUs{\Sigma^U}{}$ and $\cvtu$ as follows.

\begin{lemma}
\label{lem:hatCS}
    Given a CS Decomposition of $U$,
    \begin{align}
        U = \begin{quantikz}[wire types ={q,b}, classical gap = 2pt]
            & \coctrl{0}\wire[d]{q} & \gate[2]{\Sigma^U} & \coctrl{0}\wire[d]{q} & \\
            & \gate{\bigvec{S^U}} && \gate{\bigvec{T^U}} &
        \end{quantikz}
    \end{align}
    a CS Decomposition for $\mcUs U{}$ is given as follows:
    \begin{align}
        \mcUs{U}{} = \begin{quantikz}[wire types ={q,b,b}, classical gap = 2pt]
            & \gate[2]{U} & \\
            && \\
             & \ctrl{-1} &
        \end{quantikz}
        =
        \begin{quantikz}[wire types ={q,b,b}, classical gap = 2pt]
            & \coctrl{0}\wire[d]{q} & \gate[2]{\Sigma^U} & \coctrl{0}\wire[d]{q} & \\
            & \gate{\bigvec{S^U}} && \gate{\bigvec{T^U}} & \\
             & \ctrl{-1} & \ctrl{-1} & \ctrl{-1} &
        \end{quantikz}
        =
        \begin{quantikz}[wire types ={q,b,b}, classical gap = 2pt]
            & \coctrl{0}\wire[d]{q} & \gate[3]{\mcUs{\Sigma^U}{}} & \coctrl{0}\wire[d]{q} & \\
            & \gate[2]{\cvsu} && \gate[2]{\cvtu} & \\
             &&&&
        \end{quantikz}
    \end{align}

In words this says:
a natural consequence is that we have a CS Decomposition of $\mcUs U{}$ such that $\bigvec{S^{\mcUs{U}{}}} = \cvsu$, $\bigvec{T^{\mcUs{U}{}}} = \cvtu$ and $\Sigma^{\mcUs{U}{}} = \mcUs{\Sigma^U}{}$.

    We emphasize: the multicontrols activating $U$
    in $\mcUs{U}{}$ are the same as the controls activating $\bigvec{S^U}$, $\Sigma^U$, and $\bigvec{T^U}$ in $\cvsu$, $\mcUs{\Sigma^U}{}$, and $\cvtu$.

\end{lemma}

\begin{proof}
    The proof follows immediately from replacing  $U$ with its CS Decomposition and distributing the bottom controls.
\end{proof}

Note that $\bigvec{S^{\mcUs{U}{}}}$ could be any $\bigvec S$ arising from a CS Decomposition of $\mcUs U{}$. Because of the nonuniqueness of CS Decompositions, not every choice of $\bigvec{S^{\mcUs U{}}}$ will be a multicontrolled unitary. The lemma shows that one choice of $\bigvec{S^{\mcUs U{}}}$ is a multicontrol of $\bigvec{S^U}$.
Moving forward, we will use the lemma to always choose $\bigvec{S^{\mcUs U{}}} = \cvsu$ which is a multicontrolled $\bigvec{S^U}$ with controls coming from below. The same will be done for $\bigvec{T^{\mcUs U{}}}$
and $\Sigma^{\mcUs U{}}$.

\subsection{Formulas for $\Sigma$}

\subsubsection{$\Sigma$ for a multicontrol controlled unitary}
\begin{corollary}
\label{cor:hatcssigma2}
    Let $U$ be a $1$-qubit unitary and
 $\mcUs U{}$ be a multicontrol activated  by $\ket{\tauC U{}}$.

    Then a CS Decomposition for ${\mcUs U{}} $ has $\Sigma$ given by
    \begin{align}
    \label{eq:Sigma1Sigma2Uhat}
        \Sigma_2^{\mcUs U{}} = \Sigma_2^U \ket{\tauC{U}{}}\bra{\tauC{U}{}} \quad \text{and} \quad \Sigma_1^{\mcUs U{}} = I_{2^\tau} + (\Sigma_1^U - 1) \ket{\tauC{U}{}}\bra{\tauC{U}{}}
    \end{align}

\end{corollary}

    For future use, we define $\mathdf{b_U}$ as
    \begin{align*}
       b_U := \Sigma_2^U = \bra{q}\Sigma_2^{\mcUs U{}} \ket{q} \quad where \quad q = \tauC{U}{}.
    \end{align*}

\begin{proof}

    In  \Cref{lem:Umctrl},
    we take $U$ to be $\Sigma^U$.
    \Cref{lem:hatCS} implies  the multicontrols activating $U$
    equal those activating $\Sigma^U$ and
    we get $\Sigma^{\mcUs U{}} = \mcUs{\Sigma^{U}}{}$.
    Note that since $U$ is a $2 \times 2$, $\Sigma_2^U$ is a $1 \times 1$.
    Then, we have that $\Sigma_2^{\mcUs U{}}$ is a matrix with at most one nonzero entry on the diagonal, which would be $b_U$.

    By \Cref{lem:Umctrl},
\begin{align}
 \Sigma^{\mcUs U{}} =
  \mcUs{\Sigma^U}{}   = \Sigma^{U{}} \otimes \ket{\tauC{U}{}}\bra{\tauC{U}{}}
    + I_2 \otimes ( I_{2^\tau}- \ket{\tauC{U}{}}\bra{\tauC{U}{}} ) .
\end{align}
Thus
    \begin{align}
        \bra{sq}\Sigma^{\mcUs U{}}\ket{tq}
        = \begin{cases}
            \delta_{s, t} & q \neq \tauC U{}
            \\
         \bra{s}   \Sigma^U \ket{t}
            & q = \tauC U{}
        \end{cases}
    \end{align}
This says
    \begin{align}
        \bra q\Sigma_1^{\mcUs U{}}\ket q
        = \begin{cases}
            1 & q \neq \tauC U{}
            \\
            \Sigma_1^U
            & q = \tauC U{}
        \end{cases}
        \qquad \text{ and } \qquad
        \bra q\Sigma_2^{\mcUs U{}}\ket q = \begin{cases}
            0 & q \neq \tauC U{}
            \\
            \Sigma_2^U = b_U & q = \tauC U{}
        \end{cases}
    \end{align}

    The equations recover \Cref{eq:Sigma1Sigma2Uhat} and we are done.
\end{proof}

\bs

\subsubsection{Formula for the $\Sigma$ of a deep valley}
\label{sec:SigDeepVal}

For a deep valley $V:=\mc V \tauU$ of $\ell$ many \tjmctrl \ unitaries, let \mathdf{Q(V)} be the set of
indices (bit strings) defined as follows:
\begin{align}
\label{def:QV}
    Q(V) = \{q^{(\ell)} b^{(\ell - 1)}q^{(\ell - 1)}b^{(\ell - 2)} \dots b^{(1)}q^{(1)} \; |
     \ \; q^{(j)} = \mcq{\mcUj j}, \; b^{(j)} \in \{0, 1\}\;, \ \forall j\}
\end{align}

\begin{lemma}
    \label{lem:QVisacontrol}
    Consider a valley $V:=\mc V\tauU$.
    Suppose multiplexer $\bigvec \mtemp$ has the property that for $\mcqset{}{V}$ and some unitary $\mtemp'$, we have for computational basis state $\ket q$
    \begin{align}
        \begin{quantikz}[wire types = {b,b}, classical gap = 2pt]
            & \gate{\bigvec \mtemp} & \\
            \lstick[1]{$\bra q$} & \coctrl{0}\wire[u]{q} & \rstick[1]{$\ket q$}
        \end{quantikz}
        =
        \begin{cases}
            \mtemp' & if \ q \in \mcqset{}{V}
            \\
            I & otherwise
        \end{cases}.
    \end{align}

    Then, $\bigvec \mtemp$ is the multicontrolled:
    \begin{align}
        \label{eq:QVControls}
        \begin{quantikz}[wire types = {b,b}, classical gap = 2pt]
            & \gate{\bigvec \mtemp} & \\
            & \coctrl{0}\wire[u]{q} &
        \end{quantikz}
        =
        \begin{quantikz}[wire types = {b,b}, classical gap = 2pt]
            & \gate{\mtemp'} & \\
            & \ctrl{-1} &
        \end{quantikz}
        =
        \begin{quantikz}[wire types = {b,b,q,b,n,b}, classical gap = 2pt]
            & \gate{\mtemp'} & \\
            & \ctrl{-1} & \rstick{activates on $\ket{q^{(\ell)}} = \ket{\tauCj{\ell}}$} \\
            & \wire[d]{q} & \\
            & \ctrl{-2}\wire[d]{q} & \rstick{activates on $\ket{q^{(\ell - 1)}} = \ket{\tauCj{\ell - 1}}$} \\
            & \vdots & \\
            & \ctrl{-1} & \rstick{activates on $\ket{q^{(1)}} = \ket{\tauCj 1}$}
        \end{quantikz}
    \end{align}
\end{lemma}

\begin{proof}

\Cref{eq:QVControls} is a direct diagram interpretation of \Cref{def:QV}. In the middle diagram of \Cref{eq:QVControls}, the control on the bundle activates on the $q^{(j)}$ wires and ignores the $b^{(j)}$ wires, as the right-hand diagram makes explicit; this convention is restated after \Cref{lem:SigmaVisMC}.

\end{proof}

Here, the $\mcUs U{}$ notation extends to also allow for controlled gates in which wires are skipped. $\tau$ will refer to the number of wires that are controlled. In the case of the valley, this means $\Sigma^V$ is $\mcUs {\Sigma'}{}$ where $\tau = \sum_j \tau_j$ in spite of spanning over $\ell - 1$ additional wires.
    \begin{lemma}
    \label{lem:SigmaVisMC}
    Let $V$ be a valley $\mc V\tauU$ of
    \tjmctrl \ unitaries $(\mcUj{\ell}, \mcUj{\ell - 1}, ..., \mcUj{1})$.

    Construct $\Sigma_2^V$ by making the choice of the CS Decomposition of each constituent $C_{\tau_j}U^{(j)}$ as in \Cref{lem:hatCS} and construct the CS Decomposition of the deep valley $V$ recursively using \Cref{prop:CSDecFlippedP}.

    Then, $\Sigma^V$ is equivalent to a $2 \times 2$ matrix $\Sigma'$ controlled from below. i.e.
    \begin{align}
    \label{eq:SigmaV}
        \Sigma^V = \begin{quantikz}[wire types = {q, b}, classical gap = 2pt]
            & \gate{\Sigma'} &
            \\
            & \ctrl{-1} &
        \end{quantikz}
        \quad \text{ where } \quad \Sigma' = \begin{pmatrix}
            \sqrt{1 - b_V^2} & b_V
            \\
            -b_V & \sqrt{1 - b_V^2}
        \end{pmatrix}
        \quad \text{ and } \quad b_V = \prod_{j = 1}^\ell \Sigma_2^{U^{(j)}}
    \end{align}
   The multicontrol on $\Sigma'$ is given by \Cref{lem:QVisacontrol}.

\end{lemma}

\begin{proof}
We begin by analyzing the $\Sigma^V$ element in the CS Decomposition of our deep valley $V = \mc V\tauU$.
From \Cref{prop:CSDecFlippedP} Item 1, we get the formula
\begin{align}
    \Sigma_2^W = \Sigma_2^U \otimes I_2 \otimes \Sigma_2^V
\end{align}
for shallow valley $W$ with $U$ and $V$ as components.
Setting valley $V = \mc V\tauU$ to be our shallow valley with components $\mcUj{\ell}$ and $V^\circ = \mc V(\ourvec\tau^\circ, \ourvec U^\circ)$ where $(\ourvec \tau^\circ, \ourvec U^\circ)$ is the list of \tjmctrl \ unitaries up to $\ell - 1$, then
\begin{align}
    \Sigma_2^V = \Sigma_2^{\mcUj{\ell}} \otimes I_2 \otimes \Sigma_2^{V^\circ}
\end{align}
By recursively applying the $\Sigma_2$ formula on $V^\circ$, we get
\begin{align}
    \Sigma_2^V = \Sigma_2^{\mcUj{\ell}} \otimes \bigotimes_{j = 1}^{\ell - 1} (I_2 \otimes \Sigma_2^{\mcUj{\ell - j}}),
\end{align}
that is
\begin{align}
    \Sigma_2^V = \Sigma_2^{\mcUj {\ell}} \otimes I_2 \otimes \Sigma_2^{\mcUj{\ell - 1}} \otimes ... \otimes I_2 \otimes \Sigma_2^{\mcUj{1}}
\end{align}

We know $\Sigma_1^V = \sqrt{I - (\Sigma_2^V)^2}$ and we can start to analyze $\Sigma^V$ compressed by computational basis states $\ket q$ by analyzing the compressions of $\Sigma_2^V$. First, we can observe that for computational basis state
\begin{align}
    q = q^{(\ell)} b^{(\ell - 1)}q^{(\ell - 1)}b^{(\ell - 2)} \dots b^{(1)}q^{(1)},
\end{align}
we get
\begin{align}
    \bra q \Sigma_2^V\ket q = \bra{q^{(\ell)}} \Sigma_2^{\mcUj{\ell}}\ket{q^{(\ell)}} \ \prod_{j = 1}^{\ell - 1} \bra {b^{(\ell - j)}} \ I_2 \ \ket{b^{(\ell - j)}} \bra {q^{(\ell - j)}} \ \Sigma_2^{\mcUj{\ell - j}} \ket{q^{(\ell - j)}}.
\end{align}

Each $\bra{b^{(j)}}I \ket{b^{(j)}} = 1$ and $\bra{q^{(j)}}\Sigma_2^{\mcUj{j}}\ket{q^{(j)}} = \Sigma_2^{U^{(j)}}\delta_{\tauCj{j},q^{(j)}}$. Therefore, we get
\begin{align}
    \bra q \Sigma_2^V \ket q = \prod_{j = 1}^\ell \Sigma_2^{U^{(j)}} \delta_{\tauCj{j}, q^{(j)}}.
\end{align}
We can observe that if $q \notin \mcqset{}{V}$ then $\bra q \Sigma_2^V \ket q = 0$ and if $q \in \mcqset{}{V}$ then $\bra q \Sigma_2^V \ket q = \prod_{j = 1}^\ell \Sigma_2^{U^{(j)}}$.
Thus, letting $b_V = \prod_{j = 1}^\ell \Sigma_2^{U^{(j)}}$ and using that $\Sigma_1^V = \sqrt{I - (\Sigma_2^V)^2}$, we can see
\begin{align}
    \begin{quantikz}[wire types = {q,b}, classical gap = 2pt]
        & \gate[2]{\Sigma^V} &
        \\
        \lstick[1]{$\bra q$} && \rstick[1]{$\ket q$}
    \end{quantikz} =
    \begin{cases}
        \begin{pmatrix}
        \sqrt{1 - b_V^2} & b_V \\ -b_V & \sqrt{1 - b_V^2}
    \end{pmatrix} =: \Sigma' & q \in \mcqset{}{V} \\
    I & q \notin \mcqset{}{V}
    \end{cases}
\end{align}
By \Cref{lem:QVisacontrol}, this means that $\Sigma^V$ is a multicontrol gate with
\begin{align}
\label{eq:SigmaVControls}
    \begin{quantikz}[wire types = {q,b}, classical gap = 2pt]
        & \gate[2]{\Sigma^V} & \\
        & &
    \end{quantikz}
    =
    \begin{quantikz}[wire types = {q,b}, classical gap = 2pt]
        & \gate{\Sigma'} & \\
        & \ctrl{-1} &
    \end{quantikz}
\end{align}

As a result, $\Sigma^V$ is a multicontrolled unitary that activates when the $\ket{q^{(j)}}$ indexed qubits are equal to $\ket{\mcq{U^{(j)}}}$ while ignoring $\ket{b^{(j)}}$.
This concludes the proof for \Cref{lem:SigmaVisMC}.

\bs \bs \bs

\end{proof}

Convention: When a control is drawn onto a bundle containing both $q^{(j)}$ and $b^{(j)}$ wires, it activates on the $q^{(j)}$ wires and ignores the  $b^{(j)}$ (for illustration, see $Q$ in \Cref{lem:MCPrecomputation}). The number of controlling wires is therefore $\sum \tau_j$, not the width of the bundle, and it is that number which is used in counting the depth and ancilla in \Cref{subsec:proof_of_mainGenCount}.

\subsection{Precomputation Lemmas for deep valleys}
\label{subsec:DeepValleyPrecomputation}

We shall use the previous shallow valley results recursively on the deep valley.
Along the way we derive the explicit formulas needed for a detailed precomputation lemma for deep valleys.

\subsubsection{A Precomputation Lemma for cascades of multicontrolled single qubit unitaries}
The big hammer in
\cite{BWCHSstoc2026}
is the ``Precomputation Lemma'' for
controlled single qubit unitaries.
Next comes our generalization
to multicontrolled circuits.

\begin{lemma}
\label{lem:MCPrecomputation}
    Any cascade $\mc C\tauU$ of $\ell$ many \tjmctrl \ unitaries can be written as the following product.
    \begin{align}
        \scalebox{0.705}{\begin{quantikz}[wire types = {q,b,q,b,q,n,q}, classical gap = 2pt, row sep = {1.7em, between origins}, align equals at = 4.1]
            & \ctrl{0}\wire[d]{q} &&&& \\
            & \ctrl{1} &&&& \\
            & \gate{U^{(1)}} & \ctrl{0}\wire[d]{q} &&& \\
            && \ctrl{1} &&& \\
            && \gate{U^{(2)}} & \ctrl{0}\wire[d]{q} && \\
            &&& \defer{\hspace{3em}\rotatebox{-45}{$\cdots$}}& & \\
            &&&&  \gate{U^{(\ell)}}\wire[u]{q} &
        \end{quantikz}} =
        \scalebox{1.2}{\begin{quantikz}[wire types = {q, b, q}, classical gap = 2pt, row sep = {3em, between origins}, align equals at = 2]
            &      & \ctrl{1} & \coctrl{}\wire[d]{q} &\\
            & \gate[2]{P} & \ctrl{1} & \gate{\bigvec{\flip R}}   & \rstick[1]{$\ell - 1 + \sum_{j = 1}^\ell \tau_j$ wires}\\
            & \ghost{P} & \gate{Q} & \coctrl{}\wire[u]{q}     &
        \end{quantikz}}
    \end{align}
where
\begin{align}\label{eq:PRQ}
    P = \begin{quantikz}[wire types = {b,q}, classical gap = 2pt]
        & \gate[2]{\mc C(\bigvec{U})_0} & \gate{\bigvec{\flip S}} & \\
        && \coctrl{0}\wire[u]{q} &
    \end{quantikz}
    \qquad
   \scalebox{1.2}{ \begin{quantikz}[wire types = {q,b,q,n}, classical gap = 2pt]
        & \coctrl{0}\wire[d]{q} & \\
        & \gate{\bigvec{\flip R}} & \\
        & \coctrl{0}\wire[u]{q} & \\
        & & \\
    \end{quantikz}
    }
     =
    \scalebox{1.2}{\begin{quantikz}[wire types = {q,b,q,n}, classical gap = 2pt]
        & \octrl{1} & \ctrl{1} &
        \\
        &\gate{\bigvec{\flip S}^\dagger} & \gate{\bigvec{\flip T}} & \\
        & \coctrl{0}\wire[u]{q} & \coctrl{0}\wire[u]{q} & \\
        & &
    \end{quantikz}
    }
    \qquad Q = \begin{pmatrix}
        \sqrt{1 - b^2} & b \\ -b & \sqrt{1 - b^2}
    \end{pmatrix}
\end{align}
where $\bigvec{\flip S} = \rev(\bigvec{S^W})$, \; $\bigvec{\flip T} = \rev(\bigvec{T^W})$, \; $b = \prod_{j = 1}^\ell \Sigma_2^{U^{(j)}}$, \; with $W=\rev(\mc C(\bigvec{U})_0^\dagger \mc C(\bigvec{U})_1)$, \; and
$\mc C(\bigvec{U})_0$ and $\mc C(\bigvec{U})_1$ are defined in \Cref{eq:cu0cu1}.

Additionally, $Q$ is controlled from only
\begin{align}
\label{eq:Qwires}
    1 + \sum_{j = 1}^\ell \tau_j
\end{align}
wires ($\ell-1$ wires are ignored following the convention stated after \Cref{lem:SigmaVisMC}, the control of $Q$ on the bundle activates on the $\sum_{j}\tau_j$ wires that control the $U^{(j)}$ and ignores the $\ell-1$ wires on which $U^{(1)},\dots,U^{(\ell-1)}$ act, which are the $b^{(j)}$ wires of $Q(V)$). The $\bigvec{S^W}$ and $\bigvec{T^W}$ can be explicitly calculated in $3 \ell - 2$ many $2 \times 2$ matrix operations; we show this later in \Cref{cor:multicontrolFullValley}.

\end{lemma}

\begin{proof}
Start with Precomputation \Cref{lem:q4rid-Intro}.
There, we used the CS Decomposition of $\rev(\mc C(\bigvec{U})_0^\dagger \mc C(\bigvec{U})_1)$ to factor the cascade into
\begin{align}\label{eq:cascadePrecomp}
    \begin{quantikz}[wire types = {q,b, q}, classical gap = 2pt]
        & &  & &\ctrl{1} & &\octrl{1}\gategroup[3,steps=2,style={inner
        sep=2pt, fill=blue!10,draw=blue!70!black, dashed, rounded corners},background,label style={label
        position=below,anchor=north,yshift=-0.2cm}]{} & \ctrl{1}& \\
        & \gate[2]{\mc C(\bigvec{U})_0}\gategroup[2,steps=3,style={inner
        sep=2pt, fill=yellow!10, draw=yellow!70!black, dashed, rounded corners},background,label style={label
        position=below,anchor=north,yshift=-0.2cm}]{} & \gate{\bigvec{\flip S}}  & & \gate[2]{D} & &\gate{\bigvec{\flip S^\dagger}}& \gate{\bigvec{\flip T}} & \\
        & & \coctrl{}\wire[u]{q}& \gate{\Phi^\dagger} &  & \gate{\Phi} &
         \coctrl{}\wire[u]{q}&\coctrl{}\wire[u]{q} &
        \end{quantikz}
        \;
        =:
        \;
        \begin{quantikz}[wire types = {q,b, q}, classical gap = 2pt,row sep={1cm,between origins}]
        &  &\ctrl{1} & &\coctrl[coctrl color=blue!70!black]{}\wire[d,style={draw=blue!70!black}]{q} & \\
        & \gate[2,style={fill=yellow!10, draw=yellow!70!black},label style=yellow!50!black]{P} &  \gate[2]{D} & &\gate[style={fill=blue!10, draw=blue!70!black},label style=blue!50!black]{\bigvec{\flip R}}& \\
        & & & \gate{\Phi} &
         \coctrl[coctrl color=blue!70!black]{}\wire[u,style={draw=blue!70!black}]{q}&
    \end{quantikz}
\end{align}

The key is that $\flip \Sigma$ in the CS Decomposition (\Cref{lem:SigmaVisMC}) of $\rev(\mc C(\bigvec{U})_0^\dagger \mc C(\bigvec{U})_1)$ is a 1-qubit multicontrol gate.

\begin{align}
    \begin{quantikz}[wire types = {q,b,q}, classical gap = 2pt]
        && \ctrl{1} &&
        \\
        && \gate[2]{D} &&
        \\
        & \gate{\Phi^\dagger} && \gate{\Phi} &
    \end{quantikz}
    =
    \begin{quantikz}[wire types = {q,b,q}, classical gap = 2pt]
        & \ctrl{1} &
        \\
        & \gate[2]{\flip \Sigma} &
        \\
        &&
    \end{quantikz}
    =
    \begin{quantikz}[wire types = {q,b,q}, classical gap = 2pt]
        & \ctrl{1} &
        \\
        & \ctrl{1} &
        \\
        & \gate{\Sigma'} &
    \end{quantikz}
\end{align}
with $\Sigma' = Q = \begin{pmatrix}
    \sqrt{1 - b^2} & b \\ -b & \sqrt{1 - b^2}
\end{pmatrix}$. We move the $\Phi^\dagger$ from the $P$ gate. We leave $\bigvec {\flip R}$ the same as in \Cref{eq:cascadePrecomp}. This derives all the formulas required to prove the lemma.

$\bigvec{S^W}$ and $\bigvec{T^W}$ are explicitly calculated in $3\ell - 2$ many $2 \times 2$ matrix operations in \Cref{cor:multicontrolFullValley} by taking the CS Decomposition of $\rev(\mc C(\bigvec{U})_0^\dagger \mc C(\bigvec{U})_1)$.

\end{proof}

The next two subsections are dedicated to the explicit computation of $\bigvec{S^W}$ and $\bigvec{T^W}$.

\subsection{ Detailed CS Decomposition ($\bigvec{S}$, $\bigvec{T}$ and $\Sigma$) for a shallow valley whose $U$ is a multicontrolled 1 qubit unitary}
\label{sec:CSDmcValley}

This section can be skipped by a
reader whose only interest is
the proof of \Cref{it:mainCountAdam} in \Cref{thm:mainCountINTRO};
such readers can skip directly to
\Cref{sec:proofs}.

Next, we provide our main tool for
refining the CS Decomposition for a valley of multicontrolled gates. It is customized for use in
an induction step where we shall
treat a deep valley by separating
the top part from the bottom.

The decomposition is a refinement of the conclusion in \Cref{prop:CSDecFlippedP},
where we give a much simplified structure for
 $\bigvec{R}$ and $\bigvec{L}$ matrices.

\begin{proposition}
\label{prop:CSDmulticontrolValley}
    Let $W$ be a shallow valley consisting of $\mcUs{U}{}$ with $1$-qubit $U$ and a deep valley $V = \mc V\tauU$ of $\ell$ many $1$-qubit unitaries, acting on $\breve \tau +1 := \ell + \sum_{j=1}^\ell \tau_j $ wires:
    \begin{align}
\label{eq:generalMultiC1Valley}
    W = \begin{quantikz}[wire types = {q,b,q,b}, classical gap = 2pt]
        & \gate{U^\dagger} & & \gate{U} & \\
        & \ctrl{-1} && \ctrl{-1}& \\
        & \ctrl{-1} & \gate[2]{V} & \ctrl{-1} & \\
        &&&&
    \end{quantikz} = \begin{quantikz}[wire types = {q,b,q,b}, classical gap = 2pt]
        & \gate[2]{\mcUs U{}^\dagger} & & \gate[2]{\mcUs U{}} & \\
        &&&& \rstick[1]{$\tau$ wires} \\
        & \ctrl{-1} & \gate[2]{V} & \ctrl{-1} & \\
        &&&& \rstick[1]{$\tval$ wires}
    \end{quantikz}.
\end{align}
    Then given the CS Decomposition of $V$ constructed in \Cref{lem:SigmaVisMC},

    \begin{align}
        V = \begin{quantikz}[wire types = {q,b}, classical gap = 2pt]
            & \coctrl{0}\wire[d]{q} & \gate[2]{\Sigma^V} & \coctrl{0}\wire[d]{q} & \\
            & \gate{\bigvec{S^V}} && \gate{\bigvec{T^V}} & \rstick[1]{$\tval$ wires}
        \end{quantikz}
    \end{align}

    there exists a CS Decomposition of $W$,
    \begin{align}
        W = \begin{quantikz}[wire types = {q,b}, classical gap = 2pt]
            & \coctrl{0}\wire[d]{q} & \gate[2]{\Sigma^W} & \coctrl{0}\wire[d]{q} & \\
            & \gate{\bigvec{S^W}} && \gate{\bigvec{T^W}} & \rstick[1]{$\tau + 1 + \tval$ wires}
        \end{quantikz}
    \end{align} which
    has $\Sigma^W$
    given by
    \begin{align}\label{eq:SigmaW}
        \Sigma^W = \begin{pmatrix}
            \Sigma_1^W & \Sigma_2^W \\ -\Sigma_2^W & \Sigma_1^W
        \end{pmatrix}, \quad \Sigma_2^W = \Sigma_2^{\mcU{U}} \otimes I_2 \otimes \Sigma_2^V, \quad \Sigma_1^W = \sqrt{I - (\Sigma_2^W)^2}
    \end{align}
    and $\bigvec{S^W}$ and $\bigvec{T^W}$ given by the following circuits:

    \begin{align}\label{circ:SWTW}
        \adjustbox{scale = 0.9}{\begin{quantikz}[wire types = {q,n,b,q,b}, classical gap = 2pt]
                & \coctrl{0}\wire[d]{q} & \\
                & \gate[4]{\bigvec{S^W}} & \\
                && \\
                && \\
                &&
        \end{quantikz}} = \adjustbox{scale = 0.7}{\begin{quantikz}[wire types = {q,n,b,q,b,q}, classical gap = 2pt]
            && \coctrl{0}\wire[d]{q} && \octrl{3} & \\
            && \gate{\bigvec{R^{U}}^\dagger} &&& \\
            && \ctrl{-1} & \coctrl{}\wire[d]{q} && \rstick[1]{$\tau$ wires} \\
            & \coctrl{0}\wire[d]{q} & \coctrl{0}\wire[u]{q} & \gate{\bigvec L^\dagger} & \gate{Z} & \\
            & \gate{\bigvec{S^V}} && \coctrl{}\wire[u]{q} && \rstick[1]{$\tval$ wires}
        \end{quantikz}}
        \qquad
        \adjustbox{scale = 0.9}{\begin{quantikz}[wire types = {q,n,b,q,b}, classical gap = 2pt]
                & \coctrl{0}\wire[d]{q} & \\
                & \gate[4]{\bigvec{T^W}} & \\
                && \\
                && \\
                &&
        \end{quantikz}} = \adjustbox{scale = 0.7}{\begin{quantikz}[wire types = {q,n,b,q,b,q}, classical gap = 2pt]
            & \ctrl{3} &&& \coctrl{0}\wire[d]{q} && \\
            &&&& \gate{\bigvec{R^U}} && \\
            && \coctrl{}\wire[d]{q} && \ctrl{-1} && \rstick[1]{$\tau$ wires} \\
            & \gate{Z} & \gate{\bigvec L} & \gate{X} &  \coctrl{0}\wire[u]{q} & \coctrl{0}\wire[d]{q} & \\
            && \coctrl{}\wire[u]{q} &&& \gate{\bigvec{T^V}} & \rstick[1]{$\tval$ wires}
        \end{quantikz}}
    \end{align}

    where

    \begin{align}
    \label{eq:Rmulticontrol}
        \begin{quantikz}[wire types = {q,n,b,q}, classical gap = 2pt]
            & \coctrl{0}\wire[d]{q} & \\
            & \gate{\bigvec{R^U}} & \\
            & \ctrl{-1} & \\
            & \coctrl{0}\wire[u]{q} &
        \end{quantikz} =
        \begin{quantikz}[wire types = {q,n,b,q}, classical gap = 2pt]
            & \octrl{1} & \ctrl{1} & \octrl{1} & \ctrl{1} & \\
            & \gate{S_0^{U\dagger}} & \gate{S_1^{U\dagger}} & \gate{T_0^U} & \gate{T_1^U} & \\
            & \ctrl{-1} & \ctrl{-1} & \ctrl{-1} & \ctrl{-1} & \\
            & \octrl{-1} & \octrl{-1} & \ctrl{-1} & \ctrl{-1} &
        \end{quantikz}
    \end{align}

    and
    the multiplexer $\bigvec{L}$ is the composition of the following three unitaries

\def\half{{\frac 1 2}}

    \begin{align}
        \label{eq:LLL}
        \begin{quantikz}[wire types = {b,q,b}, classical gap = 2pt]
            & \coctrl{0}\wire[d]{q} & \\ & \gate{\bigvec{L}} & \\
            & \coctrl{0}\wire[u]{q} &
        \end{quantikz}
        =
        \begin{quantikz}[wire types = {b,q,b}, classical gap = 2pt]
            &&& \ctrl{1} & \rstick[1]{$\tau$ wires}\\
            & \gate{\lx} & \gate{\tlv} & \gate{\tlvu} & \\
            && \ctrl{-1} & \ctrl{-1} & \rstick[1]{$\tval$ wires}
        \end{quantikz}
    \end{align}
    where $\tlvu$ is controlled from above by $\tauC U{}$ and $\tlv$ and $\tlvu$
    are controlled from below by $\mcqset{}{V}$ and these
    are defined using $\mathdf{\lx}$, $\mathdf{\lv}$, and $\mathdf{\lvu}$ given by
 \begin{align}
 \lx: = L(1,0) \qquad  \quad & \lv: = L(\sqrt{1 - b_V^2}, b_V) \quad
    \lvu: =  L(\sqrt{1 - b_V^2},  b_V\sqrt{1 - b_U^2})
 \end{align}
  Finally, we define   $\mathdf{\tlv} := \lx^\dagger L_V$ and $\mathdf{\tlvu} := \lv^\dagger \lvu$.
Here recall  $L(a,b)$
is defined by
\Cref{eq:Ljformula}.

\end{proposition}

    \subsection{Proof of \Cref{prop:CSDmulticontrolValley}}
    \label{sec:CSDmcValleyProof}

This proposition adds the special deep valley structure to the shallow valley structure analyzed
in \Cref{prop:CSDecFlippedP}.

    We start by proving \Cref{eq:Rmulticontrol} where we need to show $\mcUs{\bigvec{R^U}}{} = \bigvec{R^{\mcUs U{}}}$.
    This follows immediately from \Cref{lem:hatCS} which says $\bigvec{S^{\mcUs U{}}} = \cvsu$ and $\bigvec{T^{\mcUs U{}}} = \cvtu$.
    In terms of diagrams, this is

    \begin{align}
    \label{eq:RmultiProof}
        \begin{quantikz}[wire types = {q,n,b,q}, classical gap = 2pt]
            & \coctrl{0}\wire[d]{q} & \\
            & \gate[2]{\bigvec{R^{\mcUs U{}}}} & \\
            && \\
            & \coctrl{0}\wire[u]{q} &
        \end{quantikz} =
        \begin{quantikz}[wire types = {q,n,b,q}, classical gap = 2pt]
            & \octrl{1} & \ctrl{1} & \octrl{1} & \ctrl{1} & \\
            & \gate[2]{S_0^{\mcUs {U\dagger}{}}} & \gate[2]{S_1^{\mcUs {U\dagger}{}}} & \gate[2]{T_0^{\mcUs U{}}} & \gate[2]{T_1^{\mcUs U{}}} & \\
            &&&&& \\
            & \octrl{-1} & \octrl{-1} & \ctrl{-1} & \ctrl{-1} &
        \end{quantikz}
        =
        \begin{quantikz}[wire types = {q,n,b,q}, classical gap = 2pt]
            & \octrl{1} & \ctrl{1} & \octrl{1} & \ctrl{1} & \\
            & \gate{S_0^{U\dagger}} & \gate{S_1^{U\dagger}} & \gate{T_0^U} & \gate{T_1^U} & \\
            & \ctrl{-1} & \ctrl{-1} & \ctrl{-1} & \ctrl{-1} & \\
            & \octrl{-1} & \octrl{-1} & \ctrl{-1} & \ctrl{-1} &
        \end{quantikz}
    \end{align}

    \subsubsection{Reduction of $\bigvec L$}
    Recall from \Cref{prop:CSDecFlippedP} that $\bigvec L$ is a multiplexer with
    \begin{align}
        L_\qonetwo = L(a_\qonetwo, b_\qonetwo)
    \end{align}
    where
    \begin{align}
        a_\qonetwo = \bra{\qtwo}\Sigma_1^V \ket{\qtwo} \quad \text{ and } \quad b_\qonetwo = \bra{\qone}\Sigma_1^{\mcU U} \ket{\qone} \bra{\qtwo}\Sigma_2^V \ket{\qtwo}
    \end{align}
    Now, we can characterize $\bigvec{L}$ based on $\qone$ and $\qtwo$ and in particular, $a_{\qonetwo}$ and $b_{\qonetwo}$. Using \Cref{cor:hatcssigma2}, we know
    \begin{align}
        \bra{\qone}\Sigma_1^{\mcU U} \ket{\qone} = \begin{cases}
            \Sigma_1^U & \qone = \tauCU U \\
            1 & \qone \neq \tauCU U
        \end{cases}
    \end{align}
    Additionally, from \Cref{lem:SigmaVisMC} we deduce
    \begin{align}
        \bra{\qtwo}\Sigma_2^V \ket{\qtwo} = \begin{cases}
            b_V & \qtwo \in \mcqset{}{V} \\
            0 & \qtwo \notin \mcqset{}{V}
        \end{cases}
    \end{align}
    From this, we get three possible types of $L_\qonetwo$:
    \\
    \textbf{Type 1:}
    \quad
    Suppose $\qtwo \notin Q(V)$ for the bottom wires. Regardless of $\qone$ applied to the top wire, we get $L_\qonetwo = L(1, 0)$ as $\bra{\qtwo} \Sigma_1^V \ket{\qtwo} = 1$ and $\bra{\qtwo} \Sigma_2^V \ket{\qtwo} = 0$.
    \\
    \textbf{Type 2:}
    \quad
    Suppose we have $\qone \neq \tauCU{U}$ for the top wires and $\qtwo \in \mcqset{}{V}$ for the bottom wires. Then, we get
    $L_\qonetwo = L(\sqrt{1 - b_V^2}, b_V)$ as $\bra{\qtwo} \Sigma_1^V \ket{\qtwo} = \sqrt{1 - b_V^2}$, $\bra{\qtwo} \Sigma_2^V \ket{\qtwo} = b_V$, and $\bra{\qone}\Sigma_1^{\mcU{U}}\ket{\qone} = 1$.
    \\
    \textbf{Type 3:}
    \quad
    Suppose we have $\qone = \tauCU{U}$ for the top wires and $\qtwo \in \mcqset{}{V}$ for the bottom wires. Then we get
    $L_\qonetwo = L(\sqrt{1 - b_V^2}, b_V\sqrt{1 - b_U^2})$ as $\bra {\qone} \Sigma_1^{\mcU {U}{}} \ket {\qone} = \Sigma_1^U = \sqrt{1 - b_U^2}$.
    \\
    Now, we can rewrite multiplexer $\bigvec L$ as the product in \Cref{eq:LLL}.

    \begin{align}
        \lx = L(1, 0) \quad \text{ and } \quad \tlv = L(1, 0)^\dagger L(\sqrt{1 - b_V^2}, b_V) \quad \text{ and }\\ \quad \tlvu = L(\sqrt{1 - b_V^2}, b_V)^\dagger L(\sqrt{1 - b_V^2}, b_V\sqrt{1 - b_U^2})
    \end{align}
    Then, we can check the input types of $\qone$ and $\qtwo$ to verify that the product
    \begin{align}
        \begin{quantikz}[wire types = {b,q,b}, classical gap = 2pt]
            &&& \ctrl{1} & \\
            & \gate{\lx} & \gate{\tlv} & \gate{\tlvu} & \\
            && \ctrl{-1} & \ctrl{-1} &
        \end{quantikz}
    \end{align}
    is in fact our multiplexer.
    \\
    \textbf{Type 1:} \quad
    If $\qtwo \notin Q(V)$ then regardless of the top input, only $\lx$ activates which is $L(1, 0)$.
    \\
    \textbf{Type 2:} \quad
    If $\qtwo \in Q(V)$ but $\qone \neq \tauCU{U}$. Then we get the product
    \begin{align}
        \lx\tlv = \ L(1, 0)L(1, 0)^\dagger \; L(\sqrt{1 - b_V^2}, b_V) \ = \ L(\sqrt{1 - b_V^2}, b_V).
    \end{align}
    \textbf{Type 3:} \quad
    If $\qtwo \in Q(V)$ and $\qone = \tauCU{U}$ then we get product
    \begin{align}
        \lx\tlv\tlvu &= L(1, 0)L(1, 0)^\dagger \; L(\sqrt{1 - b_V^2}, b_V)\; L(\sqrt{1 - b_V^2}, b_V)^\dagger L(\sqrt{1 - b_V^2}, b_V\sqrt{1 - b_U^2})\\ &= \ L(\sqrt{1 - b_V^2}, b_V\sqrt{1 - b_U^2}).
    \end{align}
    These outputs are equivalent to $L_\qonetwo$ so we have proven \Cref{eq:LLL}; we are done.

\begin{corollary}
\label{cor:multicontrolFullValley}
    Given a valley $W = \mc V\tauU$ of $\ell$ many \tjmctrl \ unitaries, a CS Decomposition of $W$,
    \begin{align}
        W = \begin{quantikz}[wire types = {q,b}, classical gap = 2pt]
            & \coctrl{0}\wire[d]{q} & \gate[2]{\Sigma^W} & \coctrl{0}\wire[d]{q} & \\
            & \gate{\bigvec{S^W}} & & \gate{\bigvec{T^W}} &
        \end{quantikz},
    \end{align}
    has $\Sigma$ given by
    \begin{align}
        \Sigma^W =  \begin{pmatrix}
            \Sigma_1^W & \Sigma_2^W \\ -\Sigma_2^W & \Sigma_1^W
        \end{pmatrix},
        \quad
        \Sigma_2^W = \Sigma_2^{ \mcUj{\ell}{}} \otimes \bigotimes_{j = 1}^{\ell - 1} (I_2 \otimes \Sigma_2^{\mcUj{\ell - j}{}}),
        \quad
        \Sigma_1^W = \sqrt{I - (\Sigma_2^W)^2}
    \end{align}
    and $\bigvec{S^W}$ and $\bigvec{T^W}$ given by the Circuits \ref{fig:SMultiC1valley} and \ref{fig:TMultiC1valley}.
    The number of standard $2 \times 2$ matrix operations required to produce this CS Decomposition is no more than $3\ell - 2$. This immediately implies each of $\bigvec{S^W}$ and $\bigvec{T^W}$ can be computed using the same $3\ell - 2$ standard matrix operations.

\end{corollary}

    \begin{align}
    \label{fig:SMultiC1valley}
        \begin{quantikz}[wire types = {q,b}, classical gap = 2pt]
            & \coctrl{0}\wire[d]{q} & \\
            & \gate{\bigvec{S^W}} &
        \end{quantikz}
        =
        \adjustbox{scale = 0.8}{\begin{quantikz}[wire types = {q,n,b,q,n,b,q,n,n,b,q,n,b}, classical gap = 2pt]
            & \coctrl{0}\wire[d]{q} &&&&&&& \octrl{3} & \\
            & \gate{\bigvec {R^{U^{(\ell)}}}^\dagger} &&&&&&&& \\
            & \ctrl{-1} &&&&&& \coctrl{0}\wire[d]{q} && \rstick[1]{$\tau_\ell$ wires} \\
            & \coctrl{0}\wire[u]{q} & \coctrl{0}\wire[d]{q} &&&& \octrl{3} & \gate{\bigvec{L^{\ell - 1\dagger}}} & \gate{Z} & \\
            && \gate{\bigvec {R^{U^{(\ell - 1)}}}^\dagger} &&&&& \wire[u]{q} && \\
            && \ctrl{-1} &&& \coctrl{0}\wire[d]{q} && \coctrl{0}\wire[u]{q} && \rstick[1]{$\tau_{\ell - 1}$ wires} \\
            & \coctrl{0}\wire[d]{q} & \coctrl{0}\wire[u]{q} && \octrl{1} & \gate{\bigvec{L^{\ell - 2\dagger}}}\wire[d]{q} & \gate{Z} & \wire[u]{q}\wire[d]{q} && \\
            & \vdots &&& \vdots & \vdots && \vdots && \\
            & \gate{\bigvec {R^{U^{(2)}}}^\dagger} \wire[u]{q} &&& \wire[u]{q} & \wire[u]{q} && \wire[u]{q} && \\
            & \ctrl{-1} && \coctrl{0} & \wire[u]{q} & \coctrl{0}\wire[u]{q} && \coctrl{0}\wire[u]{q} && \rstick[1]{$\tau_2$ wires} \\
            & \coctrl{}\wire[u]{q} & \coctrl{0}\wire[d]{q} & \gate{\bigvec{L^{1\dagger}}}\wire[u]{q} & \gate{Z}\wire[u]{q} & \wire[u]{q} && \wire[u]{q} && \\
            && \gate{\bigvec{S^{U^{(1)}}}} & \wire[u]{q} && \wire[u]{q} && \wire[u]{q} && \\
            && \ctrl{-1} & \coctrl{0}\wire[u]{q} && \coctrl{0}\wire[u]{q} && \coctrl{0}\wire[u]{q} && \rstick[1]{$\tau_1$ wires}
        \end{quantikz}}
    \end{align}

    \newpage

\begin{align}
        \label{fig:TMultiC1valley}
        \begin{quantikz}[wire types = {q,b}, classical gap = 2pt]
            & \coctrl{0}\wire[d]{q} & \\
            & \gate{\bigvec{T^W}} &
        \end{quantikz}
        =  \adjustbox{scale = 0.8}{\begin{quantikz}[wire types = {q,n,b,q,n,b,q,n,n,b,q,n,b}, classical gap = 2pt]
            & \ctrl{3} &&&&&& \coctrl{0}\wire[d]{q} && \\
            &&&&&&& \gate{\bigvec{R^{U^{(\ell)}}}} && \\
            && \coctrl{0}\wire[d]{q} &&&&& \ctrl{-1} && \rstick[1]{$\tau_\ell$ wires} \\
            & \gate{Z} & \gate{\bigvec {L^{\ell - 1}}X} & \ctrl{3} &&&& \coctrl{0}\wire[u]{q} & \coctrl{0}\wire[d]{q} & \\
            && \wire[u]{q} &&&&&& \gate{\bigvec{R^{U^{(\ell - 1)}}}} & \\
            && \coctrl{0}\wire[u]{q} && \coctrl{0}\wire[d]{q} &&&& \ctrl{-1} & \rstick[1]{$\tau_{\ell - 1}$ wires} \\
            && \wire[d]{q}\wire[u]{q} & \gate{Z} & \gate{\bigvec{L^{\ell - 2}}X} & \ctrl{1} && \coctrl{0}\wire[d]{q} & \coctrl{0}\wire[u]{q} & \\
            && \vdots && \vdots\wire[u]{q} & \vdots && \vdots & \\
            && \wire[u]{q} && \wire[u]{q} & \wire[u]{q} && \gate{\bigvec{R^{U^{(2)}}}} \wire[u]{q} & \\
            && \coctrl{0}\wire[u]{q} && \coctrl{0}\wire[u]{q} & \wire[u]{q} & \coctrl{0} & \ctrl{-1} && \rstick[1]{$\tau_2$ wires}\\
            && \wire[u]{q} && \wire[u]{q} & \gate{Z} \wire[u]{q} & \gate{\bigvec{L^1}X}\wire[d]{q}\wire[u]{q} & \coctrl{0}\wire[u]{q} & \coctrl{}\wire[d]{q} & \\
            && \wire[u]{q} && \wire[u]{q} && \wire[u]{q} && \gate{\bigvec{T^{U^{(1)}}}} & \\
            && \coctrl{0}\wire[u]{q} && \coctrl{0}\wire[u]{q} && \coctrl{0}\wire[u]{q} && \ctrl{-1} & \rstick[1]{$\tau_1$ wires}
        \end{quantikz}}
        \end{align}

        \normalsize

\newpage
    Notably, $\bigvec{S^W}$ and $\bigvec{T^W}$ each have $2$ layers of $\bigvec{R}$ gates and $\ell - 1$ layers of controlled $Z$ and $\bigvec{L}$ gates. Note that the figures are drawn for when $\ell$ is even. If $\ell$ is odd, then $\bigvec{R^{U^{(2)}}}^\dagger$ and $\bigvec{S^{U^{(1)}}}$ trade columns, and so do $\bigvec{R^{U^{(2)}}}$ and $\bigvec{T^{U^{(1)}}}$.
    The matrices  $\bigvec{R^{U^{(j)}}}$ are multiplexers given by \Cref{eq:Rmulticontrol} for $U = U^{(j)}$.

    The $\bigvec L$ circuits are calculated using \Cref{prop:CSDmulticontrolValley} applied to the valley $\mathcal{W}$ consisting of $U = U^{(j + 1)}$ and $V^{(j)}=\mc V((\tau_1,..,\tau_j),(U^{(1)},...,U^{(j)}))$. In particular, each  $\bigvec{L^j}$ is the product of $3$ multicontrolled gates given in \Cref{eq:LLL} applied to $\mathcal{W}$.

    \begin{proof}
        This corollary immediately follows from recursively applying \Cref{prop:CSDmulticontrolValley} to $\bigvec{S^V}$ and $\bigvec{T^V}$.

        The fact that this CS Decomposition can be found using a linear number of standard $2 \times 2$ matrix operations is simply because we need to find the $\ell$ many CS Decompositions for $2 \times 2$ matrices $U^{(1)}, ..., U^{(\ell)}$ and we need to calculate the $\ell - 1$ many $\bigvec{L^j}$ which each are composed of $3$ multicontrolled circuits by \Cref{eq:LLL}, one of which is fixed so we need $2\ell -2$ diagonalizations of $2 \times 2$ matrices according to \Cref{lem:LstDef} to calculate $\bigvec L$. In total, the number of standard $2 \times 2$ matrix operations required to calculate $\bigvec{S^W}$ is $3\ell -2$. The same type of matrix calculations calculate $\bigvec{T^W}$.
    \end{proof}

\section{Proof of the main Theorem, \Cref{thm:mainCountINTRO}}
\label{sec:proofs}

The proof of \Cref{thm:mainCountINTRO} primarily relies on a method of recursively applying the Precomputation \Cref{lem:MCPrecomputation} as shown in \Cref{subsec:DivideAndConquer}. \Cref{sec:item1proof} and \Cref{subsec:proof_of_mainGenCount} apply this method in different ways to achieve parallelizations of the multicontrol cascade.

\Cref{sec:item1proof} proves \Cref{it:mainCountAdam}, the best case QNC depth, by preprocessing $\tau$ controls to $2$ controls. This section doesn't require the detailed CS Decomposition of \Cref{sec:CSDmcValley} or proofs in  \Cref{sec:CSDmcValleyProof},
but only uses \Cref{sec:MC1qbit} through \Cref{subsec:DeepValleyPrecomputation}.

\Cref{subsubsec:ProofMainThm} proves \Cref{it:mainCountQNC}, a QNC parallelization using fewer ancilla than \Cref{it:mainCountAdam}, and \Cref{it:mainCountQAC},
an ancilla-free circuit of MultiC1-depth $\cO(\log m)$.
The first is a special case of
\Cref{thm:mainGenCount}, which is proved by using the specific constructions of CS Decompositions from \Cref{cor:multicontrolFullValley} to parallelize the cascade.
The second uses the same construction.
Understanding this subsection well requires mastery of \Cref{sec:CSDmcValley} and \Cref{sec:CSDmcValleyProof}.

\subsection{Divide and conquer
using the Precomputation Lemma applied to chunks}
\label{subsec:DivideAndConquer}
When applying Precomputation \Cref{lem:MCPrecomputation}, we apply it recursively on cascades. The following lemma illustrates a step in our process.
\begin{lemma}
\label{lem:DivideAndConquerStep}
    Let $\ell \geq 1$ be an integer, and let $\mc C(\ourvec \tau, \ourvec U)$ be a cascade of $m$ unitaries acting on $n$ qubits where $m$ is divisible by $\ell$. Then $\mc C(\ourvec \tau, \ourvec U)$ is equivalent to the following circuit:
    \begin{align}
        \ctU = \begin{quantikz}[wire types={q,b,q,b,q,n,b,q,b,q},classical gap=2pt, row sep={2em,between origins}]
        & & \ctrl{1} &[-1em] &[-.5em] &[-.75em] &[-.5em] &[-1em] \coctrl{}\wire[d]{q}&&\\
        & \gate[2]{P^{(1)}} & \ctrl{1} & & & && \gate{\bigvec{\flip R^{(1)}}}&&\\
        & & \gate{Q^{(1)}} &\ctrl{1} & & & &\coctrl{}\wire[u]{q}&\coctrl{}\wire[d]{q}&\\
        & \gate[2]{P^{(2)}} & & \ctrl{1} & & & & &\gate{\bigvec{\flip R^{(2)}}}&\\
        & & & \gate{Q^{(2)}} & \ctrl{1}& & &\coctrl{}\wire[d]{q}&\coctrl{}\wire[u]{q}&\\
        \newwave[minimum height=2.5em]& \defer{\rotatebox{90}{$\cdots$}}& & & \defer{\hspace{2em}\rotatebox{-45}{$\cdots$}}& \ctrl{1}& &\defer{\hspace{3.5em}\rotatebox{90}{$\cdots$}}&\\[.2em]
        &\gate[2]{P^{(m/\ell)}} & & & &\ctrl{1} & &&\gate{\bigvec{\flip R^{(m/\ell)}}}\wire[u]{q} & \\
        & & & & & \gate{Q^{(m/\ell)}} & &&\coctrl{}\wire[u]{q} &
    \end{quantikz}
    \end{align}
    where $P^{(k)}$, $Q^{(k)}$, and $\ourvec{\flip R^{(k)}}$ are the components of Precomputation \Cref{lem:MCPrecomputation} applied to the cascade $\mc C^{(k)} := \mc C\big ( \, (\tau_{\ell(k - 1) + 1}, ..., \tau_{\ell k}) \, , \, (U^{(\ell(k - 1) + 1)}, ..., U^{(\ell k)}) \, \big )$. Hence
    \begin{align} \label{eq:depthOfChunk}
       depth\ \ctU \leq depth[P\ gates] + depth\ \mc C(\ourvec {\tau'}, \ourvec Q) + depth[R\ gates].
    \end{align}
    where $\mathdf{depth(W)}$ refers to the minimum possible depth of a matrix $W$ and $\mathdf{\mc C(\ourvec {\tau'}, \ourvec Q)}$ denotes the cascade in the center of the right hand circuit.
\end{lemma}
The $\tau_k'$ can be calculated as a result of \Cref{eq:Qwires} in \Cref{lem:MCPrecomputation} giving $\ourvec{\tau'}$ is a list of $\mathdf{\tau'}\!\!_k = \sum_{j = \ell(k-1) + 1}^{\ell k} \tau_{j}$
and $\ourvec Q = (Q^{(1)}, ..., Q^{(m/\ell)})$.
Observe that $\mc C(\ourvec {\tau'}, \ourvec Q)$ is a cascade containing a factor of $\ell$ fewer unitaries than the original cascade $\mc C(\ourvec {\tau}, \ourvec U)$.

\begin{proof}
    We start by grouping our cascade into groups of $\mathdf{\ell}$ unitaries. On each group, we apply Precomputation \Cref{lem:MCPrecomputation}.
    \begin{align}
    \scalebox{0.6}{
        $$\begin{quantikz}[wire types={q,b,q,n,b,q,b,q,n,b,q,n,b,q,n,b,q},classical gap=2pt, row sep={1.8em,between origins}]
            & \ctrl{1}\gategroup[6, steps = 3, label style={label
        position=below,anchor=north,yshift=-0.2cm}]{$:=\mc C^{(1)}$} & & & & & & & & & &\\
            & \ctrl{1} & & & & & & & & & & \\
            & \gate{U^{(1)}} & \ctrl{1} & & & & && & & & \\[-0.5em]
            & & \defer{\hspace{3em}\rotatebox{-45}{$\cdots$}} & & & & & & & &\\ [-0.5em]
            &&& \ctrl{1}\wire[u]{q} &&&&&&&& \\
            &&& \gate{U^{(\ell)}} & \ctrl{1} \gategroup[6, steps = 3, label style={label
        position=below,anchor=north,yshift=-0.2cm}]{$:=\mc C^{(2)}$} & & & & & & & \\
            & & & & \ctrl{1} & & & & & & & \\
            & & & & \gate{U^{(\ell + 1)}} & \ctrl{1} & & & & & & \\ [-0.5 em]
            & & & & & \defer{\hspace{2em}\rotatebox{-45}{$\cdots$}} & & & & & & \\ [-0.5em]
            & & & & & & \ctrl{1}\wire[u]{q} & & & & & \\
            & & & & & & \gate{U^{(2\ell)}} & & & & & \\
            & & & & & & & \rotatebox{-45}{$\cdots$} & \ctrl{1} \gategroup[6, steps = 3, label style={label
        position=below,anchor=north,yshift=-0.2cm}]{$:=\mc C^{(m/\ell)}$} & \setwiretype{q} & & \\ [-0.5em]
            & & & & & & & & \ctrl{1} & & & \\
            & & & & & & & & \gate{U^{(m - \ell + 1)}} & \ctrl{1} & & \\[-0.5em]
            & & & & & & & & & \defer{\hspace{3em}\rotatebox{-45}{$\cdots$}} & & & \\ [-0.5em]
            & & & & & & & & & & \ctrl{1}\wire[u]{q} & \\
            & & & & & & & & & & \gate{U^{(m)}}\wire[u]{q} &
        \end{quantikz}
        =
        \begin{quantikz}[wire types={q,b,q,b,q,n,b,q},classical gap=2pt, row sep={2em,between origins}]
        & &[-0.5em]\ctrl{1} &[-0.5em] \coctrl{}\wire[d]{q}&[-0.5em] &[-0.5em] &[-1em] &[-.5em] &\\
        & \gate[2]{P^{(1)}} & \ctrl{1} & \gate{\bigvec{\flip R^{(1)}}}& & & & & \\
        & & \gate{Q^{(1)}} &\coctrl{}\wire[u]{q}&\ctrl{1} & \coctrl{}\wire[d]{q}& & & \\
        & &&\gate[2]{P^{(2)}} & \ctrl{1} &\gate{\bigvec{\flip R^{(2)}}}& & &\\
        && & &  \gate{Q^{(2)}} &\coctrl{}\wire[u]{q}&\ctrl{1} & \coctrl{}\wire[d]{q}& \\
        \newwave[minimum height=2.5em]& & & & \defer{\hspace{2em}\rotatebox{-45}{$\cdots$}}& \ctrl{1} &&\\[.2em]
        && & & &\gate[2]{P^{(m/\ell)}} &\ctrl{1} & \gate{\bigvec{\flip R^{(m/\ell)}}} & \\
        & & & && & \gate{Q^{(m/\ell)}} &\coctrl{}\wire[u]{q} &
    \end{quantikz}
    $$}
    \end{align}
    We commute the $P$ and $\ourvec{\flip R}$ gates to each end of the circuit, and \Cref{eq:depthOfChunk} is obvious.

\end{proof}

\subsubsection{Chunking strategy}\label{sec:chunkingStrategy}

If $m$ is any arbitrary positive integer, then $\ell$ does not necessarily divide $m$.
This is not a serious issue, because \Cref{lem:DivideAndConquerStep} remains true with chunks of unequal size. Precisely, let $\ell\geq 2$, put $m_1=\lceil m/\ell\rceil$ (the number of chunks), and for $k=1,\dots,m_1$ let
\begin{align}\label{eq:chunkIndexing}
    \mathdf{B_k}:=\{\ell(k-1)+1,\ \dots,\ \min(\ell k,m)\}.
\end{align}
The chunks $B_1,\dots,B_{m_1}$ are consecutive and tile $\{1,\dots,m\}$. Every chunk has exactly $\ell$ elements except possibly the last, which has $m-\ell(m_1-1)\in\{1,\dots,\ell\}$ elements. Let $\mc C^{(k)}$ be the cascade formed by the gates $U^{(j)}$, $j\in B_k$, with their controls $\tau_j$.
\begin{itemize}[itemsep=0.2em]
\item If $|B_k|\geq 2$, let $P^{(k)}$, $Q^{(k)}$, $\bigvec{\flip R^{(k)}}$ be the components of Precomputation \Cref{lem:MCPrecomputation} applied to $\mc C^{(k)}$. That lemma is stated for a cascade of any number of gates, so it applies with $|B_k|$ in place of $\ell$.
\item If $|B_k|=1$, say $B_k=\{j\}$, put $P^{(k)}=\bigvec{\flip R^{(k)}}=I$ and $Q^{(k)}=U^{(j)}$.
\end{itemize}
Then the circuit identity of \Cref{lem:DivideAndConquerStep} and the depth bound \Cref{eq:depthOfChunk} hold with $m/\ell$ replaced by $m_1$. The central cascade is $\mc C(\bigvec{\tau'},\bigvec Q)$ with $m_1$ gates and
\[
\tau'_k=\sum_{j\in B_k}\tau_j \qquad (k=1,\dots,m_1).
\]
Indeed, the proof of \Cref{lem:DivideAndConquerStep} never uses that the chunks have equal size.

In \Cref{sec:item1proof} and \Cref{thm:mainGenCount}, we repeatedly apply \Cref{lem:DivideAndConquerStep} to a cascade. Given a cascade $\ctU$ of $m$ unitaries, applying \Cref{lem:DivideAndConquerStep} once to the cascade results in the creation of a central cascade which is denoted as $\mc C(\bigvec {\tau'}, \bigvec Q)$ in \Cref{lem:DivideAndConquerStep}. Note that $\mc C(\bigvec {\tau'}, \bigvec Q)$ has $\lceil m/\ell \rceil$ unitaries. Then, \Cref{lem:DivideAndConquerStep} may subsequently be applied to $\mc C(\bigvec {\tau'}, \bigvec Q)$ to form a new central cascade, which contains $\lceil\lceil m/\ell \rceil / \ell \rceil$ unitaries. We define $\mathdf{m_0}:=m$ and $\mathdf{m_i}:= \lceil m_{i-1}/\ell \rceil $ to be the number of unitaries in the central cascade resulting from $i$ applications of \Cref{lem:DivideAndConquerStep} to $\ctU$.
Then, the $B_k$ notation for the $i$th central cascade is
\begin{align}\label{eq:iterativeChunkIndexing}
    B_k^i:=\{\ell(k-1)+1,\ \dots,\ \min(\ell k,m_{i-1})\}.
\end{align}
The chunks $B_1^i,...,B_{m_i}^i$ tile $\{1,...,m_{i-1}\}$, and every chunk has exactly $\ell$ elements except possibly the last one.
We now present the following lemma to aid us in our usage of this new notation.

\begin{lemma}[Chunk bookkeeping]\label{lem:chunkBookkeeping}
Let $m\geq1$ and $\ell\geq2$ be integers, and let $r=\lceil\log_\ell m\rceil$. Then:
\begin{enumerate}[label=(\alph*),itemsep=0.3em]
\item $m_i=\lceil m/\ell^i\rceil$ for all $i\geq 0$.
\item $m_i=1$ if and only if $i\geq r$. In particular $m_0>m_1>\dots>m_r=1$.
\item $\displaystyle\sum_{i=1}^{r} m_i\leq m-1$ if $\ell\geq 3$, and $\displaystyle\sum_{i=1}^{r} m_i\leq m-1+r\leq 2m-2$ if $\ell=2$.
\end{enumerate}
\end{lemma}
\proof See \Cref{appendix:aux}. \qed

\subsection{Proof of \Cref{it:mainCountAdam} in \Cref{thm:mainCountINTRO}}
\label{sec:item1proof}

\subsubsection{QNC preprocessing:
reducing to at most two controls}

We next make the (straightforward) observation that any cascade of multicontrolled
single qubit unitaries can be converted to a cascade of the same unitaries
each with at most 2 controls by a simple layer of QNC pre- and post-processing.

\begin{lemma}[Control-reduction]
\label{lem:storing_and}
    Consider a cascade $\mc C(\bigvec \tau, \bigvec U)$ of $m$ unitaries acting on $n$ qubits and recall
    $$m = \textrm{length}(\bigvec \tau) \qquad \text{ and } \qquad  \mk{k} =    | \{ i  \in \{1, \dots, m \} : \tau_i > k\}|
    .$$
    Also let $\tau_{max} = \max_i (\tau_i)$.
    Finally let \index{$\widetilde \tau_i$} $\widetilde\tau_i = \min(\tau_i, 1)$ (note $\widetilde \tau_i=0$ or $\widetilde \tau_i=1$) for all $i$ and $\bigvec{\widetilde\tau} = (\widetilde \tau_1 ,.., \widetilde \tau_m)$.
    Note the cascade $\mc C(\bigvec{\widetilde \tau}, \bigvec U)$ is a modified version of the initial
    cascade that now acts on $m + \mzero + 1$ qubits, where each unitary now has at most $2$ controls.
    Then there exists a unitary $U_{\text{AND}}$ with depth $\mc O( \log(\tau_{\text{max}}+1) )$
    acting on $n$ qubits and $\mone$ ancilla qubits and a permutation on qubits $U_\pi$ such that:
    \begin{align}
        \begin{quantikz}[wire types = {b, b, b}, classical gap = 2pt, row sep={0.9cm,between origins}]
            & \gate[3]{U_{\text{AND}}}   & \gate[3]{U_{\pi}}  & \gate[1]{\mc C(\bigvec {\widetilde \tau}, \bigvec U)}   & \gate[3]{U_{\pi}^\dagger}
            & \gate[3]{U_{\text{AND}}^\dagger}           &\\
            & \ghost{U_{\text{AND}}} & \ghost{U_{\pi}}        &                                              & \ghost{U_{\pi}^\dagger}
            & \ghost{U_{\text{AND}}^\dagger}             &\\
            \lstick{$\ket{0}^{\otimes \mone}$}& \ghost{U_{\text{AND}}} & \ghost{U_{\pi}}        &                                              & \ghost{U_{\pi}^\dagger}
            & \ghost{U_{\text{AND}}^\dagger}             &\\
        \end{quantikz}
        \ \ \ \ = \ \ \ \
        \begin{quantikz}[wire types = {b, b, b}, classical gap = 2pt, row sep={0.9cm,between origins}]
            & \gate[2]{\mc C(\bigvec \tau, \bigvec U)}  & \rstick[1]{$m + \mzero +1$ wires} \\
            & \ghost{\mc C(\bigvec \tau, \bigvec U)}    & \\
            &                                           & \rstick[1]{$\mone$ wires} \\
        \end{quantikz}
    \end{align}

\end{lemma}

\begin{proof}
 Recall we are taking the convention that all controls are closed.
    The proof follows from the observation that any $\tau_i+1$ controlled unitary in the cascade can be converted to a $2$-controlled unitary by first computing the AND of all the intermediate control wires onto a clean ancilla, then later cleaning that ancilla, as in the following example:
    \begin{align}
        \begin{quantikz}[wire types = {n,q,b,q,n}, classical gap = 2pt, row sep={0.6cm,between origins}]
                                    &                           &                       &\\
                                    & \gate{U_{i-1}} \wire[u]{q}    & \phase{} \wire[d]{q}  &\\
            \lstick{$\tau_{i}$ wires} &                           & \phase{} \wire[d]{q}  &\\
                                    &                           & \gate{U_{i}}        &
        \end{quantikz}
    \ \ \ \ = \ \ \ \
        \begin{quantikz}[wire types = {n,q,b,q,q}, classical gap = 2pt, row sep={0.6cm,between origins}]
                                &                       &                           &                       &                       &\\
                                &                       & \gate{U_{i-1}} \wire[u]{q}    & \phase{} \wire[d]{q}  &                       &\\
                                & \phase{} \wire[d]{q}  &                           &          \wire[d]{q}  & \phase{} \wire[d]{q}  &\\
                                & \wire[d]{q}           &                           & \gate{U_{i}}        & \wire[d]{q}           &\\
            \lstick{$\ket{0}$}  & \gate{X}               &                           & \phase{} \wire[u]{q}  & \gate{X}               &
        \end{quantikz}
    \end{align}

    This AND is a $\tau_i$-controlled $X$ gate onto a clean ancilla, which can be implemented by a $\mathsf{QNC}$ circuit of depth $\cO(\log(\tau_i+1))$ using one further ancilla that may be dirty~\cite{nie2024quantum}. For this we borrow the target wire of $U_i$, which is idle during $U_{\mathrm{AND}}$, so no further ancilla are needed.
    Then letting $U_{\text{AND}}$ be the circuit computing these ANDs in parallel for all controlled-$U_i$ with $\tau_i \geq 2$ completes the result.
\end{proof}

We also note that in the setting of this paper where circuits have all-to-all connectivity,
the permutation $U_\pi$ can be viewed as simply a relabeling of qubit indices,
and does not add any depth to our circuit.

\subsubsection{QNC parallelization with
control reduction}
\label{sec:QNCwithbundling}

  Control-reduction \Cref{lem:storing_and}, along with the analysis given in  \Cref{lem:MCPrecomputation} is sufficient to prove our first QNC parallelization result.

\begin{theorem}
\label{thm:QNCParallelization}
Given any cascade $\mc C(\bigvec \tau, \bigvec U)$ with $\tau_j \leq 1$ for all $\tau_j \in \bigvec{\tau}$ there exists a QNC circuit which implements $\mc C(\bigvec \tau, \bigvec U)$ exactly with depth $\mc O (\log(m))$ (for $m\geq 2$) and at most $m-1$ ancilla.
\end{theorem}

\noindent

\begin{proof}

The proof follows the same high level structure as the proof of Theorem 1.1 in~\cite{BWCHSstoc2026}.

The proof of \Cref{thm:mainGenCount} (later in \Cref{subsec:proof_of_mainGenCount})
requires more complicated bookkeeping with the $\tau_j$ but still follows a similar structure to this proof
(in which the $\tau_j$ are effectively bounded by 1).
Thus this is intended as a gentle introduction to the method.
Fix the chunk size $\ell\geq3$.
Let $m_i$ and $r$ be as in \Cref{lem:chunkBookkeeping}.

 Apply  \Cref{lem:DivideAndConquerStep} (with a shorter last chunk if $\ell$ does not divide $m$) to the cascade.
The first column (consisting of the ``$P$ unitaries'') and the last column
(consisting of the multiplexer ``$\bigvec{\flip R}$ unitaries'') both have depth at most $\mc O(4^{2 \ell})$ as they span at most $2\ell+1$ qubits,  \cite{SBM06}.
Here we use that the $P^{(k)}$ act on pairwise disjoint wires, so the first column has the depth of a single $P^{(k)}$. Two of the $\bigvec{\flip R^{(k)}}$ share a wire only if their indices differ by $1$; the shared wire is a multiplexer (control) wire of both, so they commute. Applying those with $k$ odd and then those with $k$ even at most doubles the depth of the last column.
In the center, we get a new cascade $\mc C(\bigvec{\tau'}, \bigvec{Q})$
where $\tau'_{k} = \sum_{j = \ell(k-1) + 1}^{\min(\ell k,\,m)} \tau_{j}$ and $\text{length}(\bigvec{\tau'}) = \lceil m /\ell\rceil$.
We now apply the Control-reduction \Cref{lem:storing_and} and conjugate by $U_{{\rm AND}}\:U_{\pi}$ for a depth of at most
$\cO(\log (\ell))$.
This introduces a new cascade $\mc C(\bigvec{\widetilde{\tau'}}, \bigvec Q)$
where $\widetilde {\tau'_{k}} \leq 1$ for all $k$, and requires at most $\lceil m/\ell\rceil$ ancilla.

Now, we can repeat this process on $\mc C(\bigvec{\widetilde{\tau'}}, \bigvec Q)$ which is a cascade of $\lceil m/\ell\rceil$ unitaries. We apply \Cref{lem:DivideAndConquerStep} to the cascade a total of $r= \lceil\log_\ell m\rceil$ times. Each time, \Cref{lem:DivideAndConquerStep} introduces $P$ and $\bigvec {\flip R}$ type subcircuits and Control-reduction \Cref{lem:storing_and} introduces $\cO( \log(\ell))$ depth circuits and $m_1, m_2, \ldots$ ancilla.
By \Cref{lem:chunkBookkeeping}(a),(b), the cascade at iteration $i$ has $m_i=\lceil m/\ell^i\rceil$ gates, and after $r$ iterations exactly one gate is left.

 {\bf Depth Count.} For the total depth count, we can sum contributions over the $r$ repetitions, coming from:
 the $P$ and $\bigvec{\flip R}$ to have depth
 $\mc O(r4^{2\ell})$, the conjugate circuits from the Control-reduction \Cref{lem:storing_and} to have total depth $\mc O(r \log(\ell))$,
 and the final cascade of $m_r=1$ gate to have depth $\mc O(1)$.
 In total, the depth of the circuit is
\begin{align}
\label{eq:depthQNCbund}
    \mc O(r4^{2\ell} + r\log(\ell) + 1)
\end{align}
which is $\mc O(\log m)$ for $m\geq2$, since $\ell$ is fixed and $r\leq 1+\log_\ell m$.

{\bf Ancilla Count.} At iteration $i$ the central cascade has $m_i$ gates, so the Control-reduction \Cref{lem:storing_and} uses at most $m_i$ ancilla there, one for each $Q^{(k)}$ with $\tau'_k\geq2$.

Each of these ancilla stays in use until its $U_{\rm AND}^\dagger$ is applied, which comes after all later iterations
have finished, so the ancilla counts of the $r$ iterations add.
No other ancilla are needed: each $P^{(k)}$, $\bigvec{\flip R^{(k)}}$ and each AND (which has at most $\ell$ controls) acts on at most $2\ell+1$ qubits and is implemented directly \cite{SBM06}.
The number of ancilla required is therefore bounded by
\begin{align}
\label{eq:ancillaQNCbund}
\sum_{i=1}^{r}\Big\lceil\frac{m}{\ell^i}\Big\rceil\ \leq\ m-1 \qquad \text{for $\ell \geq 3$}
\end{align}
by \Cref{lem:chunkBookkeeping}(c). (With chunk size $\ell = 2$, the same argument gives $2m-2$.)

The claim that the parallelization of this theorem can be computed with fewer than $8m$ matrix calculations is proved in the same way as for \Cref{thm:mainGenCount}, which is found at the end of its proof.

\end{proof}

\begin{corollary}
\label{cor:QNCParallelizationDepth}
Consider a cascade $\mc C(\bigvec \tau, \bigvec U)$ of $m \geq 2
$
many \tjmctrl \ unitaries on $n$ wires. Recall that $\tau_{\max} = \max_{j = 1}^m(\tau_j)$ and that $\mk{k} =
   | \{ i  \in \{1, \dots, m \} : \tau_i > k\}|.$
Then there exists a QNC circuit which implements $\mc C(\bigvec \tau, \bigvec U)$ exactly with depth $\mc O (\log(\tau_{\text{max}}+1) + \log(m))$ and at most
$m -1 + \mone$ ancilla.
\end{corollary}

\begin{proof}
    We simply
    reduce the number of controls using the
    Control-reduction \Cref{lem:storing_and} and then apply \Cref{thm:QNCParallelization}.
    The depth when applying the Control-reduction \Cref{lem:storing_and} is $\mc O(\max_j \log(\tau_j+1))$ and the depth of \Cref{thm:QNCParallelization} is $\mc O(\log m)$ for depth $\mc O(\log(\tau_{\max}+1) + \log(m))$.
    For the ancilla count, we need at most $\mone$ ancilla for Control-reduction \Cref{lem:storing_and} and at most $m-1$ ancilla for \Cref{thm:QNCParallelization}. In total, we use at most $m-1+\mone<m+\mone$ ancilla.
\end{proof}

\subsection{Our most general theorem and proof of \Cref{it:mainCountQNC} and \Cref{it:mainCountQAC} of
\Cref{thm:mainCountINTRO} }
\label{subsubsec:ProofMainThm}

Next comes our most general theorem which adds generality to
\Cref{thm:mainCountINTRO}
by setting $\alpha(\mctrl)$ and $\beta(\mctrl)$ as the depth and number of ancilla used respectively to implement an $\mctrl$-MultiC1 gate in
an architecture used by our parallelization. We assume $\alpha(\mctrl)$ and $\beta(\mctrl)$ to be nonnegative and monotone increasing (nondecreasing).
For some of our results we additionally assume $\beta$ to be \df{subadditive after a shift by 2}, which means
\begin{align}\label{eq:shiftSubad}
\beta(x+y+2)\leq\beta(x+2)+\beta(y+2)\qquad\text{for all integers } x,y\geq0 .
\end{align}

In an architecture where $\mctrl$-MultiC1 gates are themselves elementary gates, as when counting MultiC1-depth, we can take $\alpha\equiv 1$ and $\beta\equiv 0$.
Efficient implementations of $\mctrl$-MultiC1 gates in QNC architectures is a subject of research with
\cite{nie2024quantum} being state of the art.
We summarize the QNC case, for future use, in the following lemma.

\begin{lemma}\label{lem:multicontrolDepth}
An $\mctrl$-MultiC1 gate can be implemented by a QNC circuit which uses no ancilla and has constant depth when $\mctrl \leq 2$, and one ancilla with depth $\mc O(\log \mctrl)$ when $\mctrl > 2$. That is, for QNC circuits, we can take $\alpha(s) = \mc O(1)$ when $s \leq 2 $, $\alpha(\mctrl)=\mc O(\log \mctrl)$ when $\mctrl > 2$, and
\begin{align}\label{eq:betaQNC}
    \beta(\mctrl) = \begin{cases}
    0& \mctrl \leq 2 \\
    1& \mctrl > 2.
\end{cases}
\end{align}
\end{lemma}
\begin{proof}
For $\mctrl\leq 2$ the gate acts on at most three qubits, so it has an ancilla-free circuit of constant size~\cite[Lemma 6.1 and Corollary 6.2]{SBM06, Barenco95}. For $\mctrl>2$ it has a circuit of depth $\mc O(\log \mctrl)$ using one clean ancilla~\cite[Cor.~2]{nie2024quantum}.
\end{proof}

Our most general theorem follows. First, recall our definitions of $\ell$, $m_i$, and $r$ from \Cref{subsec:DivideAndConquer}. Also recall that in each iteration, the chunks are $\ell$ consecutive gates, except that the last chunk may be shorter.
We use the following \emph{last chunk convention}: in a cascade with $\mu$
 gates, a sum $\sum_{j=a}^{b}$ over gate indices runs only over
 $a\leq j\leq\min(b,\mu )$.
 Thus $\sum_{j=\ell(k-1)+1}^{\ell k}$ is the sum over the $k$th chunk, whatever the chunk's size.

\begin{theorem}
\label{thm:mainGenCount}
Any $\mc C\tauU$, a cascade of $m \geq 2$ many unitaries,
can be implemented with a circuit:
\ben
\item
\label{it:genQAC}
defined in \Cref{sec:mainGenCountProof} using \Cref{sec:CSDmcValley} and \Cref{sec:CSDmcValleyProof}, which has MultiC1-depth $\mc O(\log m)$ and no ancilla. (This is the case $\alpha =  1$, $\beta =  0$ of the next item.)

\item
\label{it:genQNC}
defined in \Cref{sec:mainGenCountProof} which after letting $r=\lceil \log_{\ell} m \rceil$ with $\ell = \mc O (1)$ has depth
$$
  \mc O(\alpha(n - m +1)\log m)
 $$
(for $m\geq2$) and uses at most
$$\max \big ( \beta(n-m),\max_{i = 1}^r \sum_{k = 1}^{m_i}\max \big (\sum_{j = \ell(k - 1) + 1}^{\ell k} \beta \big ( \tau_j^{i-1} + 1 \big )\ \ , \ \ \beta \big (\tau_k^i + 2\big) \big ) \big) \qquad \text{ancilla}.$$
Additionally, in the context of our last chunk convention, if $\beta$ is subadditive after a shift by 2 (see \Cref{eq:shiftSubad}), then the count is bounded by
$$
\sum_{j=1}^m \beta \big ( \tau_j + 2 \big ) \qquad \text{ancilla}.
$$
 \een

The parallelizing circuits can be calculated using at most $\matcalc$ many $2 \times 2$ matrix computations, for $\ell=2$ or $\ell=3$.
\end{theorem}

\proof
The proof is done in \Cref{subsec:proof_of_mainGenCount}.
\qed

Now, we show how \Cref{thm:mainGenCount} gives a proof of \Cref{thm:mainCountINTRO}

\subsubsection{Proof of \Cref{thm:mainCountINTRO} }
\label{subsubsec:proof_of_main_thm}

\Cref{thm:mainCountINTRO}
\Cref{it:mainCountAdam} follows from
\Cref{cor:QNCParallelizationDepth}.

\Cref{thm:mainCountINTRO}
\Cref{it:mainCountQNC} follows immediately from
 \Cref{thm:mainGenCount}   \Cref{it:genQNC},
 when we invoke the
parallelization count
\Cref{lem:multicontrolDepth}
for multicontrolled single qubits which in our notation satisfies
$$\mc O(\alpha(\tau + 1)) =  \mc O(\log(\tau + 2)) \ \ and \ \ \beta(\tau + {2}) = \min(\tau, 1);$$
this $\beta$ is subadditive after a shift by 2, since $x\mapsto\min(x,1)$ is subadditive on the nonnegative integers.
Since $n-m+1\geq 2$, \Cref{lem:multicontrolDepth} gives $\alpha(n-m+1)=\mc O(\log(n-m+1))$, so the depth is
$$\mc O(\log(n-m+1)\log m) \leq\mc O((\log n)^2).$$

Hence by \Cref{thm:mainGenCount} \Cref{it:genQNC}, the ancilla bound is
\begin{align}
    \sum_{j=1}^m \beta(\tau_j+2)= \sum_{j=1}^m \min(\tau_j,1)
    =|\{j:\tau_j \geq 1\}|
    =\mzero \leq  n-m-1 < n-m.
\end{align}
In the Moore-Nilsson case, $\tau_j=0$, so $\beta(\tau_j+ 2 )=0$ and no ancilla are needed.

\Cref{thm:mainCountINTRO}
 \Cref{it:mainCountQAC} is equivalent to  \Cref{thm:mainGenCount} \Cref{it:genQAC}.
\qed

\subsection{Proof of  \Cref{thm:mainGenCount}}
\label{subsec:proof_of_mainGenCount}

We prepare now for using the subadditivity property,
with a form of the inequality which is actually employed.

\begin{lemma}\label{lem:shiftSubadIneq}
    Let $\beta$ be nonnegative and subadditive after a shift by 2 (\Cref{eq:shiftSubad}). Then, for all $k\geq1$ and all nonnegative integers $x_1,\dots,x_k$,
    \begin{align}
        \sum_{j=1}^k \beta(x_j+2)\geq \beta\Big(2+\sum_{j=1}^k x_j\Big).
    \end{align}
\end{lemma}
\begin{proof}
This follows from the definition of subadditivity after a shift by 2 given in \Cref{eq:shiftSubad} by inducting on $k$.

\end{proof}

\subsubsection{Depth of the components
$P$ and $\bigvec{\flip R}$ of the Precomputation Lemma}

As the depth and ancilla counts in \Cref{thm:mainGenCount} depend on $\alpha$ and $\beta$, which are functions of the depth and the number of ancilla needed to implement an $\mctrl$-MultiC1 unitary, we rewrite the depth of the $P$ and $\bigvec{\flip R}$ circuits in Precomputation \Cref{lem:MCPrecomputation} in terms of $\alpha$ and $\beta$ using \Cref{cor:multicontrolFullValley}.

\begin{lemma}
\label{lem:depthPR}
    Given any cascade $\mc C\tauU$ of at most $\ell$ many \tjmctrl \ unitaries,
    the $P$ and $\bigvec{\flip R}$ from Precomputation \Cref{lem:MCPrecomputation} have depth

    \begin{align}
          \mathrm{depth} \big( P \big)  \le \mc O\big(\ell\alpha(1+\sum_{j = 1}^\ell \tau_j)\big)
        \qquad\text{and}\qquad
        \mathrm{depth}\big(\bigvec{\flip R}\big)
\le \mc O\Big(\ell\,\alpha\Big(2+\sum_{j=1}^{\ell}\tau_j\Big)\Big).
    \end{align}
    In this implementation, $P$ and $\bigvec{\flip R}$ use no more than
    \begin{align}
     \max(\sum_{j = 1}^\ell\beta(\tau_j+1),\beta(2+ \sum_{j = 1}^\ell\tau_j))
    \end{align}
    ancilla. The ancilla required is bounded by $\sum_{j = 1}^\ell \beta(\tau_j+2)$ if $\beta$ is subadditive after a shift by 2.
\end{lemma}

\begin{proof}
If the cascade has only one gate, then $P=\bigvec{\flip R}=I$ and there is nothing to prove. If it has fewer than $\ell$ gates, run the argument below with its actual number of gates in place of $\ell$; since that number is at most $\ell$, the resulting bounds are at most the ones stated (since $\alpha$ and $\beta$ are nondecreasing). So we may assume the cascade has exactly $\ell$ gates.

    We compute the depth of $P$ by adding the depths of $\mc C(\bigvec{U})_0$ and $\bigvec{\flip S}$.
    We know $\mc C(\bigvec{U})_0$ is a cascade of $\ell-1$ many \tjmctrl \ unitaries which has depth
    \begin{align}
        \sum_{j = 2}^\ell \alpha(\tau_j+1).
    \end{align}
    For $\bigvec {\flip S}$, we apply \Cref{cor:multicontrolFullValley} to see that implementing
    $\bigvec{S^W}$ requires two layers of $\bigvec R$ gates and $\ell - 1$
    many layers of $\bigvec L$ and $Z$ gates.
    Each $\bigvec{{R^U}^{(j)}}^\dagger$ has depth $4\alpha(\tau_j+1)$. Note that the top controls on each $\bigvec{{R^U}^{(j)}}^\dagger$ are not included in our count because each $\bigvec{{R^U}^{(j)}}^\dagger$ is a 0-qubit unitary. By \Cref{prop:CSDmulticontrolValley}, the $\bigvec L$ multiplexers are a composition of $3$ multicontrol gates on up to $\sum_{j= 1}^\ell \tau_j$
    many controls. Lastly, the $Z$ gates all together contribute a depth of $(\ell-1)\alpha(1)$. Thus, the total depth of $\bigvec{S^W}$ is bounded by
    \begin{align}
        \operatorname{depth}(\bigvec{S^W}) \leq \mc O\big(\max_j 8\alpha(\tau_j+1) + 3(\ell - 1)\alpha(\sum_{j= 1}^\ell \tau_j)+(\ell - 1)\alpha(1)\big) = \mc O\big(\ell\alpha( 1+ \sum_{j = 1}^\ell \tau_j)\big)
    \end{align}
    Note that we add 1 to $\sum_{j = 1}^\ell \tau_j$ in order to give a proper bound to every term on the left hand side. Without the plus 1, then in the Moore-Nilsson case,
    we would have $\mathcal O(\ell\alpha(1))$ on the left hand side contrasting with $\mathcal O (\ell\alpha(0))$ on the right hand side.
    Summing the depths of $\mc C(\bigvec{U})_0$ and $\bigvec{S^W}$, we get
    \begin{align}
        \operatorname{depth}(P) \leq \mc O\big( \sum_{j= 2}^\ell \alpha(\tau_j+1) + \ell\alpha(1+\sum_{j = 1}^\ell\tau_j)\big) = \mc O\big(\ell\alpha(1+\sum_{j = 1}^\ell \tau_j)\big)
    \end{align}
By \Cref{eq:PRQ}, $\bigvec {\flip S}^\dagger$ and $\bigvec {\flip T}$ each have controls on the top wire.
These controls distribute to every single unitary in $\bigvec {\flip S}^\dagger$ and $\bigvec {\flip T}$.
This means each
factor of $\bigvec{R^{U^{(j)}}}$ has $(\tau_j+2)$ controls, each
gate of $\bigvec{L}$ has at most $1+\sum_{j=1}^{\ell}\tau_j$ controls, and
each $Z$ gate has $2$ controls.
Every gate of $\bigvec{\flip S}^\dagger$ and of $\bigvec{\flip T}$ is controlled from
the top wire.
In $\bigvec{S^W}$, the gates
$\bigvec{R^{U^{(2)}}},\dots,\bigvec{R^{U^{(\ell)}}}$ (with
$\bigvec{S^{U^{(1)}}}$) run in two layers because
$\bigvec{R^{U^{(j)}}}$ and $\bigvec{R^{U^{(j-2)}}}$ have no wires in common. But
in $\bigvec{\flip R}$, any two of them share the top wire, so we must apply them one
after another. Thus, the total depth of the $\bigvec R$ gates is at most $4\sum_{j=1}^{\ell}\alpha(\tau_j+2)$.
\begin{align}
\mathrm{depth}\big(\bigvec{\flip S}^\dagger\big)
\le 4\sum_{j=1}^{\ell}\alpha(\tau_j+2)
 +3(\ell-1)\,\alpha\Big(1+\sum_{j=1}^{\ell}\tau_j\Big)
 +(\ell-1)\,\alpha(2)
\le \mc O\Big(\ell\,\alpha\Big(2+\sum_{j=1}^{\ell}\tau_j\Big)\Big).
\end{align}
Here every gate has at most $2 + \sum^\ell_{j=1} \tau_j$   controls,
one more  than in $\bigvec S^W$ because of the control
on the top wire.
The depth of $\bigvec{\flip T}$ is the same. Summing the depths of $\bigvec{\flip S}^\dagger$ and $\bigvec{\flip T}$,
\begin{align}
\mathrm{depth}\big(\bigvec{\flip R}\big)
\le \mc O\Big(\ell\,\alpha\Big(2+\sum_{j=1}^{\ell}\tau_j\Big)\Big).
\end{align}
Now, we calculate the ancilla. Ancilla can be cleaned before reuse due to the architecture. This means we only need to find the layer that uses the most ancilla.
We begin with the ancilla of $P$.
$\mc C(\bigvec{U})_0$ requires no more than
$\beta(\max_j (\tau_j+1))$ ancilla. $\bigvec{S^W}$ has $\bigvec L$ gates which are controlled by $\sum_{j = 1}^\ell \tau_j$ wires,
so parallelizing it requires no more than $\beta(\sum_{j = 1}^\ell \tau_j)$ ancilla.
The $\bigvec R$ layer uses multicontrols in parallel, requiring no more than $\sum_{j = 1}^\ell \beta(\tau_j+1)$ ancilla (again, note that the top control on each $\bigvec{{R^U}^{(j)}}^\dagger$ is not counted).
In $\bigvec{\flip R}$ the gates run one at a time, and each has at most
$2+\sum_{j=1}^{\ell}\tau_j$ controls,
so
$\bigvec{\flip R}$ uses no more than $\beta\big(2+\sum_{j=1}^{\ell}\tau_j\big)$
ancilla.

Thus the total number of ancilla is
the largest of the four counts calculated above:
$\beta\big(\max_j(\tau_j+1)\big)$ for $\mathcal{C}(\bigvec{U})_0$,
$\beta\big(\sum_{j=1}^{\ell}\tau_j\big)$ for the $\bigvec{L}$ gates in $P$,
$\sum_{j=1}^{\ell}\beta(\tau_j+1)$ for the $\bigvec{R}$ layer in $P$, and
$\beta\big(2+\sum_{j=1}^{\ell}\tau_j\big)$ for $\bigvec{\flip R}$.
Since $\beta$ is nondecreasing, the first count is at most the third and the second at most the fourth.
So the maximum is:
\begin{equation}
\max\Big(\sum_{j=1}^{\ell}\beta(\tau_j+1),\ \beta\Big(2+\sum_{j=1}^{\ell}\tau_j\Big)\Big).
\end{equation}

If $\beta$ is subadditive after a shift by 2, then by monotonicity and \Cref{lem:shiftSubadIneq},
\begin{align}
\sum_{j=1}^{\ell}\beta(\tau_j+1)\leq\sum_{j=1}^{\ell}\beta(\tau_j+2)
\qquad\text{and}\qquad
\beta\Big(2+\sum_{j=1}^{\ell}\tau_j\Big)\leq\sum_{j=1}^{\ell}\beta(\tau_j+2),
\end{align}
so the ancilla count is at most $\sum_{j=1}^{\ell}\beta(\tau_j+2)$.

\end{proof}

\subsubsection{Proof of \Cref{thm:mainGenCount}: the chunking argument}
\label{sec:mainGenCountProof}

\begin{proof}
Fix $\ell\geq2$. The chunks are as in \Cref{subsec:DivideAndConquer}, and sums follow our \emph{last chunk convention} stated before \Cref{thm:mainGenCount}.

We start by applying \Cref{lem:DivideAndConquerStep} to $\mc
C(\bigvec \tau, \bigvec U)$, which is a cascade of $m$ many \tjmctrl \ unitaries,
to get that
$\mc C(\bigvec \tau, \bigvec U)$ is the composition of
a layer of type $P$ unitaries, the (central)
 cascade $\mc C(\bigvec {\tau'}, \bigvec Q)$,
and a layer of type $\bigvec{\flip R}$ unitaries.
The depth of the parallelized circuit we build to implement a cascade
of $m$ many \tjmctrl \ unitaries
is bounded by a quantity that depends only on $m$ and $\bigvec \tau$,
thus we denote it  $\mathdf{\Delta(\bigvec \tau, m)}$.
From \Cref{lem:depthPR}, we get that
$P^{(k)}$ has depth $\mc O(\ell \alpha(1+\sum_{j = \ell(k - 1) + 1}^{\ell k} \tau_j))$ and $\bigvec{\flip R^{(k)}}$ has depth $\mc O(\ell \alpha(2+\sum_{j = \ell(k - 1) + 1}^{\ell k} \tau_j))$; together they use at most $\max \big (\sum_{j = \ell(k - 1) + 1}^{\ell k} \beta(\tau_j+1), \beta (2+\sum_{j = \ell (k - 1) + 1}^{\ell k} \tau_j )\big )$ ancilla (\Cref{lem:depthPR} covers every chunk, including a shorter last one, since it allows at most $\ell$ gates).
From here, we want to apply \Cref{lem:DivideAndConquerStep} on the central cascade repeatedly.

Recall that we define $m_0=m$ and $m_i=\lceil m_{i-1}/\ell \rceil$ to be the number of unitaries in the central cascade resulting from the $i$th application of \Cref{lem:DivideAndConquerStep}. By \Cref{lem:chunkBookkeeping}, $m_i=\lceil m/\ell^i\rceil$.
Next, we introduce notation to track the size of the multicontrols in each central cascade. Let $\bigvec{\tau^0}=\bigvec{\tau}$ and $\mathdf{\bigvec{\tau^i}}:=(\tau_1^i,\tau_2^i,...,\tau_{m_i}^i)$ be the list of multicontrol sizes for the $i$th
central cascade produced by the $i$th iteration of \Cref{lem:DivideAndConquerStep}.
Using our indexing convention $B_k^i$ for $k=1,...,m_i$ (defined in \Cref{eq:iterativeChunkIndexing}), we can write a formula for the size of each multicontrol.
\begin{align}
    \mathdf{\tau^i_k} := \sum_{j \in B_k^i} \tau_j^{i - 1} \quad \text{where } i = 1, ..., r \quad \text{with $r=\lceil \log_\ell m\rceil$}.
\end{align}
An equivalent formula for $\tau_k^i$ is
\begin{align}
    \tau_k^i=\sum_{j=\ell(k-1)+1}^{\ell k} \tau_j^{i-1}
\end{align}
which holds even if the last chunk has fewer than $\ell$ unitaries by our \emph{last chunk convention}.

Then by inducting on $i$, we get that
\begin{align}\label{eq:tausuperi}
    \tau^i_k = \sum_{j = \ell^i(k - 1) + 1}^{\ell^i k} \tau_j.
\end{align}
By
\Cref{lem:depthPR}, each $P^{(k)}$ and each $\bigvec{\flip R}^{(k)}$ in the $i$th iteration has a depth of at most
$\mc O\big(\ell \alpha \big(2+\sum_{j = \ell(k-1)+1}^{\ell k} \tau_j^{i-1}\big)\big)$,
which equals $\mc O(\ell \alpha(\tau_k^i+2))$.
The $P^{(k)}$'s act on pairwise disjoint wires, thus they can be arranged to fit in one layer. Two of the $\bigvec{\flip R^{(k)}}$ share a wire only if their indices differ by $1$, and that wire is a multiplexer (control) wire of both, so they commute and form one layer of unitaries with odd $k$ and another layer of unitaries with even $k$.
Therefore, the layer of $P^{(k)}$ circuits and the layer of $\bigvec{\flip R}^{(k)}$
circuits in the $i$th iteration each have a parallelization of depth at most $2\max_k \mc O(\ell \alpha(\tau^i_k+2))$.
Recall  from  \Cref{lem:DivideAndConquerStep} the depth bound \Cref{eq:depthOfChunk}:
    \begin{align}
       depth\ \ctU \leq depth[P\ gates] + depth\ \mc C(\bigvec {\tau'}, \bigvec Q) + depth[R\ gates].
    \end{align}
Combine this with the above estimates to get the recursive bound
\begin{align}
    \Delta(\bigvec {\tau^i}, m_i) \leq 4 \max_k\mc O(\ell \alpha (\tau^{i + 1}_k+2))
    + \Delta(\bigvec{\tau^{i + 1}}, m_{i + 1}) \ \  \text{for} \ i= 0, \dots, r-1
\end{align}
Applying this depth estimate recursively $r$ times gives
\begin{align}
    \Delta(\bigvec \tau, m) \leq \big (\sum_{i = 1}^r \max_k \mc O(\ell \alpha(\tau^i_k+2))\big ) + \Delta(\bigvec{\tau^r}, m_r).
\end{align}
With small $\ell$ and $r = \lceil \log_{\ell} m \rceil$ iterations, we get that $\bigvec{\tau^{r}} = \tau^r_1$ is a single multicontrol (since $m_r=1$ by \Cref{lem:chunkBookkeeping}(b)), so the last term will be a cascade with a single $(\tau^r_1 + 1)$-MultiC1 gate.
Since $\alpha$ is nondecreasing, we have the upper bound:
for each $ i\leq r$
\begin{align}
    \max_j \mc O(\alpha(\tau_j^i  + 2 )) \leq \mc O(\alpha(\tau^r_1+2)) = \mc O(\alpha(n - m+1));
\end{align}
here, we got the equality from $\tau^r_1 = \sum_{j = 1}^m \tau_j = n - m - 1$.
The final depth is then
\begin{align}
    \Delta(\bigvec \tau, m) &\leq
    \mc O(\ell r
    \alpha (n - m + 1)) + \mc O(\alpha(n - m))
    = \mc O(\alpha(n - m+1)\log m)
\end{align}
with the last equality following from $\ell = \cO(1)$ and $r=\lceil\log_\ell m\rceil\leq 1+\log_\ell m$ for $m\geq2$.

The depth estimate given in \Cref{it:genQAC} (the case $\alpha = 1$) is immediate from this.

\bs

Lastly, we need to count the ancilla.
For \Cref{it:genQAC} we have $\beta(s) =0 $ for all $s$, hence the total number of ancilla is 0.
This completes the proof of \Cref{it:genQAC}.

We begin deriving the ancilla bound in \Cref{it:genQNC}
without using the assumption that $\beta$ is subadditive after a shift by 2.
Ancilla are only introduced in the $\bigvec{\flip R}$ and $P$ from the precomputation step.
Assuming we uncompute the ancilla, we only need to determine the most ancilla required for a single iteration\footnote{A recursive circuit is arranged so that each $P$ and $\bigvec{\flip R}$ layer cleans its ancilla before the next recursion level layer reuses those ancilla; hence physical ancilla can be recycled across levels, and the total requirement is the maximum over the levels, not the sum. Within a single level, the $m_i$ chunks run in parallel, so the ancilla do add.}.
In the $i$th step, there are $m_i$ precomputations in parallel, hence there are $m_i$ sets of ancilla.
Thus the number of ancilla at the $i$th step is less than or equal to
$$\sum_{k = 1}^{m_i}
\max \big (\sum_{j =  \ell(k - 1) + 1}^{\ell k} \beta(\tau_j^{i - 1}+1), \ \beta(\tau_k^i+2) \big ).$$
We then pick the largest ancilla count among the $r$ iterations to get the ancilla bound of
\begin{align}
    & \max_{i = 1}^r \sum_{k = 1}^{m_i}\max \big (\sum_{j = \ell(k - 1) + 1}^{\ell k} \beta ( \tau_{j}^{i - 1} +1)\ \ , \ \ \beta (\tau_k^i+2) \big )\label{eq:QNCancilla}\\
   = & \max_{i = 1}^r \sum_{k = 1}^{m_i}\max \big (\sum_{j = \ell(k - 1) + 1}^{\ell k} \beta ( \tau_{j}^{i - 1}+1 )\ \ , \ \ \beta \big (2+\sum_{j = \ell(k - 1) + 1}^{\ell k} \tau_j^{i - 1} \big) \big )
\end{align}

Before continuing, we must discuss an edge case.
Suppose that our circuit consists of a single multicontrolled one qubit gate  for any $\ell \geq 2$, then
chunking is impossible; so
the previous accounting does not apply.
We must proceed directly and use $\beta(n-m)$ as an upper bound on the number of ancilla we need. This situation may seem extreme, but it actually occurs at the end of our standard chunking process: after $r = \lceil \log_\ell m \rceil $ iterations, the central cascade has $m_r = 1$ gate, we call the residual,  and that gate is never decomposed --- it is simply implemented.
Hence, we must include $\beta(n-m)$ in the max, which gives our ancilla bound:
\begin{align}\label{eq:QNCancillaResid}
    \max\big[\beta(n-m), \max_{i = 1}^r \sum_{k = 1}^{m_i}\max \big (\sum_{j = \ell(k - 1) + 1}^{\ell k} \beta ( \tau_{j}^{i - 1}+1 )\ \ , \ \ \beta \big (2+\sum_{j = \ell(k - 1) + 1}^{\ell k} \tau_j^{i - 1} \big) \big )\big]
    \end{align}
This finishes the proof of the ancilla count without the assumption that $\beta$ is subadditive after a shift by 2.

Now assume $\beta$ is subadditive after a shift by 2. By monotonicity and \Cref{lem:shiftSubadIneq},
\begin{align}
    \sum_{j = \ell(k - 1) + 1}^{\ell k} \beta(\tau_j^{i - 1}+2)
    \geq \max\Big(\sum_{j = \ell(k - 1) + 1}^{\ell k} \beta(\tau_j^{i - 1}+1),\ \beta(2+\sum_{j= \ell(k - 1) + 1}^{\ell k} \tau_j^{i - 1} )\Big)
\end{align}
Thus, in \Cref{eq:QNCancilla}, the max in the summand is at most {$\sum_{j = \ell(k - 1) + 1}^{\ell k} \beta(\tau_j^{i - 1}+2)$}.
Summing over $k$, whose chunks tile
$\{1,\ldots,m_{i-1}\}$ (the last chunk may be shorter),
the bound on ancilla
required is at most
$ \max(\beta(n-m), \max_{i = 1}^r \sum_{j = 1}^{m_{i - 1}} \beta(\tau_j^{i - 1}+2)) =:
\max( \beta(n-m), \Psi )
$.

By applying \Cref{lem:shiftSubadIneq} again
(with \Cref{eq:tausuperi}),
\begin{align}
    \sum_{j = 1}^{m_{i - 1}} \beta(\tau_j^{i - 1}+2)
   &  = \sum_{j = 1}^{m_{i - 1}} \beta(2+\sum_{j'=(j-1)\ell^{i-1}+1}^{j\ell^{i-1}} \tau_{j'})
    \leq \sum_{j = 1}^{m_{i - 1}} \sum_{j'=(j-1)\ell^{i-1}+1}^{j\ell^{i-1}} \beta(\tau_{j'}+2)  \\
    & \leq \sum_{j=1}^m \beta(\tau_{j}+2).
    \end{align}
The last inequality follows from the last chunk convention.
Note that this bound is independent of $i$, so the maximum is bounded by $\sum_{j=1}^m \beta(\tau_{j}+2)$. Consequently,
\begin{align}
     \Psi \leq \sum_{j=1}^m \beta(\tau_{j}+2).
\end{align}
Next, we treat the residual term ancilla. We invoke \Cref{lem:shiftSubadIneq} and monotonicity again to get that
$$
 \sum_{j=1}^m \beta(\tau_{j}+2)
\geq \beta( 2 +  \sum_{j=1}^m \tau_{j}) \geq
\beta(n-m).
$$
Hence

\begin{align}\label{eq:subadoneAncilla}
\text{ \# ancilla} \leq \max( \beta(n-m),  \Psi ) \leq \max( \beta(n-m),  \sum_{j=1}^m \beta(\tau_{j}+2) )  \leq \sum_{j=1}^m \beta(\tau_{j}+2),
\end{align}
so the residual contributes nothing beyond the bound already obtained.
This concludes the proof of \Cref{thm:mainGenCount} \Cref{it:genQNC}.

\bs

Cost of calculating the parallelizing circuit:
The Precomputation Lemma is applied once for each chunk of at least two gates, so at most $m_1+m_2+\dots+m_r$ times. By \Cref{lem:chunkBookkeeping}(c) this is at most $m-1$ for $\ell\geq3$ and at most $2m-2$ for $\ell=2$. Each application of Precomputation \Cref{lem:MCPrecomputation} requires $3\ell - 2$ calculations. This gives a total of at most $4(2m-2)<8m$ for $\ell=2$ and $7(m-1)<8m$ for $\ell=3$, i.e. at most $\matcalc$ total matrix calculations.
\end{proof}

\section{Applying our multicontrol cascades parallelizations to 2D cascades}
\label{sec:2Dcascades}

The previous part of this paper analyzes cascades where each unitary is only controlled from 1 qubit of information emanating from the previous unitary. This is analogous to one dimensional dynamic programming. In this section, we see that our results for parallelizing multicontrol cascades give a method to parallelize a ``2D'' cascade.

We informally introduce a \df{2D cascade} using
a figure
which depicts a 2D cascade with $3$ rows and $3$ columns.
Generally, we let $n$ denote the number of rows and $\col$ denote the number of columns.
We then say the 2D cascade acts on an $\nxr$ grid.
For a 2D cascade on an $\nxr$ grid, and for $1 \leq i \leq n$ and $1 \leq j \leq c$, we denote $U_{ij}$ to be the single qubit unitary acting on the wire $(i, j)$ (row $i$ and column $j$) which is controlled by wires $(i - 1, j)$ and $(i, j - 1)$.

\newpage

\subsection{A depth $\cO(n \log \col ) $ parallelization via 1D cascades}

\begin{figure}[H]
    \centering
    \begin{tikzpicture}
        [x=1.5cm, y=1.5cm]
        \draw[thick] (0,0) -- (0,4.5) node[left, pos=0.6, scale=1.5] {x}; \draw[thick] (0,0) -- (4.5,0) node[below, pos=0.5, scale=1.5] {y};
        \foreach \i in {1,2,3} { \foreach \j in {1,2,3} { \draw[blue!60, very thick] (\j + 0.2,\i + 0.2) rectangle (\j+1.2,\i+1.2); } }
        \foreach \n in {1,2,3} { \draw[blue!60, very thick] (0.2, \n+0.2) rectangle (1.2, \n+1.2);
        \draw[blue!60, very thick] (\n+0.2, 0.2) rectangle (\n+1.2, 1.2);
        }
        \node[black!70!black, scale=2] at (0.7, 3.7) {3,0}; \node[black!80!black, scale=2] at (0.7, 2.7) {2,0}; \node[black!70!black, scale=2] at (0.7, 1.7) {1,0};
        \node[black!70!black, scale=2] at (1.7, 0.7) {0,1}; \node[black!70!black, scale=2] at (2.7, 0.7) {0,2}; \node[black!70!black, scale=2] at (3.7, 0.7) {0,3};
        \node[green!70!black, scale=1.8] at (1.7, 3.7) {$U_{31}$}; \node[green!70!black, scale=1.8] at (2.7, 3.7) {$U_{32}$}; \node[green!70!black, scale=1.8] at (3.7, 3.7) {$U_{33}$};
        \node[red!80!black, scale=1.8] at (1.7, 2.7) {$U_{21}$}; \node[red!80!black, scale=1.8] at (2.7, 2.7) {$U_{22}$}; \node[red!80!black, scale=1.8] at (3.7, 2.7) {$U_{23}$};
        \node[blue!70!black, scale=1.8] at (1.7, 1.7) {$U_{11}$}; \node[blue!70!black, scale=1.8] at (2.7, 1.7) {$U_{12}$}; \node[blue!70!black, scale=1.8] at (3.7, 1.7) {$U_{13}$};
    \end{tikzpicture}
    \caption{Flattening out ``time" in the $3 \times 3$
    cascade onto the $3 \times 3$ grid.
    Here $n= 3 = \col$.}
    \label{fig:2Dflat}
\end{figure}
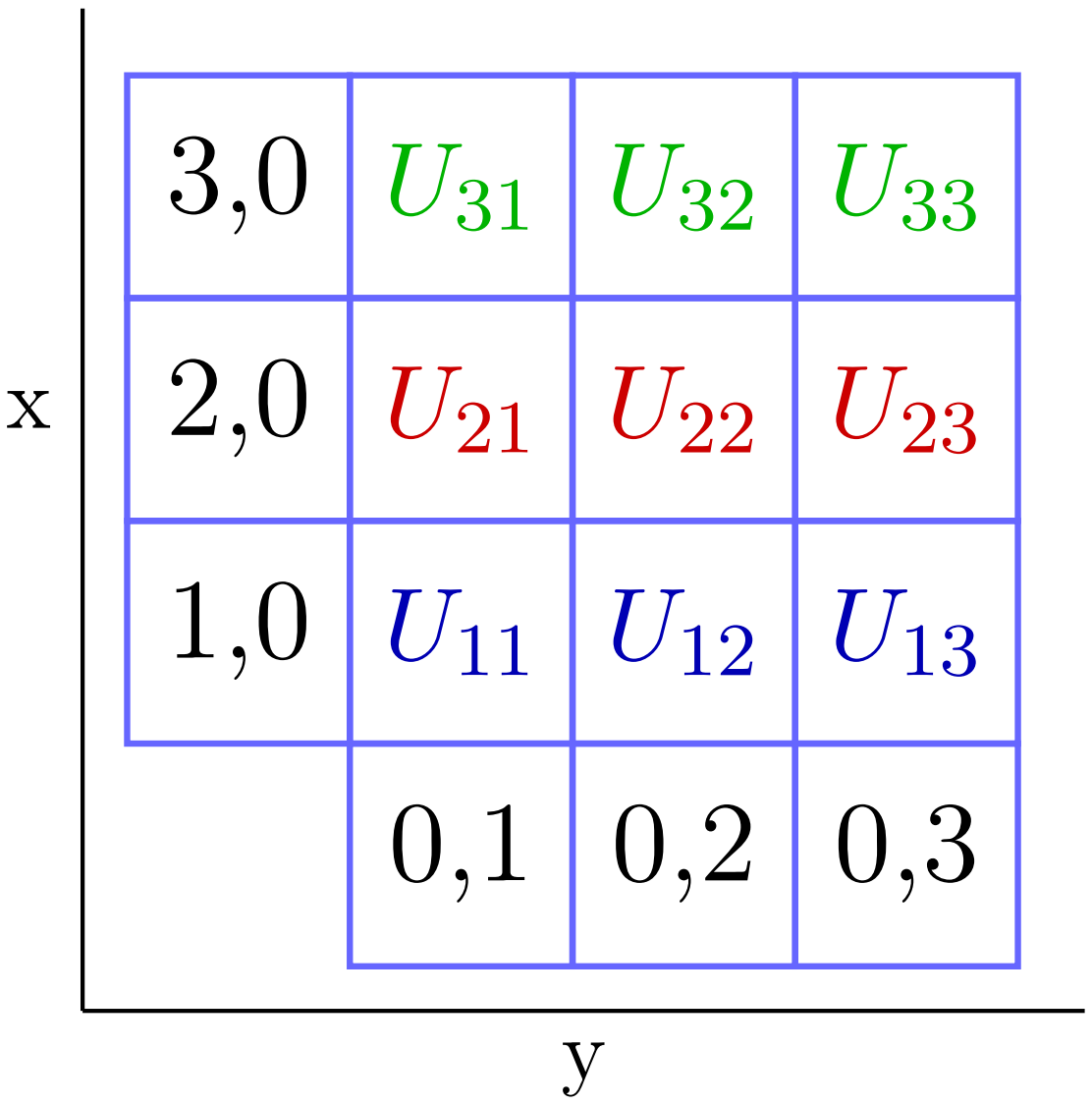

Next, we show how to convert these 2D cascades of controlled single qubit unitaries to a product of $n$ 1D cascades of unitaries each with two controls.
A helpful intermediate step is
to view the wires as emanating from a $2$ dimensional grid as in
\Cref{fig:2Dflat}.

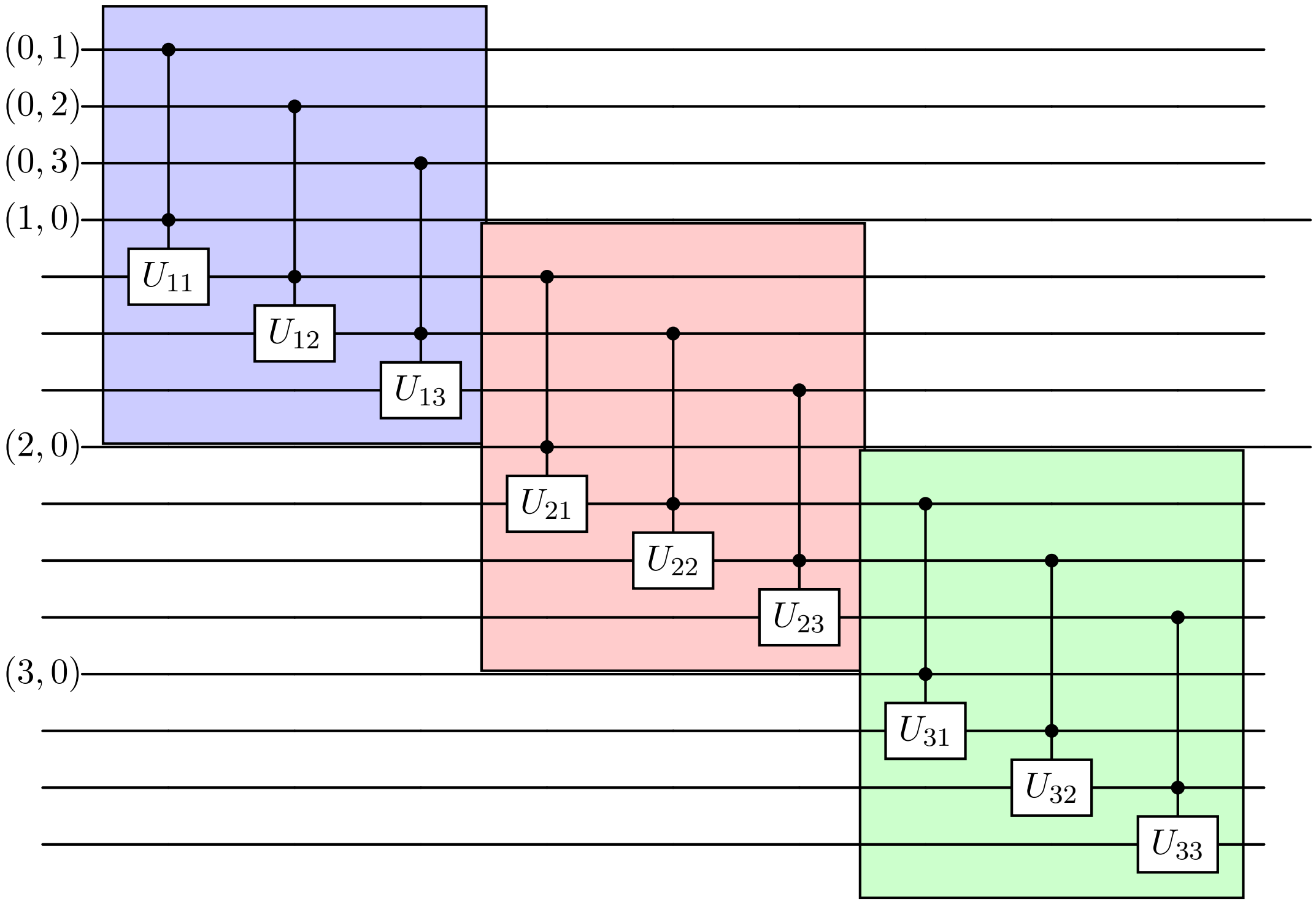
\begin{figure}[H]
    \centering

    \begin{align}
        \begin{quantikz}[wire types = {q,q,q,q,q,q,q,q,q,q,q,q,q,q,q}, classical gap = 2pt, row sep = {1.6em, between origins}]
            (0, 1)& \ctrl{3}\gategroup[7, steps = 3, style = {fill=blue!20}, background]{} &&&&&&&&& \\
            (0, 2) && \ctrl{3} &&&&&&&& \\
            (0, 3)&&& \ctrl{3} &&&&&&& \\
            (1, 0) & \ctrl{1} &&&&&&&&&& \\
            & \gate{U_{11}} & \ctrl{1} && \ctrl{3}\gategroup[7, steps = 3, style = {fill=red!20}, background]{} &&&&&& \\
            && \gate{U_{12}} & \ctrl{1} && \ctrl{3} &&&&& \\
            &&& \gate{U_{13}} &&& \ctrl{3} &&&& \\
            (2, 0) &&&& \ctrl{1}  &&&&&&& \\
            &&&& \gate{U_{21}} & \ctrl{1} && \ctrl{3}\gategroup[7, steps = 3, style = {fill = green!20}, background]{} &&& \\
            &&&&& \gate{U_{22}} & \ctrl{1} && \ctrl{3} && \\
            &&&&&& \gate{U_{23}} &&& \ctrl{3} & \\
            (3, 0) &&&&&&& \ctrl{1} &&& \\
            &&&&&&& \gate{U_{31}} & \ctrl{1} && \\
            &&&&&&&& \gate{U_{32}} & \ctrl{1} & \\
            &&&&&&&&& \gate{U_{33}} &
        \end{quantikz}
    \end{align}
    \caption{The 2D cascade of controlled single qubit unitaries written as a 1D circuit.
    The coloring indicates $n=3$ chunks, each of which (after relabeling wires) is a 1D cascade $\ctU$ of $c=3$ unitaries, each of which is doubly controlled.
    Note that no two unitaries are on the same wire.}
    \label{fig:2Dto1D}
\end{figure}

We put the list of ordered pairs $(x, y)$ parameterizing the wires in the cascade in lexicographic ordering. i.e. $(0, 1), (0, 2), ..., (0, \col),{\color{blue}(1, 0),  (1, 1), ..., (1, \col)},..., {\color{purple}(n, 0), ..., (n, \col)}$.
The resulting circuit
is \Cref{fig:2Dto1D}.

\newpage

\newpage

\subsubsection{The parallelization}

Applying \Cref{thm:mainCountINTRO} to
each cascade in \Cref{fig:2Dto1D}
gives a parallelization with the properties described in the following proposition.

\begin{proposition}
\label{prop:2Dparallelization}
    Given a \twodcircuit, with $c\geq 2$, there exists:
    \ben
    \item \label{it:2DQNC} A QNC circuit which implements the \twodcircuit \ with depth $\mc O(n \log \col)$ and $\col$ ancilla.
    \item \label{it:2DQAC} A circuit of MultiC1-depth $\mc O(n \log \col)$ which implements the \twodcircuit \ with no ancilla.
    \een
\end{proposition}
\begin{proof}
    We can divide the \twodcircuit \ into $n$ chunks,
    where each chunk contains a row that is a cascade of $\col$ unitaries.
    After relabeling the wires (which costs no depth),
    each chunk becomes a cascade of $2$-MultiC1
    unitaries.
    \\
    For \Cref{it:2DQNC}, by \Cref{thm:mainCountINTRO} \Cref{it:mainCountAdam} a chunk can be parallelized to $\mathsf{QNC}$ depth of $\mc O(\log \col)$ each with $\col$ ancilla. Substituting each chunk with the parallelized circuit gives a total depth of $\mc O(n \log \col)$ and $\col$ ancilla as we clean the ancilla for each cascade.
    \\
    For \Cref{it:2DQAC}, by \Cref{thm:mainCountINTRO} \Cref{it:mainCountQAC} a chunk can be parallelized to MultiC1-depth of $\mc O(\log \col)$ with no ancilla. Substituting each chunk with the parallelized circuit gives a total MultiC1-depth of $\mc O(n \log \col)$ and no ancilla.
\end{proof}

\bs

The following exercise using this paper's techniques may interest the reader.

\noindent \textbf{Exercise.}
    Fix $d$ and assume $c \geq 2$. A $d$ dimensional cascade on an $n_1 \times n_2 \times ... \times n_{d - 1} \times c$ grid can be parallelized to:
    \begin{enumerate}
        \item a QNC circuit with depth $\mc O \big(\prod_{j = 1}^{d - 1} n_j \log c \big)$ with $\cO(c)$ ancilla.
        \item a circuit with MultiC1-depth
        $\mc O \big(\prod_{j = 1}^{d - 1} n_j \log \col \big)$ using no ancilla.
    \end{enumerate}

\subsection{A naive  $\cO(n + \col) $ depth parallelization}

\begin{figure}[h]
    \centering
    \begin{tikzpicture}
        [x=1.5cm, y=1.5cm]
        \draw[thick] (0,0) -- (0,4.5) node[left, pos=0.6, scale=1.5] {x}; \draw[thick] (0,0) -- (4.5,0) node[below, pos=0.5, scale=1.5] {y};
        \foreach \i in {1,2,3} { \foreach \j in {1,2,3} { \draw[blue!60, very thick] (\j + 0.2,\i + 0.2) rectangle (\j+1.2,\i+1.2); } }
        \foreach \n in {1,2,3} { \draw[blue!60, very thick] (0.2, \n+0.2) rectangle (1.2, \n+1.2);
        \draw[blue!60, very thick] (\n+0.2, 0.2) rectangle (\n+1.2, 1.2);
        }
        \node[black!70!black, scale=2] at (0.7, 3.7) {3,0}; \node[black!80!black, scale=2] at (0.7, 2.7) {2,0}; \node[black!70!black, scale=2] at (0.7, 1.7) {1,0};
        \node[black!70!black, scale=2] at (1.7, 0.7) {0,1}; \node[black!70!black, scale=2] at (2.7, 0.7) {0,2}; \node[black!70!black, scale=2] at (3.7, 0.7) {0,3};
        \node[green!70!black, scale=1.8] at (1.7, 3.7) {$U_{31}$}; \node[purple!80!black, scale=1.8] at (2.7, 3.7) {$U_{32}$}; \node[orange!90!black, scale=1.8] at (3.7, 3.7) {$U_{33}$};
        \node[red!80!black, scale=1.8] at (1.7, 2.7) {$U_{21}$}; \node[green!70!black, scale=1.8] at (2.7, 2.7) {$U_{22}$}; \node[purple!80!black, scale=1.8] at (3.7, 2.7) {$U_{23}$};
        \node[blue!70!black, scale=1.8] at (1.7, 1.7) {$U_{11}$}; \node[red!80!black, scale=1.8] at (2.7, 1.7) {$U_{12}$}; \node[green!70!black, scale=1.8] at (3.7, 1.7) {$U_{13}$};
    \end{tikzpicture}
    \caption{Ordering of the unitaries of a 2D cascade for a depth $\mc O(n + \col)$ implementation.}
    \label{fig:2DflatDiag}
\end{figure}
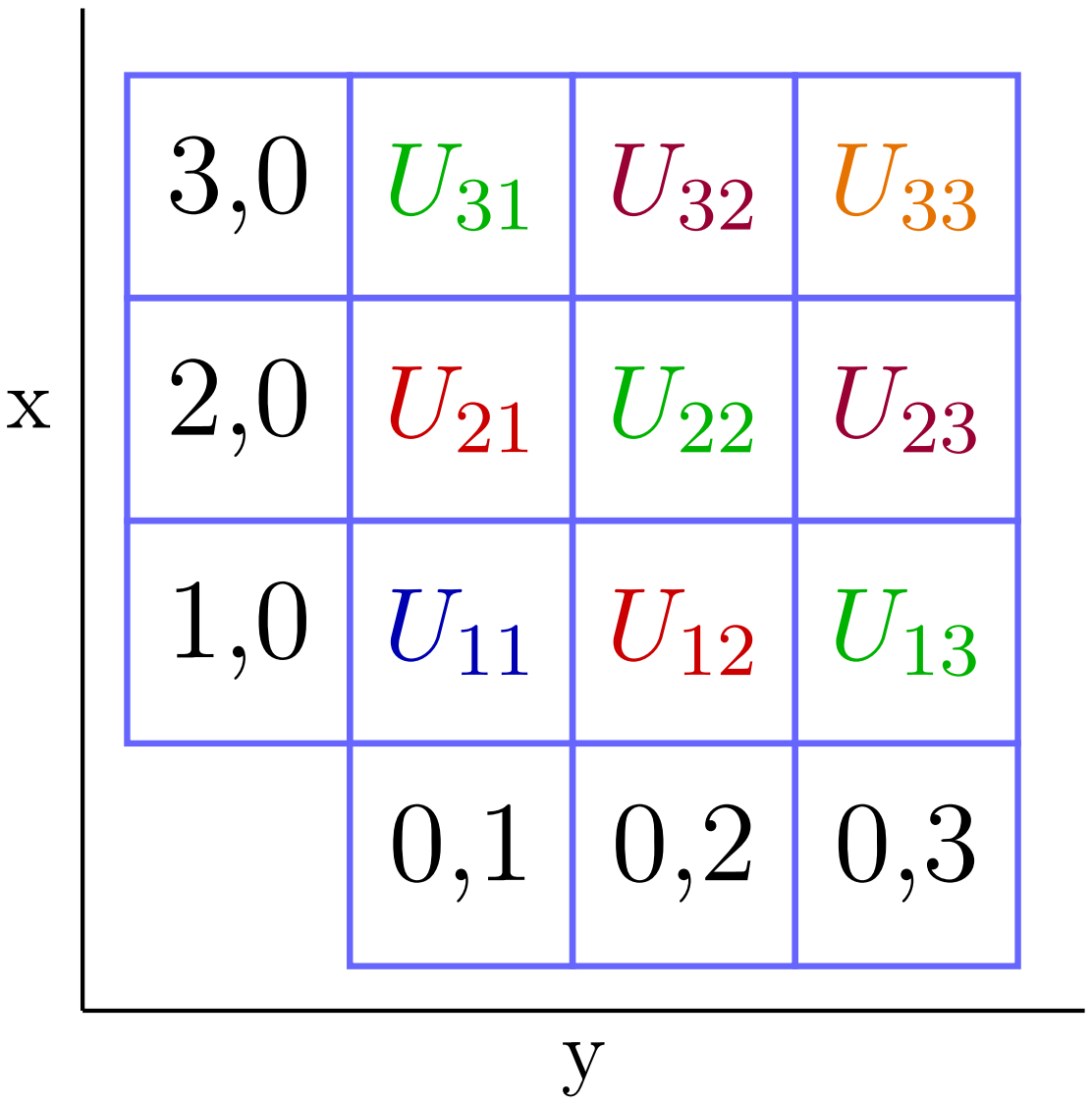

We note that a 2D cascade on an $\nxr$ grid can be implemented in depth $\mc O (n+\col)$
by partitioning the 2D grid of
\Cref{fig:2DflatDiag} along diagonals.

Formally, let the $k$-th diagonal of unitaries be the set of $U_{ij}$ such that $i + j = k$. A unitary $U_{ij}$ with $i > 1$ and $j > 1$ is controlled by the outputs of $U_{i-1,j}$ and $U_{i,j-1}$, both in the $(k-1)$-th diagonal, while for the unitaries $U_{1,j}$ and $U_{i,1}$ one or both of these controls are instead an input wire on the boundary of the grid. Unitaries in the same diagonal share a wire only if they are neighbours ($U_{ij}$ and $U_{i+1,j-1}$ are both controlled by wire $(i, j-1)$), so all the unitaries in the $k$-th diagonal can be parallelized into two layers of unitaries: one layer consisting of $U_{ij}$ with odd $i$, and the other layer consisting of $U_{ij}$ with even $i$. Putting the layers of every diagonal together, we get that there are $n+c-1$ total diagonals, each of which contributes at most $2$ layers in the parallelization. Thus, the depth of this parallelization is $\mc O(n+c)$.

\newpage

\section{Appendix: Auxiliary calculations and proofs}
\label{appendix:aux}

\subsection{Chunk bookkeeping}
\label{appsubsec:chunkBookkeeping}

Now we put in the proof of \Cref{lem:chunkBookkeeping}. For the reader's convenience, we restate the lemma.

\begin{lemma}[Chunk bookkeeping]\label{lem:chunkBookkeepingAppx}

Let $m\geq1$ and $\ell\geq2$ be integers, and let $r=\lceil\log_\ell m\rceil$. Then:

\begin{enumerate}[label=(\alph*),itemsep=0.3em]
\item $m_i=\lceil m/\ell^i\rceil$ for all $i\geq 0$.
\item $m_i=1$ if and only if $i\geq r$. In particular $m_0>m_1>\dots>m_r=1$.
\item $\displaystyle\sum_{i=1}^{r} m_i\leq m-1$ if $\ell\geq 3$, and $\displaystyle\sum_{i=1}^{r} m_i\leq m-1+r\leq 2m-2$ if $\ell=2$.
\end{enumerate}
\end{lemma}
\begin{proof}

(a) For real $x\geq 0$ and integer $\ell\geq1$, we claim that $\lceil\lceil x\rceil/\ell\rceil=\lceil x/\ell\rceil$. Letting $y=\lceil x/\ell\rceil$, we get that $x \leq \ell y$. Since $\ell y$ is an integer, $\lceil x\rceil \leq \ell y$, and then $\lceil \lceil x\rceil / \ell \rceil \leq y$ follows from $y$ being an integer. Then $\lceil x\rceil\geq x$ immediately implies that $\lceil\lceil x\rceil/\ell\rceil \geq \lceil x/\ell\rceil$, thus proving our claim. Taking $x$ to be $m/\ell^{i-1}$ and inducting on $i$ proves $(a)$.

(b) By (a), $m_i=1$ if and only if $m\leq \ell^i$, if and only if $i\geq\log_\ell m$, if and only if $i\geq r$ (since $i$ is an integer).  If $m_i$ is an integer greater than 1, then $m_{i+1}=\lceil m_i/\ell\rceil< m_i$. Thus, the sequence decreases strictly until it reaches 1.

(c) Let $S(m)=\sum_{i=1}^{r}m_i$. Note that $S(1)=0$ since $r=0$ when $m=1$. For $m\geq2$, we have

\begin{align*}
    S(m)-m_1&=\sum_{i=2}^{r}m_i =\sum_{i=2}^r \big \lceil  \frac{m}{\ell^i} \big \rceil
        =\sum_{i=1}^{r-1} \big \lceil  \frac{(m/\ell)}{\ell^i} \big \rceil \\ &=\sum_{i=1}^{r-1}\big \lceil  \frac{\lceil m/\ell \rceil}{\ell^i} \big \rceil
        =\sum_{i=1}^{r-1} \big \lceil  \frac{m_1}{\ell^i} \big \rceil
\end{align*}
By (a), $\big \lceil  \frac{m_1}{\ell^i} \big \rceil = m_{i+1}$. By (b), $m_{i+1}=1$ if and only if $i \geq r-1$. Then, if we apply (b) to $m_1$, we get that $\big \lceil  \frac{m_1}{\ell^i} \big \rceil=1$ if and only if $i \geq \lceil \log_\ell m_1 \rceil$. It follows that $r-1 = \lceil \log_\ell m_1 \rceil$, which means $\sum_{i=1}^{r-1} \big \lceil  \frac{m_1}{\ell^i} \big \rceil=S(m_1)$. Thus, $S(m)-m_1=S(m_1)$.

Case where $\ell\geq3$: we show $S(m)\leq m-1$ by induction on $m$. The hypothesis holds for $m=1$ since $S(1)=0$. Now let $m \geq 2$, and suppose the hypothesis holds for all positive integers less than $m$. Then, $S(m)=m_1+S(m_1)\leq m_1+(m_1-1)=2\lceil m/\ell\rceil-1$. Lastly, $2\lceil m/\ell\rceil\leq 2\lceil m/3\rceil\leq m$ because for $m=2,3$ the middle term is $2$, and for $m\geq4$ the middle term is at most $2(m+2)/3\leq m$.

Case where $\ell=2$: $\lceil m/2^i\rceil\leq (m-1)/2^i+1$, so $S(m)\leq (m-1)(\sum_{i\geq1}2^{-i})+r\leq m-1+r$. Finally, $r=\lceil\log_2 m\rceil\leq m-1$ for every $m\geq1$.

\end{proof}

\printbibliography

\newpage

\centerline{\hypertarget{toc}}{}
\tableofcontents

\printindex

\end{document}